\documentclass[a4paper,11pt,dvipsnames,usernames]{article}
\pdfoutput=1

\usepackage{jcappub} 
\usepackage{cases}
\newlength{\dipoletitlesize} 
\RequirePackage{fix-cm}   
\usepackage{booktabs}   %
\usepackage{rotating}   %
\usepackage{enumitem}
\usepackage{bbold}
\usepackage{makecell}
\usepackage{subcaption} %
\usepackage{physics}
\usepackage[compat=1.1.0]{tikz-feynman}
\usepackage[english]{babel}
\usepackage{amsmath,amssymb,amsfonts, bm,bbm,slashed, subdepth}
\usepackage{graphicx}
\usepackage[sort&compress]{natbib}
\usepackage{xcolor}
\usepackage[normalem]{ulem}
\usepackage{hyperref}
\usepackage{cleveref}
\definecolor{red}{rgb}{1.0, 0, 0}
\usepackage{epsfig}
\usepackage{setspace}
\usepackage{dsfont}
\usepackage{booktabs, tabularx, multirow}
\usepackage{units} %
\let\oldhat\hat
 \renewcommand{\vec}[1]{\mathbf{#1}}
 \renewcommand{\hat}[1]{\bm\oldhat{\mathbf{#1}}}

\title{Towards a theory of dissipative\\ Dark Matter II: exact results}

\author[1,2,3]{Garance Lankester--Broche,}
\affiliation[1]{
Marietta Blau Institute for Particle Physics, Austrian Academy of Sciences, Dominikanerbastei 16, A-1010 Vienna, Austria}
\affiliation[2]{University of Vienna, Faculty of Physics, Boltzmanngasse 5, A-1090 Vienna, Austria}
\affiliation[3]{University of Vienna, Vienna Doctoral School in Physics, Boltzmanngasse 5, 1090 Vienna, Austria}
\author[1,2]{Josef Pradler}
\emailAdd{garance.lankester-broche@univie.ac.at}
\emailAdd{josef.pradler@univie.ac.at}

\begin{document}
\abstract{
We present a full quantum-mechanical treatment of free-free radiative scattering in six dissipative self-interacting dark matter scenarios for both attractive and repulsive interactions, for distinguishable and identical particle scattering, and for massless and massive emission of vector or scalar particles that mediate the long-range force. Our calculations are exact in the Coulomb-type non-relativistic interaction of the scattering dark matter pair and are applicable for arbitrary Sommerfeld parameter, from the Born to the classical regime. We systematically derive the emission operators at leading (dipole) and next-to-leading (quadrupole) order through a controlled expansion in the initial relative dark matter velocity. While the dipole operator is universal across all scenarios considered, relativistic corrections to scalar emission introduce model dependence at quadrupole order. We obtain analytical expressions for the dipole and quadrupole emission amplitudes, valid to all orders in the interaction potential. In the Born limit, our results agree with the treatment presented in Part~I. In the opposite classical limit, our results asymptote correctly to expressions obtained from a classical energy loss treatment, for which we derive closed-form expressions for the energy-differential cross sections. We also present a treatment of soft emission which remains simultaneously applicable to both regimes. Finally, we provide ready-to-use expressions for the effective energy loss rates in the relevant asymptotic regimes, 
facilitating the application of our results to the computation of macroscopic cooling rates. 
}

\maketitle

\section{Introduction}

Relaxing the assumption of collisionless dark matter (DM) on small scales can substantially affect the evolution of DM halos; see~\cite{arXiv:1705.02358,Adhikari:2022sbh} for reviews. In particular, self-interacting dark matter (SIDM) enables heat transfer that thermalizes the inner regions of halos, driving a gravothermal evolution that ranges from core formation to collapse~\cite{Dave:2000ar,arXiv:astro-ph/0110561,arXiv:1201.5892,arXiv:1208.3025,arXiv:1412.1477,Outmezguine:2022bhq,Nadler:2023nrd,Roberts:2024uyw}. In the presence of dissipative processes, kinetic energy may be radiated away from DM halos, leading to a gravothermal evolution that can differ from that of purely elastic SIDM. Recent studies have explored several factors governing this evolution, including the interplay between radiative cooling and heat conduction~\cite{Schmidt:2026hmn}, and the halo assembly history~\cite{Koushal:2026hxw}. In parallel, prescriptions have been developed to estimate the corresponding gravothermal collapse timescales~\cite{Batteas:2026jdl,Roy:2026qjv}, which can be significantly shortened by dissipation~\cite{Essig:2018pzq,Huo:2019yhk}. Efficient dissipation also opens the door to a richer phenomenology, including the formation of rotationally supported dark disks~\cite{1303.3271,1303.1521,Roy:2023zar}, fragmentation and the formation of compact dark structures~\cite{Buckley:2017ttd,Bramante:2023ddr,Gemmell:2023trd,1812.07000,2405.04575,2408.15317}, as well as the formation and evolution of black holes over a broad mass range~\cite{Mohapatra:1999ih,DAmico:2017lqj,1807.04750,Shandera:2018xkn,Choquette:2018lvq,Fernandez:2022zmc,2103.13407,Buckley:2024eoe,Shen:2025evo}. Altogether, these dissipative effects offer direct detection and astrophysical signatures at different scales; see, e.g.,~\cite{1312.1336,1403.0576,1412.1839,1604.01407,Shen:2021frv,Shen:2022opd,Gurian:2022nbx,Adhikari:2024aff,Osuna:2026dzj,Bhalla:2026add}. Ultimately, whether these macroscopic phenomena occur depends on the underlying particle physics realizations~\cite{Foot:2014uba,1705.10341}. A detailed overview of the latter is given in~\cite{Rosenlyst:2026koq}, including a systematic mapping to their implementation in simulations.

Of particular interest in this context is the dependence of the cooling on the microscopic properties of DM. To investigate this dependence, we initiated a systematic study of minimal dissipative self-interacting dark matter (dSIDM) scenarios within the Born approximation in Part I of this work~\cite{Lankester--Broche:2025rkm}. Six scenarios involving fermionic and scalar DM candidates coupled to vector or scalar mediators were considered, both for long- and short-range interaction, including the case of massive emission. In the non-relativistic (NR) limit relevant for small-scale structure, we found that the leading contributions to the emission amplitudes can be classified according to the ``coupling-to-mass'' ratios of the interacting particles and their dependence on the initial relative velocity. At leading order, corresponding to dipole emission, the amplitudes exhibit a universal kinematic structure for massless emission. Model dependences arise for massive emission and at next-to-leading order, identified as quadrupole emission. Yet we established that the dipole and quadrupole contributions to the macroscopic cooling rate each exhibit the same parametric scaling across the dSIDM scenarios investigated, with model dependence arising only as numerical prefactors.

 However, the Born approximation is not always valid in the region of parameter space relevant to small-scale structure~\cite{Tulin:2012wi,Tulin:2013teo}. Corrections to the Born-level calculations arise from multiple mediator exchanges that distort the wave functions of the interacting particles and they must be resummed. In DM annihilation, these effects yield the well-known Sommerfeld enhancement or suppression of the cross section, depending on the sign of the interaction~\cite{Hisano:2003ec,Arkani-Hamed:2008hhe,Feng:2010zp}. The (multiple) exchange of light scalar and vector mediators also affects the elastic self-scattering cross section~\cite{Feng:2009hw,Buckley:2009in,Agrawal:2020lea}. Its velocity dependence can be substantially modified, as investigated in particular in the resonant and quasi-classical regimes~\cite{Tulin:2012wi,Tulin:2013teo,Colquhoun:2020adl}. Given the large DM velocity hierarchy between dwarf galaxies and galaxy clusters~\cite{arXiv:1508.03339}, these modifications have in turn important implications for small-scale structure~\cite{Loeb:2010gj,Cyr-Racine:2015ihg,Kahlhoefer:2017umn,Chu:2019awd}.
Finally, dissipative processes are also modified when leaving the Born regime. In particular, for attractive interactions, radiative bound-state formation can constitute an efficient dissipative channel at low velocities. This process has been the subject of numerous studies considering the emission of light particles in both Coulomb and Yukawa potentials~\cite{March-Russell:2008klu,vonHarling:2014kha,Wise:2014jva,Petraki:2015hla,
An:2016gad,An:2016kie,Petraki:2016cnz,Oncala:2018bvl,Bhattacharya:2018ooj,Oncala:2019yvj,Biondini:2021ccr,Beneke:2024nxh,Barron:2026nks}. Within this framework, recent studies have investigated the impact of annihilation and radiative bound-state formation on elastic SIDM~\cite{Petraki:2026krj,Flores:2026jsf}.

In contrast, radiative processes from free initial and final
scattering states are present both for attractive and repulsive interactions. Yet, their complete treatment has been studied mainly in the context of photon
bremsstrahlung. This includes calculations in the Born approximation for dipole~\cite{Oppenheimer:1929,Sugiura:1929} and quadrupole~\cite{Fedyushin1952,Gould:1981an,1990ApJ...362..284G} radiation, as well as an early classical treatment~\cite{Kramers:1923}, now standard in textbooks (e.g.,~\cite{Landau:1975pou}). Interestingly, the connection between the Born and classical limits can be established through a unified NR quantum-mechanical (QM) treatment, valid to all orders in the Coulomb interaction. This treatment was first developed for dipole emission in~\cite{Sommerfeld:1931qaf}, applied to gravitational radiation in Coulomb scattering in~\cite{Galtsov:1974grc}, and more recently extended to quadrupole emission in~\cite{Pradler:2020znn}. Similarly, an approximation for the energy-differential cross section in the soft limit, valid beyond the Born regime, was developed for dipole emission in~\cite{Weinberg:2019mai} and subsequently extended to quadrupole emission in~\cite{Pradler:2020znn}. On the other hand, for scalar bremsstrahlung, the corresponding NR QM treatment was discussed at the level of the amplitude in~\cite{2303.00778}, although the explicit calculation of the emission rates was restricted to the Born approximation.

Motivated by the relevance of non-perturbative effects for small-scale structure, we extend the analysis of Part~I beyond the Born approximation. We focus specifically on dissipative processes in free-free DM scattering, for which a complete treatment is still lacking. Among the dSIDM scenarios introduced previously, we consider processes in which the mediating boson is also emitted during scattering of distinguishable and identical particles, restricting our present analysis to long-range interactions. Within this framework, the interaction is Coulombic, and the initial- and final-state scattering wave functions are known analytically (see, e.g.,~\cite{Landau:1981wop}).\footnote{In contrast, for a Yukawa potential, the scattering wave functions must generally be obtained numerically; see, e.g.,~\cite{Flores:2026gah} for recent developments in the context of DM.} The key ingredients of our treatment are the emission operators, which we derive directly from the underlying relativistic theories. This allows us to systematically account for all relevant contributions to the emission amplitudes and to understand how their universal and model-dependent features arise. With these at hand, we obtain analytical expressions for the squared emission amplitudes and the corresponding (double) energy-differential cross sections, valid to all orders in the Coulomb potential and for both attractive and repulsive interactions. We further investigate the soft and quasi-classical limits of these exact QM results, where we obtain asymptotic expressions. Our results are validated against our previous Born results and an exact classical treatment that we also present here. Finally, we obtain analytical expressions of the effective energy loss rates associated with each asymptotic regime, providing a direct link between the microscopic description of dissipative processes and macroscopic cooling. 

The paper is organized as follows: In Sec.~\ref{Generalframework}, we introduce the set of dSIDM scenarios we consider in this work and discuss the different regimes in which these dissipative processes are investigated, along with their respective domains of validity. In Sec.~\ref{matrixelementssection}, we first identify the operators governing the emission in each scenario and provide the expressions for the dipole and quadrupole emission amplitudes. The section concludes with a discussion of their universal and model-dependent features. Having established the general framework, in Sec.~\ref{sectionfullQMtreatment} we present the exact QM expressions for the squared dipole and quadrupole emission amplitudes, and obtain the double-differential cross sections and, where the angular integration can be performed analytically, the energy-differential cross sections. In Sec.~\ref{asymptoticlimit}, we first verify that these expressions reproduce the results of our first paper in the Born limit. We then derive asymptotic expressions for the energy-differential cross sections in the quasi-classical regime. We close this section by extending our investigation of the low-energy behavior of the energy-differential cross sections beyond the Born approximation. This paper concludes with Sec.~\ref{ENRsection}, where we discuss the effective energy loss rates associated with each dissipative process. The Appendices provide further details on our calculations. In particular, App.~\ref{NRoperatorappendix} contains the derivation of the emission operators starting from the relativistic Lagrangians, while App.~\ref{Appendixclassical} provides a classical treatment of all the dissipative processes considered in this work for massless emission. We use natural units in this work.

\section{Dissipative SIDM models} \label{Generalframework}

\subsection{Field content and considered interactions}\label{Models}
Within the set of minimal dissipative DM models introduced in Part~I~\cite{Lankester--Broche:2025rkm}, we retain only those in which the mediating boson is also emitted, leading to long-range interactions. These include fermionic and scalar DM candidates interacting through either vector or scalar mediators,
\begin{align}
    \text{DM candidates:} \quad 
    &\begin{cases}
        \chi_j\, (\tilde\chi_j) & \text{Dirac (Majorana) fermion,} \\
        S_j\, (\tilde S_j) & \text{complex (real) scalar.}
    \end{cases} \\[8pt]
    \text{Mediators:} \quad 
    &\begin{cases}
       V^{\mu}\,& \text{light  vector,} \\
         \phi\,  & \text{light real scalar.}
    \end{cases}
\end{align}
An index~\( j = 1,2 \) has been introduced to model the DM self-scattering of distinguishable and identical particles. We define a ``light'' mediator as one whose mass, \( m_V \) or \( m_\phi \), is smaller than the kinetic energy of the relative motion of the colliding DM pair. This ensures that the emission of \( V^\mu \) and \( \phi \) is kinematically allowed while it automatically makes them the mediators of long-range interactions. The vector mass is taken to be of St\"uckelberg type, preserving the dark $U(1)$ gauge invariance.

The gauge interactions with the DM candidates are given by the familiar Dirac and scalar QED Lagrangian
\begin{equation}  \label{LagrangianVector}
     \mathcal{L}^{V}_{\rm int}= g\sum_{j=1,2} \left\{ -Q_{\chi_j}  \overline{\chi}_{j}\slashed V \chi_{j} + i Q_{S_j} V^{\mu}\left[(\partial_{\mu}S_{j}^{\dagger})S_{j} - S_{j}^{\dagger}\partial_{\mu}S_{j}\right] \right\} + g^2\sum_{j=1,2} Q_{S_j}^2 S_{j}^{\dagger} S_{j} V_\mu V^\mu .
\end{equation}
Here,~$g$ is the gauge coupling and~$ Q_{\chi_j}$ and~$ Q_{S_j}$ are the respective charges of~$\chi_j$ and~$S_{j}$. 
For the emission of a scalar mediator, in turn, we consider the following interactions
\begin{equation} \label{LagrangianScalar}
\mathcal{L}^{\phi}_{\rm int}= \sum_{j=1,2}\left\{  - y_j\overline{\chi}_{j} \chi_{j} \phi  - \frac{1}{2}  \tilde y_j \tilde{\chi}_{j}^{T}\mathcal{C}\tilde{\chi}_{j}  \phi  - A_j |S_{j}|^2\phi 
- \frac{1}{2}\tilde A_j {\tilde S_{j}}^2\phi
-\frac{1}{2}\lambda_{j} |S_{j}|^2\phi^2
-\frac{1}{4} \tilde \lambda_{j}  {\tilde S_{j}}^2\phi^2  \right\}.
\end{equation}
Here,~$y_j$ and~$\tilde y_j$ are Yukawa couplings,~$A_j$ and~$\tilde A_j$ are dimensionful trilinear couplings, and~$\lambda_{j} $ and~$\tilde \lambda_{j} $ are quartic couplings. We note that all couplings are real, and we exclude off-diagonal couplings such as $\lambda_{ij}S_{i}S_{j}\phi$, which would enable decay channels between the DM candidates.

The interaction Lagrangians~\eqref{LagrangianVector} and~\eqref{LagrangianScalar} must, of course, be supplemented by their free-theory counterparts. In our previous work~\cite{Lankester--Broche:2025rkm}, we also considered contact interactions among scalar DM particles. In the long-range scattering regime, however, their dissipative contributions were found to be subleading compared with those arising from light mediator exchange, a hierarchy we expect to persist beyond the Born approximation.\footnote{For massive emission, the trilinear self-interaction $-A_\phi\phi^3/3!$ of the scalar mediator can also contribute to the dissipative processes, with vacuum stability constraining $A_\phi$ to be at most of order~$m_\phi$~\cite{Veneziano:1972rs}. We assume $A_\phi$ to be sufficiently small for these contributions to be negligible and do not treat them explicitly in this work.} Accordingly, we focus in the remainder of this work on the trilinear couplings between DM particles and the mediator/emitted particle, and discuss in App.~\ref{NRoperatorappendix} the contribution of the quartic couplings present in~\eqref{LagrangianScalar}.

\paragraph{dSIDM scenarios} From the field content introduced above, six principal dSIDM scenarios can be identified. Following our previous work~\cite{Lankester--Broche:2025rkm}, we group them into three classes. First, we consider $V$-emission from either scalar or fermionic DM, for which we adopt the common notation
\begin{align*}
(g_j,m_j) \equiv
\begin{cases}
(Q_{\chi_j}g,m_{\chi_j}) & \text{for} \quad \chi_1\chi_2\to\chi_1\chi_2 V,\\
(Q_{S_j}g,m_{S_j}) & \text{for} \quad S_1S_2\to S_1S_2 V.
\end{cases}
\end{align*}
Second, for $\phi$-emission from fermionic DM, we define
\begin{align*}
(y_j,m_j) \equiv
\begin{cases}
(y_j,m_{\chi_j}) & \text{for} \quad \chi_1\chi_2\to\chi_1\chi_2\phi,\\
(\tilde y_j,m_{\tilde\chi_j}) & \text{for} \quad \tilde\chi_1\tilde\chi_2\to\tilde\chi_1\tilde\chi_2\phi.
\end{cases}
\end{align*}
Finally, for $\phi$-emission from scalar DM, we introduce the notation,
\begin{align*}
(A_j,\lambda_j,m_j) \equiv
\begin{cases}
(A_j,\lambda_j,m_{S_j}) & \text{for} \quad S_1S_2\to S_1S_2\phi,\\
(\tilde A_j,\tilde\lambda_j,m_{\tilde S_j}) & \text{for} \quad \tilde S_1\tilde S_2\to\tilde S_1\tilde S_2\phi.
\end{cases}
\end{align*}

\subsection{Definition of the different kinematic regimes}\label{regimes}

We consider scattering between DM candidates with a relative velocity  \( v_{i}\lesssim 10^{-2} \), see~\cite{Lankester--Broche:2025rkm} for details. This NR assumption, when applied in the center-of-mass (CM) frame of the scattering processes, leads to a separation of scales between the relative incoming three-momentum, \(\Vec{p}_{i}/\mu \sim \mathcal{O}(v_{i})\), and the available CM-energy for the emission of a particle, \(\omega/\mu \sim \mathcal{O}(v_{i}^2) \);~$\mu$ is the reduced mass of the DM scattering pair. Moreover, the typical three-momentum transfer in NR elastic DM scattering is $|\vec k| \sim \mu v_i$.

For processes in which the particle mediating elastic DM scattering is the one emitted, the typical four-momentum transfer $k$ between the DM particles satisfies $\sqrt{-k^2} \simeq |\vec{k}| \sim \mu v_i \gg m_{\phi,V}$, since the mediator mass scales at most as $m_{\phi,V}/\mu = \mathcal{O}(v_i^2)$. Therefore, DM scattering happens in the long-range potential scattering regime. Even in the case of massive emission, we approximate the Yukawa potential by its Coulomb limit,
\begin{equation} \label{yukawapotential}
    V(\vec{r})= \zeta \frac{a_{1}a_{2}}{4\pi |\vec{r}|}, 
\end{equation}
and the dependence on the emitted-particle mass enters only through its on-shell condition in the emission operators~\cite{Wise:2014jva,Petraki:2016cnz}.\footnote{In the systems considered, the relative distance between the DM particles is set by the inverse momentum transfer, $|\vec{r}|\sim 1/(\mu v_{i})$ such that $m_{\phi,V} |\vec{r}| \sim \mathcal{O}(v_{i})$. Massive corrections to the Coulomb potential therefore only enter at higher orders in the NR expansion~\cite{Biondini:2021ccr}. This is consistent with our Born-level derivation~\cite{Lankester--Broche:2025rkm}, where the mass corrections to the exchanged mediator propagator cancel within the dipole and quadrupole emission amplitudes after combining initial- and final-state emission contributions, leaving only the $m_{\phi,V}$-dependence associated with the on-shell emitted state.} Here $|\vec{r}|=|\vec{x}_{1}-\vec{x}_{2}|$ is the relative distance between the DM particles and $a_{j}$ denotes the coupling of the mediator to DM candidates, i.e., $g_{j},y_{j}$ or $A_{j}/2m_{j}$. We define $\zeta=-1\ (+1)$ for scalar (vector) mediation, such that $\zeta\operatorname{sgn}{(a_1 a_2)}=-1\ (+1)$ corresponds to an attractive (repulsive) interaction.

For both attractive and repulsive interactions, we restrict our analysis to dissipative processes between free scattering states. In the attractive case, bound-state formation inevitably introduces an additional dissipative channel that can compete with those derived here; we leave a detailed comparison of the two dissipative processes to future work. We point out that the formalism used below to derive the emission amplitudes can be adapted to dissipative processes involving bound states by replacing the final (and in some cases the initial) Coulomb scattering wave function with the corresponding bound-state wave function; see, e.g.,~\cite{Wise:2014jva,Petraki:2015hla,An:2016gad,Biondini:2021ccr,Beneke:2024nxh}.

The distortion of the initial and final Coulombic scattering states by the potential is characterized by the Sommerfeld parameters,
\begin{equation}
    \nu_{i,f}\equiv -\zeta\frac{a_1a_2}{4\pi v_{i,f}}.
\end{equation}
They are positive (negative) for attractive (repulsive) interactions. Here, $v_{i,f}$ corresponds to the initial/final relative velocities of the DM pair. For the processes considered, in which an energy $\omega$ is radiated, energy conservation implies $v_{f}=v_{i}\sqrt{1-x}$ with $x\equiv 2\omega/(\mu v_{i}^2) $ and the final-state Sommerfeld parameter is given by $\nu_{f}= \nu_{i}/ \sqrt{1-x}$, such that $|\nu_f| \geq |\nu_i|$. Their magnitude measures the ratio of the potential energy, evaluated at the reduced de Broglie wavelength of the relative motion, i.e., $1/(\mu v_{i,f})$, to the kinetic energy scale $\mu v_{i,f}^2$. Accordingly, three kinematic regimes can be delineated:
\begin{enumerate}
    \item \textbf{Born regime}: For $|\nu_{i,f}| \ll 1$, the effect of the potential is weak and can be treated at leading order, which corresponds to a single mediator exchange. The dissipative processes are then perturbative and reduce to the ones provided in~\cite{Lankester--Broche:2025rkm}. However, close to the endpoint energy $x\to 1$, because of the definition of $|\nu_{f}|$, there is inevitably a small energy region where the Born regime fails.
    \item \textbf{Quasi-classical regime:} For $|\nu_{i,f}| \gg 1$, the de Broglie wavelength of the relative motion is a factor $|\nu_{i,f}|$ smaller than the classical Coulombic orbit, $|a_1 a_2|/(4\pi \mu v_{i,f}^2)$.  The relative motion of the DM pair  becomes classical; in this regime, multiple mediator exchanges cannot be neglected and must be resummed. Contact of the full quantum mechanical dissipative rates can then be made with calculations of the radiation emitted by particles moving along classical paths. The corresponding treatment is provided in App.~\ref{Appendixclassical}.
   \item \textbf{Intermediate regime:} For $|\nu_{i,f}| \sim 1$, corresponding to the quantum-to-classical crossover, an exact quantum-mechanical treatment, as developed in this work, becomes mandatory.
\end{enumerate}

Finally, we point out that although we treat the effect of the potential to all orders through the Coulomb wave functions, we consider the emission process itself at leading order. Compared to the similar treatment applied to QED where $\alpha=e^2/4\pi$ is fixed~\cite{Sommerfeld:1951Atombau2,Pradler:2020znn}, the couplings entering the various dSIDM scenarios are a priori free parameters. We thus impose that the latter are perturbative, while allowing for large values of the Sommerfeld parameters. This requires that the conditions $a_j/\sqrt{4\pi}\ll 1$ and~$|\nu_i|=|a_1a_2|/(4\pi v_i)\gtrsim 1$ must be simultaneously satisfied, corresponding to $v_{i}\lesssim |a_{1}a_{2}|/4\pi \ll 1$. This condition can be met at the low velocities characteristic of small-scale structure.

\section{Emission amplitudes} \label{matrixelementssection}
As our goal is to obtain energy-differential cross sections and effective energy loss rates exact to all orders in the Coulomb interaction, we consider the initial (final) DM states $|\varphi_{i(f)}\rangle$  of the dissipative process to satisfy the eigenvalue equation $H_{0}\ket{\varphi_{i (f)}}=E_{i(f)}\ket{\varphi_{i(f)}}$, where $H_0$ is the Hamiltonian of the non-relativistic colliding particle-pair in the presence of a vector- or scalar-mediated force,
\begin{equation} \label{hamiltonien}
    H_{0}= \frac{\Vec{p}_{1}^2}{2m_{1}} + \frac{\Vec{p}_{2}^2}{2m_{2}} +  \frac{\zeta a_{1}a_{2}}{4 \pi|\Vec{x}_{1}-\Vec{x}_{2}|}. 
\end{equation}
Here, $a_{j}=g_{j},y_{j}$, or $A_{j}/2m_{j}$, depending on the model, and $\zeta=-1\ (+1)$ 
for a scalar (vector) mediator. The transition matrix element for the emission of a 
vector $V^{\mu}$ or scalar $\phi$ of energy $\omega$, three-momentum $\vec{q}$  (and of helicity $\Lambda$ for $V^\mu$) is given by
\begin{equation} \label{Smatrix}
\mathcal{T}_{fi}=-2\pi i \delta(E_{i}-E_{f}-\omega)\bra{\varphi_{f}} a(\Vec{q},\Lambda){V}_{\text{int}}\ket{\varphi_{i}},
\end{equation}
where $a^\dagger(\vec{q},\Lambda)|\varphi_f\rangle=|\varphi_{f,V/\phi}\rangle$ defines the final state containing the emitted boson. The interaction potentials ${V}_{\text{int}}$ relevant to the emission processes are model-dependent and include several contributions. 
They are derived directly from the full relativistic theories presented in Sec.~\ref{Models}, by means of Foldy-Wouthuysen-Tani transformations (FWT)~\cite{Foldy:1949wa,Tani:1951trl}. This procedure systematically retains the relativistic corrections that, as will become clear below, contribute at next-to-leading order in the emission amplitudes and therefore cannot in general be neglected. The detailed derivations are deferred to App.~\ref{NRoperatorappendix}, which also discusses the contribution from the scalar DM quartic coupling present in~\eqref{LagrangianScalar}. In what follows, we will omit this contribution. Considering first the case of transverse $V^{(T)}$- and longitudinal $V^{(L)}$-emission, we obtain
\begin{subnumcases} 
{V_{\text{int}}=\label{Vintg}}
 - \sum_{j=1,2}\frac{g_{j}}{m_{j}} \vec{A}^{(T)}(\Vec{x}_{j}) \cdot \vec{p}_{j} &\text{for} \, $\substack{\displaystyle{
S_1 S_2\to S_1 S_2 V^{(T)},}\\[1pt]
\displaystyle{\chi_1 \chi_2\to  \chi_1 \chi_2 V^{(T)}},}$ \label{VintV}\\[3pt]
    -\sum_{j=1,2} g_{j}\left( \frac{\vec{A}^{{(L)}}(\Vec{x}_{j})\cdot \vec{p}_{j}}{m_{j}}  -  A^{{0}} (\Vec{x}_{j}) \right) &\text{for} \, $\substack{\displaystyle{
S_1 S_2\to S_1 S_2 V^{(L)}},\\[1pt]
\displaystyle{\chi_1 \chi_2\to  \chi_1 \chi_2 V^{(L)}}.}$ \label{VintV2}
\end{subnumcases}
Turning to $\phi$-emission, we find
\begin{subnumcases} 
{V_{\text{int}}=\label{Vintg2}}
\sum_{j=1,2} y_{j} \phi(\vec{x}_{j})\left(  1 -\frac{\vec{p}^2_{j}}{2m_{j}^2}   \right) &\text{for} \, $\substack{\displaystyle{
\chi_1 \chi_2\to \chi_1 \chi_2 \phi},\\[3pt]
\displaystyle{\tilde \chi_1 \tilde \chi_2\to \tilde \chi_1 \tilde \chi_2 \phi,}}$ \label{Vintphi1} \\
    \sum_{j=1,2} \frac{A_{j}}{2m_{j}}\phi(\vec{x}_{j})\left(1 -\frac{\vec{p}^2_{j}}{2m_{j}^2} - \frac{1}{m_{j}}V(\vec{r}) \right ) &\text{for} \, $\substack{\displaystyle{
S_1 S_2\to S_1 S_2 \phi},\\[3pt]
\displaystyle{\tilde S_1 \tilde S_2\to \tilde S_1 \tilde S_2 \phi.}}$ \label{Vintphi2}
\end{subnumcases}
Here $\Vec{A}^{{(T,L)}}(\Vec{x}_{j})$ and $A^{0}(\Vec{x}_{j})$ are the spatial and time components of the vector field operator and $\phi(\vec{x}_{j})$ of the scalar field operator, all in the interaction picture, with the time-dependence already factored out; $\vec x_j$ ($\vec p_j$) are the particle coordinates (three-momenta) participating in the emission process.

\paragraph{Center-of-mass frame}
We evaluate~\eqref{Smatrix} in the center-of-mass frame (CM). We define
$\Vec{P}=\Vec{p}_{1}+\Vec{p}_{2}=0$ as the CM momentum, $\vec{p}_{i}=\mu (\vec{p}_{1}/m_{1}-\vec{p}_{2}/m_{2})$ and $\vec{p}_{f}=\mu (\vec{p}_{3}/m_{1}-\vec{p}_{4}/m_{2})$, as the DM particles’ respective initial and final relative momenta,  $\mu = m_{1}m_{2}/(m_{1} + m_{2})$ as the reduced mass, and \( \vec{r}=\vec{x}_{1}-\vec{x}_{2}, \, \vec{X}= \mu \left({\vec{x}_{1}/m_{2}} + {\vec{x}_{2}/m_{1}} \right) \) as the CM coordinates. In this frame, the motion of the CM can be separated as $\braket{\vec{X},\vec{r}}{\varphi_{i}}=e^{i\vec{P}\cdot \vec{X}} \chi^{(+)}_{\vec p_i}(\vec r)$ where $\chi^{(+)}_{\vec p_i}(\vec r)$ is the Coulomb scattering wave function of the relative motion, given explicitly in~\eqref{fulliniandfina} below. Using the definitions of the interaction potentials~\eqref{Vintg}--\eqref{Vintg2}, the $\mathcal{T}$-matrix elements, up to the energy-conserving delta function and the factor $-2\pi i$, take the form
\begin{equation} \label{M}
   \mathcal{T}_{fi} \propto \frac{a_{1}}{\sqrt{2 \omega}}\bra{\varphi_{\bar f}}  e^{-{i \mu \Vec{r} \cdot \Vec{q} }/{m_{1}}} \mathcal{O}_{1} \ket{\varphi_{i}} + \frac{a_{2}}{\sqrt{2 \omega}}\bra{\varphi_{\bar f}}  e^{ {i \mu \Vec{r} \cdot \Vec{q} }/{m_2}} \mathcal{O}_{2} \ket{\varphi_{i}},
\end{equation}
where the operators $\mathcal{O}_{j}$ are model-dependent and discussed in detail below. The overall phase \( e^{-i \vec{q} \cdot \vec{X}} \) has been absorbed into the final state as $ \bra{\varphi_ {\bar f}} = \bra{\varphi_f} e^{-i \vec{q} \cdot \vec{X}}$. This
corresponds to a final state with energy \( E_{\bar{f}} = E_f - |\vec{q}|^2 / (2(m_{1}+m_{2})) \), that is, to $E_{f}$ minus the recoil kinetic energy transferred to the system by the emitted particle. This recoil energy is negligible in most of the NR system, such that \( E_{\bar{f}} - E_i \simeq -\omega \); we retain the full expression for generality here.

\subsection{Dipole vs. quadrupole emission} \label{NRhierarchyofscales}
The separation of scales arising from the NR framework introduced in Sec.~\ref{regimes} naturally establishes a power counting scheme in the incoming relative velocity $v_i$. The latter allows us to expand the transition amplitude~\eqref{M} in powers of $v_i$, retaining only the leading- and next-to-leading-order terms. This expansion involves two types of contributions. First, the plane-wave factors of the radiated field are expanded in multipoles, generating powers of $\vec r\cdot\vec q\sim v_i\ll 1$, with successive terms scaling as $1$, $\mathcal O(v_i)$, and $\mathcal O(v_i^2)$. Second, depending on the model, the operators $\mathcal O_j$ contain terms scaling up to~$\mathcal O(v_i^2)$. These two contributions must be consistently combined at each order in~$v_i$ to construct the emission operators. As a general result, the dominant scaling of the
latter is of order $\mathcal{O}(v_{i})$ and produces dipole transitions, while the next-to-leading order scales as~$\mathcal{O}(v_{i}^2)$ and is associated in this work with quadrupole transitions. 

In the remainder of this section, we discuss this decomposition for each model explicitly at the level of the reduced matrix element $\mathcal M$, which is obtained from~\eqref{M} by integrating over the CM coordinate $d^3\vec X$,
\begin{equation}
    \mathcal T_{fi} = -i(2\pi)^4 \delta(E_{i}-E_{f}-\omega)\delta^{(3)}(\vec{p}_{1}+\vec{p}_{2}-\vec{p}_{3}-\vec{p}_{4}-\vec{q}) \mathcal{M}.
\end{equation}
Importantly, $\mathcal M$ is expressed entirely in terms of the initial and final scattering states of the relative motion of the DM pair in the CM frame, denoted by $\ket{i}$ and $\ket{f}$, with wave functions $\braket{\vec{r}}{i}=\chi^{(+)}_{\vec{p}_{i}}(\vec{r})$ and $\braket{\vec{r}}{f}=\chi^{(-)}_{\vec{p}_{f}}(\vec{r})$.

\subsubsection{Scalar emission} \label{SectionscalaremissionQMamplitude}

We begin with $\phi$-emission. The leading-order emission operator arises exclusively from the multipole expansion of the radiated field, while at next-to-leading order, contributions from the operators $\mathcal{O}_j$ must also be taken into account. Accordingly, although the leading-order contributions to the emission amplitudes coincide for scalar and fermionic DM candidates, differences arise at next-to-leading order. A similar observation was made in~\cite{Petraki:2016cnz}.
\paragraph{Fermionic DM} In the case of fermionic DM candidates, Dirac and Majorana yield identical emission operators in the long-range scattering regime considered here (see App.~\ref{NRoperatorappendix}). 
Using~\eqref{Vintphi1}, the operator entering~\eqref{M} is given by
\begin{equation} \label{Operatorchiphi}
\mathcal{O}_{j}=
  1 -  \frac{\vec{p}^2}{2m_{j}^2}, 
\end{equation}
where $\vec p=-i\vec\nabla_r$ denotes the relative momentum operator acting on the initial-state wave function. Multiplying~\eqref{Operatorchiphi} by the first three terms of the multipole expansion of the plane-wave factor of the $\phi$-field yields
\begin{equation} \label{Mscalar}
  \mathcal{M} \simeq  -\frac{i \mu}{\sqrt{2\omega}}\left(\frac{y_{1}}{m_{1}}- \frac{y_{2}}{m_{2}}\right) \bra{ f} \Vec{r}\cdot \Vec{ q }\ket{i}
    -\frac{\mu^2}{2\sqrt{2\omega}}\left(\frac{y_{1}}{m_{1}^2}+ \frac{y_{2}}{m_{2}^2}\right) \bra{f}(\Vec{r}\cdot \Vec{q} )^2 + \left(\frac{\vec{p}}{\mu}\right)^2 \ket{i}.
\end{equation}
The first component, which cancels in the case of equal coupling-to-mass ratios, is identified as a dipole transition and is in agreement with~\cite{2303.00778}. The second component is composed of a purely quadrupole operator plus an additional component coming from relativistic corrections, in agreement with the emission operator used in~\cite{Wise:2014jva,An:2016kie,Biondini:2021ccr}. Throughout this paper, we refer to the entire second part of the amplitude as ``quadrupole emission'', with this terminology reflecting the relative {\it velocity ordering} rather than a specific tensorial structure.

\paragraph{Scalar DM} Similarly to the previous case, real and complex scalar DM candidates have the same emission operators in the long-range scattering regime considered here (cf. App.~\ref{NRoperatorappendix}). We point out that the strength of interaction in this dissipative scenario is measured by the dimensionless coupling constant $A_j/m_j$. Hence, when we speak of (vanishing of) ``coupling-to-mass'' ratios to delineate dipole from quadrupole emission, we mean the combination $A_1/m_1^2 - A_2/m_2^2$. 

Starting from~\eqref{Vintphi2}, we use the Schrödinger equation and the orthogonality of the initial and final states to express the potential contribution in terms of the squared momentum operator. The resulting operator to be used in~\eqref{M} reads
\begin{equation}
\mathcal{O}_{j}= 1 -  \frac{\vec{p}^2}{2m_{j}^2} + \frac{\vec{p}^2}{2\mu m_{j}}. 
\end{equation}
Multiplying this operator by the first three terms of the expansion of the exponential factors in~\eqref{M}, we obtain
\begin{equation} \label{Mscalar2}
\begin{aligned}
  \mathcal{M} \simeq &  -\frac{i \mu}{\sqrt{2\omega}}\left(\frac{A_{1}}{2m_{1}^2}- \frac{A_{2}}{2m_{2}^2}\right)\bra{ f} \Vec{r}\cdot \Vec{ q } + \frac{i\Delta_{12}\,\vec{p}^2}{2\mu m_{1}m_{2}}  \ket{i} \\&
   -\frac{\mu^2}{2\sqrt{2\omega}}\left(\frac{A_{1}}{2m_{1}^3}+ \frac{A_{2}}{2m_{2}^3}\right) \bra{f}(\Vec{r}\cdot \Vec{q} )^2 - \left(\frac{\vec{p}}{\mu}\right)^2 \ket{i}, \\
\end{aligned}
\end{equation}
where $\Delta_{12}=m_{1}-m_{2}$. The first term, which dominates processes for distinguishable particles with unequal coupling-to-mass ratios, is composed of the same dipole operator as its fermionic counterpart, plus an additional relativistic correction term. The latter is velocity-suppressed relative to the leading dipole term, and cancels in the case of equal coupling-to-mass ratios, where the quadrupole contributions become relevant. We thus neglect it in the rest of this work. The second component consists of a purely quadrupole operator plus an additional term arising from relativistic corrections. We emphasize that the relative sign between these two contributions is \textit{opposite} to that of their fermionic counterparts. When combined, the two contributions arising from relativistic corrections reproduce the ones obtained in~\cite{Petraki:2015hla}.

\subsubsection{Vector emission}
In the case of $V$-emission, both scalar and fermionic DM candidates have the same matrix elements; see App.~\ref{NRoperatorappendix} for more details. 
The emission operators are composed of the multipole expansion of the radiated field and the operator~$\mathcal{O}_{j}$, which, in contrast to their $\phi$-emission counterparts, contains no relativistic corrections at quadrupole order. Nevertheless, differences arise between transverse and longitudinal modes at the level of the emission amplitudes, as discussed below.

\paragraph{Transverse emission}
While the case of massless transverse emission has already been studied in the context of electrodynamics~\cite{Weinberg_2015,Pradler:2020znn}, here we extend the treatment to massive $V$-emission, where $|\vec{q}|^2=\omega^2 -m_{V}^2 $. The operator associated with the interaction~\eqref{Vintg} is
\begin{equation}
    \mathcal{O}_{1}=- \frac{\vec{e}^{*} \cdot \vec{p}}{m_{1}}, \quad \mathcal{O}_{2}= \frac{\vec{e}^{*} \cdot \vec{p}}{m_{2}}
\end{equation}
which, combined with the first two terms of the expansion of the exponential factors in~\eqref{M}, leads to
\begin{equation} \label{Mvector}
    \mathcal{M} \simeq -\frac{1}{\sqrt{2 \omega}}\left(\frac{g_{1}}{m_{1}}- \frac{g_{2}}{m_{2}}\right) \bra{f}  \vec{e}^{*}  \cdot \Vec{p}  \ket{i} +i\frac{\mu}{\sqrt{2 \omega}}\left(\frac{g_{1}}{m_{1}^2}+ \frac{g_{2}}{m_{2}^2}\right)  \bra{f} (\vec{r}\cdot \Vec{q} )(\vec{e}^{*} \cdot \vec{p} )\ket{i} 
    .
\end{equation}
The first term describes the equivalent of {\it electric dipole} radiation and cancels in the case of equal charge-to-mass ratios. 
In our setting, the second term in~\eqref{Mvector} corresponds to \textit{electric quadrupole radiation}, while any spin-dependent contributions are $v_{i}$-suppressed.\footnote{Including spin effects introduces additional interactions, in particular the magnetic moment interaction~$V_{\text{int}}^{\prime}=-\sum_{j} \boldsymbol{\mu}_{j} \cdot \left( \nabla \times \, \vec{A}(\vec{x}_{j}) \right)$, where $|\boldsymbol\mu_{j}|=g_{j}/(2m_{j})$ for a spin-$1/2$ particle. In an NR system, however, the latter can be neglected compared to electric ones both at dipole and quadrupole order~\cite{Gould:1981an}. The same applies to spin-orbit contributions, as discussed in App.~\ref{NRoperatorappendix}.} 

\paragraph{Longitudinal emission} 
For the longitudinal modes, using in~\eqref{VintV2} the following definition of the longitudinal polarization vector,
\begin{equation}
    \varepsilon^{\mu*}_{L}=\frac{1}{m_{V}}\left(|\vec{q}|,\omega \frac{\vec{q}}{|\vec{q}|}\right),   
\end{equation}
the operator to be used in~\eqref{M} reads
\begin{equation}
    \mathcal{O}_{1}= \varepsilon_{L}^{0*} - \frac{\boldsymbol{\vec{\varepsilon}}_{L}^{*} \cdot \vec{p}}{m_{1}},\quad \mathcal{O}_{2}=\varepsilon_{L}^{0*} + \frac{\boldsymbol{\vec{\varepsilon}}_{L}^{*} \cdot \vec{p}}{m_{2}} .
\end{equation}
Accordingly, the emission amplitude can be decomposed into two contributions,
\begin{equation}
    \mathcal{M}^{L}= \varepsilon_{L}^{0*}\mathcal{M}^{0} - \varepsilon_{L}^{a*}\mathcal{M}^{a}.
\end{equation}
The time-like contribution is obtained
from the $\phi$-emission matrix elements~\eqref{Mscalar} or~\eqref{Mscalar2} multiplied by $|\vec q|/m_V$, upon omitting the terms arising from relativistic corrections.
Similarly, the spatial contribution $\varepsilon_L^{i*}\mathcal M^i$ is
obtained by multiplying the $V^{(T)}$-emission amplitude~\eqref{Mvector} by an overall factor $-\omega/m_V$, and applying the
replacement $\vec e^{*}\to \hat q$. Adding these two parts, and using the canonical relation between the $\vec{r},\vec{p}$-operators given in App.~\ref{AppendixA}, we obtain
\begin{equation} \label{MVL}
\mathcal{M}^{L}=  \left( \frac{m_{V}}{|\vec{q}|}\right)\frac{\mu}{\sqrt{2\omega}} \left[ i  \left(\frac{g_{1}}{m_{1}}- \frac{g_{2}}{m_{2}}\right)  \bra{ f} \Vec{r}\cdot \Vec{ q }\ket{i}  + \frac{  \mu }{2}\left(\frac{g_{1}}{m_{1}^2}+ \frac{g_{2}}{m_{2}^2}\right)  \bra{ f} (\Vec{r}\cdot \Vec{ q })^2\ket{i}  \right].
\end{equation}
The prefactor is consistent with~\cite{An:2016gad}, which studies annihilation processes with massive vector emission and bound states at dipole order. We extend their relations to quadrupole emission.

\subsubsection{Universality in the emission amplitudes} \label{Universalityemissionamplitude}
The universality of the dipole matrix element for massless emission follows straightforwardly from the fact that the first terms in~\eqref{Mscalar}, \eqref{Mvector}, and~\eqref{MVL} are governed by the same operator, upon using the relation~\eqref{relationoperators1}. By contrast, higher-order terms display a richer pattern. Nevertheless, as shown at the Born level in our previous work~\cite{Lankester--Broche:2025rkm}, $V^{(L)}$-emission and the massive part of $\phi$-emission share a common component in their emission amplitudes. In what follows, we recover these Born-level relations in terms of the emission operators derived above,  which are valid in all kinematic regimes.

\paragraph{Dipole order} Considering first massive dipole emission, from~\eqref{Mscalar} and~\eqref{Mscalar2} for $\phi$-emission, and~\eqref{MVL} for $V^{(L)}$-emission, we obtain
\begin{equation} \label{F4}
\mathcal{M}_{\mathcal{D}}^{L}= - \frac{m_{V}}{|\vec{q}|}\mathcal{M}^{\phi}_{\mathcal{D}},
 \end{equation}
where the superscripts denote the type of emission.
A comment is in order here. Although the dipole amplitudes are generated by a universal operator, the model dependence of the dipole prefactor must be accounted for when considering this universality, as well as the equality~\eqref{F4}. In particular, for particle--antiparticle scattering, the underlying $U(1)$ symmetry imposes $g_1=-g_2$ for $V$-emission, in contrast to the scalar case. For this scattering, the dipole contribution dominates transverse and longitudinal $V$-emission, while it cancels for $\phi$-emission.

\paragraph{Quadrupole order} Turning now to quadrupole order, a first relation can be inferred
between $\phi$-emission from scalar and fermionic DM, by decomposing the emission amplitudes~\eqref{Mscalar} and~\eqref{Mscalar2} as %
\begin{equation}
\begin{aligned}
  \mathcal{M}_{\mathcal{Q}}^{\phi} %
  &=  -
  \frac{\mu^2 }{2\sqrt{2\omega}}\left(\frac{a_{1}}{m_{1}^2}+ \frac{a_{2}}{m_{2}^2}\right) \bra{f} \omega^2(\Vec{r}\cdot \hat{q} )^2  \pm  \left( \frac{\vec{p}}{\mu} \right)^2 \ket{i} + \Delta \mathcal{M}_{\mathcal{Q}}(m_{\phi}),
\end{aligned}
\end{equation}
where the relative sign is negative for scalar DM and positive for fermionic DM, with $a_j=A_j/(2m_j)$ and $a_j=y_j$, respectively. The mass-dependent contributions are collected in
\begin{equation} \label{massivecorrectionquad}
    \Delta \mathcal{M}_{\mathcal{Q}}(m_{\phi})= \frac{m_{\phi}^2}{2\sqrt{2\omega}}\left(\frac{a_{1}}{m_{1}^2}+ \frac{a_{2}}{m_{2}^2}\right)\mu^2 \bra{f}(\Vec{r}\cdot \hat{q} )^2\ket{i}.
\end{equation}
This decomposition illustrates that, while the massless contribution is model-dependent, the mass-dependent terms are governed by the same operator for both fermionic and scalar DM candidates. Furthermore, the quadrupole part of longitudinal $V$-emission~\eqref{MVL} can be expressed as
\begin{equation} \label{LphiQ}
    \mathcal{M}_{\mathcal{Q}}^{L}= \frac{m_{V}|\vec{q}|}{m_{\phi}^2} \Delta\mathcal{M}_{\mathcal{Q}},
\end{equation}
showing that the massive emission operator in~\eqref{massivecorrectionquad} also gives rise to $V^{(L)}$-emission. Once squared and averaged over the direction of the emitted particle, the mass-dependent terms lose this model independence, as cross terms with the massless contributions arise.

The relations~\eqref{F4} and~\eqref{LphiQ} are in agreement with our previous Born analysis~\cite{Lankester--Broche:2025rkm}.\footnote{
The apparent sign difference between~(F.25) and (F.26) of~\cite{Lankester--Broche:2025rkm} and~\eqref{F4} and~\eqref{LphiQ}
originates from the Born-level sign flip of the amplitude induced by changing the nature of the exchanged
particle, or equivalently, the potential~\eqref{yukawapotential}. 
} These relations are also consistent with the conservation of the current in the $V$-emission considered in this work, which ensures that the Ward identity
holds~\cite{Kribs:2022gri}. Indeed, once applied to the emission amplitude contracted with the longitudinal polarization vector, the latter yields 
\begin{equation} \label{ward2}
 \mathcal{M}^{L} =  \varepsilon_{L}^{\mu *} \mathcal{M}_{\mu}
= -\frac{m_{V}}{\omega} \oldhat{{q}}^{a}\mathcal{M}^{a} = - \frac{m_{V}}{|\vec{q}|} \mathcal{M}^{0}.
\end{equation}

Finally, we emphasize that for $V^{(T)}$-emission, although the massive terms also arise from the same quadrupole operator as for the other models, the transversality condition eliminates certain contributions to the emission amplitude, leading to the absence of analogous relations.

\section{Exact QM treatment} \label{sectionfullQMtreatment}

In this section, we derive the squared emission amplitudes and the energy-differential cross sections $\omega {d \sigma}/{d \omega }$ to all orders in the colliding particle-pair interaction, i.e., for arbitrary values of $|\nu_{i,f}|$. In the CM frame, the NR formula reads
\begin{equation} \label{crosssection}
    \omega \frac{d \sigma}{d \omega } = \frac{\mu^2 \omega^3 }{4\pi^3} \sqrt{1-\frac{m_{\phi,V}^2}{\omega^2}} \sqrt{1-\frac{2\omega}{\mu v_{i}^2}} \int d\cos{\theta} \langle |\mathcal{M}_{I}|^2 \rangle_{\vec{\hat{q}}},
\end{equation}
where $\cos \theta=\vec{p}_{i}\cdot \vec{p}_{f}/|\vec{p}_{i}||\vec{p}_{f}|$, with $\theta$ the scattering angle between the incoming and outgoing relative momenta, and the subscript $I=\mathcal{D,Q}$ denotes dipole and quadrupole emission, respectively. 
The integration range in $\cos{\theta}$ is $[-1,1]$ for distinguishable particles and $[0,1]$ for identical particle scattering; the latter is equivalent to integrating over the full range and including a symmetry factor of $1/2$ instead.
The squared matrix element is averaged over the direction of the emitted particle,
\begin{equation}
    \langle |\mathcal{M}_{I}|^2 \rangle_{\vec{\hat{q}}}=\frac{1}{4\pi}\int d\Omega_{\vec{q}} \, |\mathcal{M}_{I}|^2,
\end{equation}
where, for $V$-emission, the sum over the polarizations of the emitted particle is implicit.

We consider both dipole and quadrupole emission, as defined in Sec.~\ref{matrixelementssection}, treating distinguishable and identical particle scattering separately in the quadrupole case.
The initial and final states entering the emission amplitudes are taken to be the Coulomb wave functions~\cite{Landau:1981wop},
\begin{equation} \label{fulliniandfina}
    \begin{aligned}
 \chi_{\vec{p}_{i}}^{(+)}(\vec{r}) &= \Gamma(1-i\nu_{i})e^{\frac{\pi}{2}\nu_{i}}e^{i\vec{p}_{i}\cdot\vec{r}}{}_1F_{1}\left(i\nu_{i},1;i\left(|\vec{p}_{i}||\vec{r}|-\vec{p}_{i}\cdot\vec{r}\right)\right), \\
    \chi_{\vec{p}_{f}}^{(-)}(\vec{r})&= \Gamma(1+i\nu_{f})e^{\frac{\pi}{2}\nu_{f}}e^{i\vec{p}_{f}\cdot\vec{r}}{}_1F_{1}\left(-i\nu_{f},1;-i\left(|\vec{p}_{f}||\vec{r}|+\vec{p}_{f}\cdot\vec{r}\right)\right),
        \end{aligned}
\end{equation}
where $\chi^{(-)}_{\vec{p}}= \chi^{(+)*}_{-\vec{p}}$. For distinguishable particle scattering, these states enter directly in the emission amplitudes, while in the case of identical particles, the corresponding initial and final states are obtained by the appropriate (anti)symmetrized linear combinations of the Coulomb wave functions with momenta $\vec p$ and $-\vec p$. Note that both wave functions depend explicitly on the Sommerfeld parameters defined in Sec.~\ref{regimes}. 

\paragraph{Nordsieck integral}
The key ingredient of the exact treatment is the Nordsieck integral~\cite{Nordsieck:1954zz},  
\begin{equation} \label{In}
   \mathcal{I}_{N}  (\lambda,\vec{k},\vec{p}_{i},\vec{p}_{f}) =  \int d^3r\, \frac{1}{|\vec{r}|} e^{i\vec{k}\cdot\vec{r} -\lambda |\vec{r}| }{}_1F_{1}\left(i\nu_{i},1;i\left(|\vec{p}_{i}||\vec{r}|-\vec{p}_{i}\cdot\vec{r}\right)\right) {}_1F_{1}\left(i\nu_{f},1;i\left(|\vec{p}_{f}||\vec{r}|+\vec{p}_{f}\cdot\vec{r}\right)\right), 
   \end{equation}
from which both dipole and quadrupole emission amplitudes can be obtained analytically by applying the appropriate differential operators. Its closed-form expression is given by
\begin{equation} \label{Nordsieckclosedform}
    \mathcal{I}_{N} (\lambda,\vec{k},\vec{p}_{i},\vec{p}_{f}) =\frac{2 \pi}{\eta_{1}}e^{-\pi \nu_{i}}\left(\frac{\eta_{1}}{\eta_{3}}\right)^{i\nu_{i}} \left(\frac{\eta_{3} + \eta_{4} }{\eta_{3}}\right)^{-i\nu_{f}} \, {}_2F_{1}\left(1-i\nu_{i},i\nu_{f};1;\frac{\eta_{1}\eta_{4}-\eta_{2}\eta_{3}}{\eta_{1}(\eta_{3}+\eta_{4})}\right)
\end{equation}
with
\begin{equation}
    \begin{aligned}
     \eta_{1}=\frac{|\vec{k}|^2+\lambda^2}{2},&\quad
        \eta_{2}=\vec{p}_{f}\cdot\vec{k} -i \lambda|\vec{p}_{f}|, \\
        \eta_{3}=\vec{p}_{i}\cdot\vec{k} + i \lambda|\vec{p}_{i}| -\eta_{1},&\quad 
        \eta_{4}=|\vec{p}_{i}||\vec{p}_{f}| + \vec{p}_{i}\cdot \vec{p}_{f}-\eta_{2}.
    \end{aligned}
\end{equation}
Here, $\vec{p}_{i},\,\vec{p}_{f}$ and $\vec{k}$ are treated as independent variables.

\subsection{Dipole emission}
In order to derive the dipole emission amplitude for all the models defined in Sec.~\ref{matrixelementssection}, and subsequently the energy-differential cross section, we define a common dipole transition vector integral
\begin{equation} \label{dipolematrixuniversela}
    D_{fi}^{a}=  \int d^3r\ \chi^{(-)*}_{\vec{p}_{f}}(\vec{r})p^{a}  \chi^{(+)}_{\vec{p}_{i}}(\vec{r}) 
\end{equation}
which, upon using the relation~\eqref{relationoperators1} for the $\phi$-emission amplitudes, allows us to write the different emission amplitudes as,
\begin{equation} \label{definitionemissiondipole}
\begin{aligned}
 \mathcal{M_D} = \frac{1}{\sqrt{2\omega}}   \left(\frac{a_{1}}{m_{1}}-\frac{a_{2}}{m_{2}}\right)\times 
 \begin{cases}
     \displaystyle{  -\, D_{fi}^{a}\, e^{*a} } 
     & \text{for $V^{(T)}$-emission}, \\[10pt]
      \displaystyle{ -   \frac{m_{V}}{ |\vec q| \omega}\, D_{fi}^{a}\, q^{a}  }  
     & \text{for $V^{(L)}$-emission},  \\[10pt]
     \displaystyle{ \frac{1}{\omega}    \, D_{fi}^{a}\, q^{a} } 
     &  \text{for $\phi$-emission.} 
 \end{cases}
\end{aligned}
\end{equation}

The derivation of the dipole transition vector~\eqref{dipolematrixuniversela}
is a standard textbook calculation in the case of transverse $V$-emission; see, e.g.,~\cite{Berestetskii:1982qgu,Pradler:2020znn}. For the models considered in this work, the
only departure from this standard result enters through the squaring and angular averaging over
the direction of the emitted particle of the emission amplitudes defined in~\eqref{definitionemissiondipole}. We therefore briefly outline the
derivation of~\eqref{dipolematrixuniversela} and refer the reader to~\cite{Berestetskii:1982qgu} for a detailed calculation.

Using the initial and final states~\eqref{fulliniandfina}, corresponding to the case of distinguishable particle scattering where dipole emission is the relevant process, 
the dipole transition vector integral~\eqref{dipolematrixuniversela} can be expressed using the Nordsieck integral~\eqref{In} as 
\begin{equation} 
    D_{fi}^{a}=
    B_{i} B_{f} \lim_{\lambda\to 0} \, \left[ i |\vec{p}_{i}| \nabla^{a}_{\vec{p}_{i}} - p_{i}^{a}\partial_{\lambda} \right] \mathcal{I}_{N}  (\lambda,\vec{k},\vec{p}_{i},\vec{p}_{f}),
\end{equation}
where $B_{i,f}=e^{\frac{\pi}{2}\nu_{i,f}}\Gamma(1-i\nu_{i,f})$. After acting on~\eqref{In}, the contribution from the second term in brackets is proportional to the overlap of the initial and final states and, therefore, vanishes by orthogonality. The remaining contribution can be evaluated using the closed-form solution~\eqref{Nordsieckclosedform}  and the hypergeometric identities
collected in App.~\ref{hypergeomtricfunctionproperties},  yielding~\cite{Berestetskii:1982qgu,Pradler:2020znn}
\begin{equation} \label{Daif}
\begin{aligned}
   D_{fi}^{a} =&
   \frac{-i  8\pi  B_{i} B_{f} e^{-\pi \nu_{i}}}{(|\vec{p}_{i}|-|\vec{p}_{f}|)^2(|\vec{p}_{i}|+|\vec{p}_{f}|)^2} \left[\frac{|\vec{p}_{i}|-|\vec{p}_{f}|}{|\vec{p}_{i}|+|\vec{p}_{f}|}(1-z)\right]^{i(\nu_{i}+\nu_{f})-1} \\
    &\times \left[i\nu_{i}|\vec{p}_{i}|F(z)k^{a}-(1-z)(|\vec{p}_{f}|p_{i}^{a}- |\vec{p}_{i}|p_{f}^{a})F'(z)\right],
\end{aligned}
\end{equation}
where $\vec k=\vec p_i-\vec p_f$ is to be imposed only after carrying out the
differentiation. Finally, we define the variable $z=-2(|\vec{p}_{i}||\vec{p}_{f}|-\vec{p}_{i}\cdot \vec{p}_{f})/(|\vec{p}_{i}|-|\vec{p}_{f}|)^2$, 
and introduce the shorthand notations,
\begin{equation}
    F(z)\equiv {}_2F_{1}\left(i\nu_{f},i\nu_{i};1;z\right), \quad F'(z)= \frac{d}{dz} \, {}_2F_{1}\left(i\nu_{f},i\nu_{i};1;z\right).
\end{equation}

\subsubsection{Squared dipole emission amplitudes}
With the dipole transition integral~\eqref{Daif} at hand, it is straightforward to obtain the (polari\-zation-summed) squared and angular-averaged expressions of the emission amplitudes~\eqref{definitionemissiondipole}, including the case of massive emission.
The identities needed to carry out the angular averaging are
\begin{align} \label{averageqrelations}
    \left\langle \oldhat q^a \oldhat q^b \right\rangle_{\Hat q} = \frac{1}{3} \delta^{ab} & \quad \text{for $\phi$ and $V^{(L)}$-emission}, \\
    \left\langle \sum_{\Lambda=1,2} e_{(\Lambda)}^a  e_{(\Lambda)}^{*b} \right\rangle_{\Hat q} = \frac{2}{3}\delta^{ab}& \quad \text{for $V^{(T)}$-emission}, \label{averageqrelationsvector}
\end{align}
with the sum over the transverse polarization states in the second expression.
Accordingly, the squared and angular-averaged dipole emission amplitudes read
\begin{equation} \label{dipolesquaredmatrixelement}
\begin{aligned}
    \langle |\mathcal{M}_{\mathcal{D}}|^2 \rangle_{\hat{q}}=&f_{\phi,V} C_{\phi,V}\mathcal{F}_{\mathcal{D}}^2 \frac{ 2   \mu^2 S_{i} S_{f} }{3 \omega(|\vec{p}_{i}|-|\vec{p}_{f}|)^4(|\vec{p}_{i}|+|\vec{p}_{f}|)^2 } \left[-z \frac{|F'(z)|^2}{\nu_{i}\nu_{f}} + \frac{|F(z)|^2}{1-z}  \right. \\& + \left. \left( \frac{\nu_{i}+\nu_{f}}{\nu_{i}\nu_{f}}\right)\frac{i z  \left(F(z) F^{\prime *}(z)-F^{*}(z)F^{\prime }(z) \right)}{2(1-z)}\right],
    \end{aligned}
\end{equation}
where
we define the dipole prefactors $f_{\phi,V}$ and $C_{\phi,V}$ in agreement with \cite{Lankester--Broche:2025rkm}, as
\begin{equation} \label{prefactordipole}
\begin{aligned}
\left\{ f_{\phi,V},C_{\phi,V},\mathcal{F_D} \right\}  = 
 \begin{cases}
     \displaystyle{ \left\{2,\, 1+\frac{m_{V}^2}{2\omega^2},\, g_{1}g_{2} \left( \frac{g_{1}}{m_{{1}}} -  \frac{g_{{2}}}{m_{{2}}}  \right) \right \} } 
     & \text{for } \ \substack{\displaystyle{
\chi_1 \chi_2\to \chi_1 \chi_2 V},\\[5pt]
\displaystyle{S_1 S_2\to S_1 S_2 V},
} \\[15pt]
     \displaystyle{ \left\{1, 1- \frac{m_{\phi}^2}{\omega^2},\, y_{{1}}y_{{2}} \left( \frac{y_{1}}{m_{{1}}} -  \frac{y_{2}}{m_{{2}}}  \right) \right\} } 
    & \text{for } \ \substack{\displaystyle{
\chi_1 \chi_2\to \chi_1 \chi_2 \phi},\\[5pt]
\displaystyle{\tilde \chi_1 \tilde \chi_2\to \tilde \chi_1 \tilde \chi_2 \phi},
} \\[15pt]
     \displaystyle{ \left\{1,\, 1- \frac{m_{\phi}^2}{\omega^2},\, \frac{1}{8} \frac{A_{1}}{m_{{1}}} \frac{A_{ {2}} }{m_{{2}}}
     \left(\frac{A_{1}}{m_{1}^2}-\frac{A_{2}}{m_{2}^2} \right) \right\} }  
      & \text{for } \ \substack{\displaystyle{
S_1 S_2\to S_1 S_2 \phi},\\[2pt]
\displaystyle{\tilde S_1 \tilde S_2\to \tilde S_1 \tilde S_2 \phi}.
}
 \end{cases}
\end{aligned}
\end{equation}
From~\eqref{dipolesquaredmatrixelement}, it is easily inferred that all the dissipative models considered share a universal dipole structure up to the factor $f_{\phi,V}$ that reflects the difference arising at the level of the angular averaging between the two types of emissions. This universality also extends to massive emission,
where the two emission cases differ only by the overall factors $C_{\phi,V}$. The latter are consistent with previous
results obtained in the Born regime for $\phi$-emission from Dirac fermions
$\chi$~\cite{2303.00778,2303.03123}, as well as with our previous Born-level
analysis~\cite{Lankester--Broche:2025rkm} for the other dissipative models.

Finally, in~\eqref{dipolesquaredmatrixelement} we have introduced\footnote{These factors arise when squaring the emission amplitudes
\begin{equation}\label{nurelation}
     |B_{i,f}|^2= e^{\pi\nu_{i,f}}|\Gamma(1-i\nu_{i,f})|^2= \frac{e^{\pi\nu_{i,f}}\nu_{i,f} \pi}{\sinh{\pi \nu_{i,f}}}= \frac{-2 \pi \nu_{i,f}}{e^{-2\pi \nu_{i,f}}-1}.
 \end{equation}} the initial and final Sommerfeld factors $S_{i,f}$,
\begin{equation}
    \begin{aligned}
S_{i}&=e^{-2\pi\nu_{i}}|\chi^{(+)}_{\vec{p}_{i}}(0)|^2=\frac{2\pi \nu_{i}}{e^{2\pi\nu_{i}}-1},\\
S_{f}&=|\chi^{(-)}_{\vec{p}_{f}}(0)|^2=\frac{-2\pi \nu_{f}}{e^{-2\pi\nu_{f}}-1},
    \end{aligned}
\end{equation}
which encode the distortion of the initial and final scattering states induced
by the Coulomb potential near the origin. 

\subsubsection{Energy-differential cross section} \label{subsectioncsdipole}

\begin{figure} 
    \centering
    \makebox[\linewidth][c]{%
    \includegraphics[width=1\linewidth]{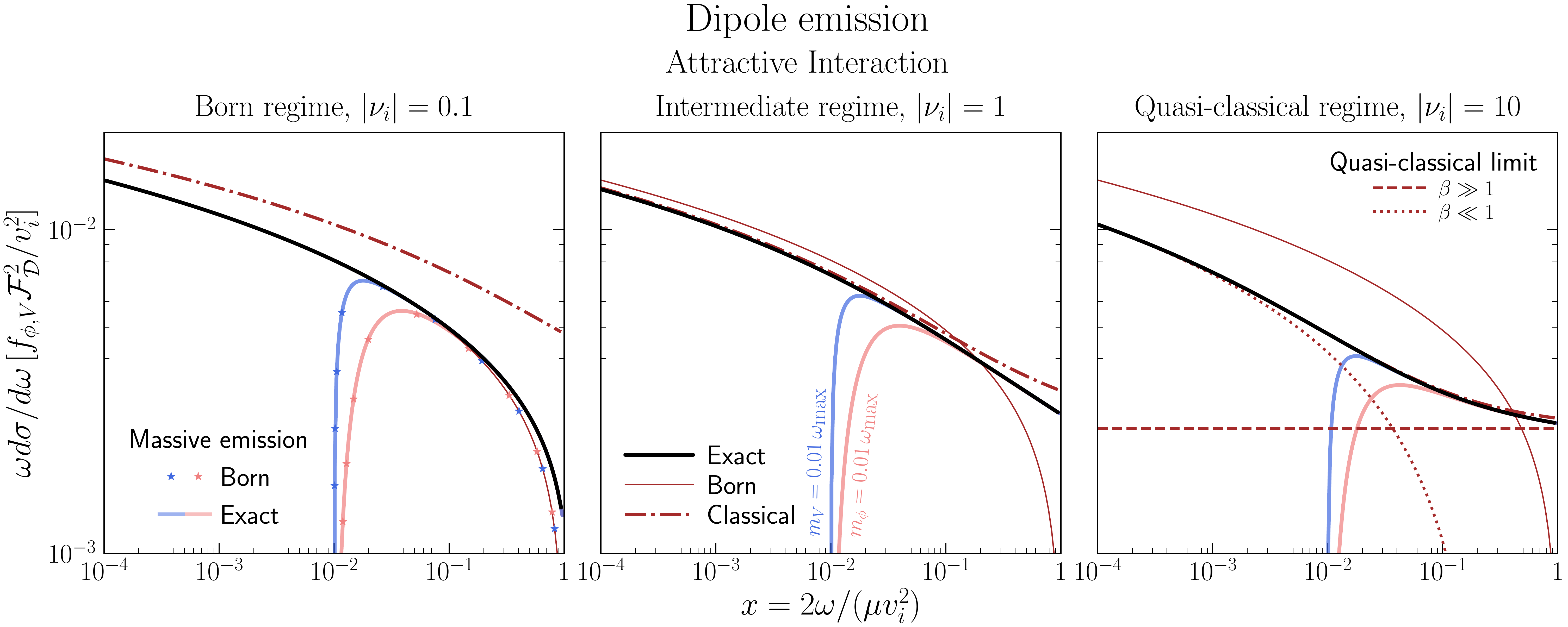}
    }
      \makebox[\linewidth][c]{%
    \includegraphics[width=1\linewidth]{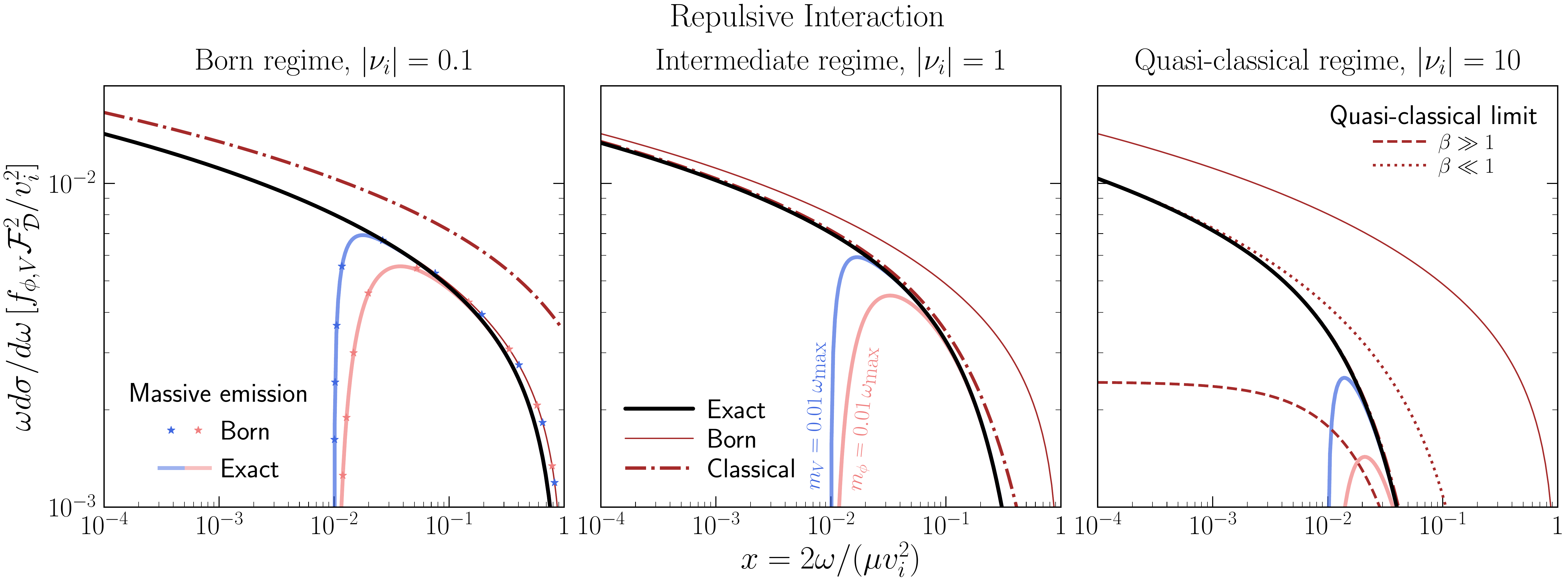}
    }
    
    \caption{Dipole energy-differential cross section evaluated at $|\nu_i|=0.1,\,1,\,10$ (from left to right). \textit{Upper panels}: attractive interaction ($\zeta a_{1}a_{2}<0$). \textit{Lower panels}: repulsive interaction ($\zeta a_{1}a_{2}>0$).
    The exact expression for massless emission~\eqref{dipolegeneralexpression} is shown by the solid black lines, while the solid blue ($V$-emission) and pink ($\phi$-emission) lines correspond to massive emission with $m_{\phi,V}=0.01\,\omega_{\rm max}$. The brown thin solid lines and star markers correspond to the massless and massive Born expressions, respectively, derived in~\cite{Lankester--Broche:2025rkm}. The dash-dotted lines show the classical results~\eqref{classicaldipolecsfinal} and~\eqref{classicaldipolecsfinalrepulsive} for attractive and repulsive interactions, respectively. The dotted lines show the soft-classical expression~\eqref{softdipoleclassical}, valid for $\beta\ll1$, while the dashed lines show the quasi-classical result~\eqref{dipolequasiclassicalcs}, valid for $\beta\gg1$ and multiplied by $\exp(-2\pi\beta)$ for repulsive interactions. }
    \label{Figuredipolecs}    
\end{figure}

The dipole energy-differential cross sections are obtained by changing variables
from $d\cos\theta$ to $dz$ in the angular integral of~\eqref{crosssection},
and using the differential equation satisfied by the hypergeometric function, to write the
bracket in~\eqref{dipolesquaredmatrixelement} as a total
derivative with respect to~$z$~\cite{Berestetskii:1982qgu}. Following these steps, the resulting contribution reads
\begin{equation} \label{dipolegeneralexpression}
   \omega \frac{d \sigma}{d \omega} = C_{\phi,V} f_{\phi,V}\frac{1}{24 \pi^3 v_{i}^2} \sqrt{1-\frac{m_{V,\phi}^2}{\omega^2}} \mathcal{F}_{\mathcal{D}}^2 S_{i}S_{f} \frac{ z_{\text{min}} }{4\nu_{i}\nu_{f} } \frac{d |F(z_{\text{min}})|^2 }{d z_{\text{min}}},
\end{equation}
with $z_{\text{min}}=-4{|\vec{p}_{i}||\vec{p}_{f}|}/{(|\vec{p}_{i}|-|\vec{p}_{f}|)^2}$.
We note that~\eqref{dipolegeneralexpression} is valid both for attractive ($\nu_{i,f}>0$) and repulsive ($\nu_{i,f}<0$) potentials. In Fig.~\ref{Figuredipolecs}, we show the corresponding energy-differential cross sections at $|\nu_{i}|=0.1,1,10$ in both the massless and massive cases.

\subsection{Quadrupole Emission} \label{QuadrupoleFullQM}
When the scattering DM particles have the same coupling-to-mass ratio, the dipole emission amplitudes vanish, and the process starts only at higher order in the relative velocity. Whether this cancellation occurs for distinguishable particles or in identical particle scattering affects only the configuration of the initial and final states. Thus, as for dipole emission, it is useful to define a quadrupole tensor,
\begin{equation} \label{Qab}
  Q^{ab} = \int d^3r\, \chi^{(-)*}_{\vec{p}_{f}}(\vec{r})r^{a}\partial^{b}\chi^{(+)}_{\vec{p}_{i}}(\vec{r}),
\end{equation}
which can be used to describe the quadrupole contributions to transverse and longitudinal $V$-emission, as well as $\phi$-emission as a result of the orthogonality of the initial and final states. Furthermore, for the different dissipative realizations studied, this tensor is symmetric under the exchange $a \leftrightarrow b$; see App.~\ref{AppendixA} for details.\footnote{We note in passing this leads to the absence of \textit{orbital magnetic dipole} contributions for $V$-emission, and is in agreement with the classical expectation of vanishing magnetic dipole radiation for a two-particle system~\cite{Landau:1975pou}.}
For the $\phi$-emission case, we further define
\begin{equation} \label{K}
  \mathcal{K} = \int d^3 r\, \chi^{(-)*}_{\vec{p}_{f}}(\vec{r})\vec{p}^2 \chi^{(+)}_{\vec{p}_{i}}(\vec{r})
  = - 2 \mu\int d^3 r\, \chi^{(-)*}_{\vec{p}_{f}}(\vec{r})V(\vec{r}) \chi^{(+)}_{\vec{p}_{i}}(\vec{r}) ,
\end{equation}
where the Schrödinger equation has been used to obtain the second equality. Accordingly, the quadrupole matrix elements are obtained for $V$-emission from
\begin{subnumcases}
{\label{matrixquadrupoleV}
\mathcal{M_Q} =
\frac{\mu}{\sqrt{2\omega}}
\left( \frac{g_{1}}{m_{{1}}^2} +  \frac{g_{{2}}}{m_{{2}}^2} \right)}
\displaystyle q^{a}e^{*b} Q^{ab}
&\text{for} \quad $V^{(T)}$-\text{emission}
\label{matrixquadrupoleV_T}
\\[10pt]
\displaystyle
\frac{1}{\omega}
\left(\frac{m_{V}}{|\vec{q}|}\right)
q^{a}q^{b} Q^{ab}
&
\text{for} \quad $V^{(L)}$-\text{emission}
\label{matrixquadrupoleV_L}
\end{subnumcases}
which is the same for scalar and fermionic DM candidates in distinguishable particle scattering. In the case of identical particle scattering, however, the spin state is tied to the symmetry of the spatial wave function, and the scalar and fermionic cases must be treated separately. For $\phi$-emission, we obtain

\begin{equation} \label{matrixquadrupolephi}
\begin{aligned}
 \mathcal{M_Q} = -\frac{\mu}{\sqrt{2\omega}} \left( \frac{a_{1}}{m_{{1}}^2} +   \frac{a_{{2}}}{m_{{2}}^2}    \right)  \left[ \frac{1}{ \omega} q^{a}q^{b}  Q^{ab} + \frac{\eta}{2\mu} \mathcal{K} \right]
 \end{aligned}
\end{equation}
with $a_{j}=y_{j},A_{j}/2m_{j}$ depending on the model and we define $\eta=+1$ for fermionic DM,
and $\eta=-1$ for scalar DM candidates.

The squared and angular-averaged expressions of the emission amplitudes~\eqref{matrixquadrupoleV}--\eqref{matrixquadrupolephi} are obtained with the help of the following identities for $V^{(T)}$-emission
\begin{equation}
\left\langle \sum_{\Lambda=1,2}{\oldhat{q}}^{a}{\oldhat{q}}^{c}{e}_{(\Lambda)}^{*b}{e}_{(\Lambda)}^{d} \right \rangle_{\hat{q}}= \frac{1}{15}\left[ \frac{5}{2}\left(\delta^{ac}\,\delta^{bd}-\delta^{ad}\,\delta^{bc}\right)+\frac{3}{2}\left(-\frac{2}{3}\,\delta^{ab}\,\delta^{cd}+\delta^{ad}\,\delta^{bc}+\delta^{ac}\,\delta^{bd}\right) \right],
\label{averagingquadrupole1}
\end{equation}
with the sum running over the two transverse modes, and for $V^{(L)}$- and $\phi$-emission with the help of
\begin{equation}
    \left\langle {\oldhat{q}}^{a}{\oldhat{q}}^{b}{\oldhat{q}}^{c}{\oldhat{q}}^{d} \right\rangle_{\hat{q}}
    =\frac{1}{15}\left(\delta^{ab} \delta^{cd}+ \delta^{ac} \delta^{bd}+ \delta^{ad}\delta^{bc}\right).
    \label{averagingquadrupole2}
\end{equation}

\subsubsection{Distinguishable particle scattering} \label{subsectioncsquaddistin}
If the particle pair is distinguishable, the initial and final states correspond to~\eqref{fulliniandfina}. Both the integral of the quadrupole tensor~\eqref{Qab} and of the relativistic correction term~\eqref{K} can then be expressed using the Nordsieck integral~\eqref{Nordsieckclosedform} as, \begin{equation} \label{QabNordsieck}
  Q^{ab} =  B_{i}B_{f} \lim_{\lambda\to 0} \partial_{k^{a}}\left[i|\vec{p}_{i}|\partial_{p_{i}^{b}}-p_{i}^{b}\partial_{\lambda}\right] \mathcal{I}_{N}\left(\lambda,\vec{k},\vec{p}_{i},\vec{p}_{f}\right), 
\end{equation}
\begin{equation} \label{KNordsieck}
\mathcal{K}= B_{i} B_{f} \lim_{\lambda\to 0} \frac{2\mu a_{1}a_{2}}{4 \pi } \mathcal{I}_{N}\left(\lambda,\vec{k},\vec{p}_{i},\vec{p}_{f}\right),
\end{equation}
where the expression of $\mathcal{K}$ is derived using the definition of the scalar potential, i.e., for a Coulomb potential~\eqref{yukawapotential} with $\zeta=-1$.
 These expressions allow us, as in the dipole case, to obtain an analytical solution of the emission amplitudes \eqref{matrixquadrupoleV}--\eqref{matrixquadrupolephi}. 

The quadrupole tensor~\eqref{QabNordsieck} is obtained via a lengthy but straightforward calculation, using the properties of the hypergeometric function given in App.~\ref{hypergeomtricfunctionproperties}. The derivatives applying to the closed-form expression~\eqref{Nordsieckclosedform} are evaluated by first treating $\vec{p}_{i},\,\vec{p}_{f},$ and $\vec{k}$ as independent variables, and imposing $\vec{k}=\vec{p}_{i}-\vec{p}_{f}$ only afterward, yielding
\begin{equation} \label{Qabp}
\begin{aligned}
    Q^{ab} 
    =& f_{0}\left[ \left(f_{1}\oldhat{p}_{i}^{a}\oldhat{p}_{i}^{b} + f_{2} \oldhat{p}_{f}^{a}\oldhat{p}_{f}^{b} + f_{3}\left( \oldhat{p}_{i}^{a}\oldhat{p}_{f}^{b} + \oldhat{p}_{i}^{b}\oldhat{p}_{f}^{a} \right) + f_{7}\delta^{ab} \right) F(z) \right.  \\ &+ \left. \left(f_{4}\oldhat{p}_{i}^{a}\oldhat{p}_{i}^{b} + f_{5} \oldhat{p}_{f}^{a}\oldhat{p}_{f}^{b} + f_{6}\left( \oldhat{p}_{i}^{a}\oldhat{p}_{f}^{b} + \oldhat{p}_{i}^{b}\oldhat{p}_{f}^{a} \right) + f_{8}\delta^{ab} \right) F'(z) \right],
\end{aligned}
\end{equation}
where the $\hat{p}_{i,f}^{a}$ are the Cartesian components of the unit vectors $\hat{p}_{i,f}=\vec{p}_{i,f}/|\vec{p}_{i,f}|$. We define, along with $\xi=|\vec{p}_{f}|/|\vec{p}_{i}|$,
\begin{equation}
f_0 =
\frac{B_i B_f 16\pi e^{-\pi\nu_i}}{|\vec{p}_i|^3(1-\xi)^3(1+\xi)^4}
\left[
\frac{1-\xi}{1+\xi}(1-z)
\right]^{i(\nu_i+\nu_f)-2}.
\label{eq:f0}
\end{equation}
and the coefficients $f_{1}$ to $f_{6}$ are given in~\cite{Pradler:2020znn}. We note that the quadrupole tensor in~\eqref{QabNordsieck} was derived for $V^{(T)}$-emission in~\cite{Pradler:2020znn}. In the more general case considered here which includes $\phi$- and $V^{(L)}$-emission, there are additional terms, and their coefficients read
\begin{equation}
 \begin{aligned}
     f_{7}&=\frac{\nu_{i}}{2}\left(1-\xi\right)^2(1-z)(\xi+1), \\
     f_{8}&= i \xi\left(1-\xi\right)^2(1-z)^2.
 \end{aligned}
 \end{equation}
Finally, the expression of $\mathcal{K}$ in~\eqref{KNordsieck} is obtained using the closed-form expression~\eqref{Nordsieckclosedform} of the Nordsieck integral, and reads
\begin{equation} \label{Kp}
    \mathcal{K}= \frac{a_{1}a_{2}\mu^2 v_{i} (z-1)(\xi-1)^3(\xi+1)^2}{8\pi}  f_{0}F(z).
\end{equation}
\paragraph{Squared emission amplitudes} 
From the expressions of the quadrupole tensor~\eqref{Qabp} and of the relativistic correction~\eqref{Kp}, the squared and angular-averaged expressions of the emission amplitudes~\eqref{matrixquadrupoleV}--\eqref{matrixquadrupolephi} including the case of massive emission obtained using~\eqref{averagingquadrupole1}--\eqref{averagingquadrupole2} read
for $V$-emission,
\begin{subnumcases}
{\label{squaredmatrixquadrupoleV}
\left\langle |\mathcal{M_Q} |^2 \right \rangle_{\hat{q}} =
\left(\frac{g_{1}}{m_{1}^2}+ \frac{g_{2}}{m_{2}^2}\right)^2
\frac{\mu^2 |\vec{q}|^2 }{30 \omega } \times} 
\left[ 3|Q^{ab}|^2- |Q^{aa}|^2 \right]
& for  $V^{(T)}$-emission,
\label{squaredmatrixquadrupoleV_T}
\\[5pt]
\left(\frac{m_{V}}{\omega} \right)^2
\left[ 2|Q^{ab}|^2 + |Q^{aa}|^2 \right]
& for $V^{(L)}$-emission,
\label{squaredmatrixquadrupoleV_L}
\end{subnumcases}
and for $\phi$-emission,
\begin{equation} \label{squaredmatrixquadrupolephi}
\begin{aligned}
\left \langle |\mathcal{M_Q} |^2 \right \rangle_{\hat{q}} = \frac{\mu^2 }{ 2 \omega } \left( \frac{a_{1}}{m_{1}^2} + \frac{a_{2}}{m_{2}^2} \right)^2 
    \left[ \frac{|\vec{q}|^4}{15\omega^2} \left(2 |Q^{ab}|^2 + |Q^{aa}|^2 \right) + \frac{|\mathcal{K}|^2}{4\mu^2} +  \frac{ \eta |\vec{q}|^2}{3 \mu \omega } \operatorname{Re}\left[\mathcal{K}^{*}Q^{aa}\right] \right],  
\end{aligned}
\end{equation}
with $a_{j}=y_{j},A_{j}/2m_{j}$ depending on the model and $\eta=+1$ for fermionic DM, whereas $\eta=-1$ for scalar DM candidates.

A few comments are in order here. The squared and angular-averaged emission amplitudes in~\eqref{squaredmatrixquadrupoleV}--\eqref{squaredmatrixquadrupolephi} all involve combinations of
$|Q^{ab}|^2\equiv (Q^{ab})^{*}Q^{ab}$
and $|Q^{aa}|^2\equiv (Q^{aa})^{*}Q^{bb}$, corresponding to the squared norms of $Q^{ab}$ and its trace, respectively. Here, the summation over repeated indices is implied. For transverse $V$-emission, the squared emission amplitude reduces to a purely traceless structure, as expected from the corresponding QED result. In contrast, for longitudinal $V$-emission, the squared amplitude depends explicitly on the trace of the quadrupole tensor~\eqref{Qab}. A similar structure appears for $\phi$-emission from both scalar and fermionic DM candidates. In these cases, additional contributions originating from relativistic corrections must also be taken into account. Interestingly, these additional terms exhibit a monopole-like tensor structure and, as will become clear below, modify the relative weight of the trace-dependent contribution to the squared amplitudes.

The quantities $|Q^{ab}|^2$ and $|Q^{aa}|^2$ can be written in the general form,
\begin{equation} \label{Qabsquared}
    |Q^{\alpha \beta}|^2= G_{0}\left[ \left(Y_{\oldhat{\alpha} \oldhat{\beta}} + C_{\oldhat{\alpha} \oldhat{\beta}} \frac{d}{dz} \right)|F(z)|^2 + B_{\oldhat{\alpha}\oldhat{\beta}}|F'(z)|^2 + i D_{\oldhat{\alpha}\oldhat{\beta}}\left(F(z)F^{\prime *}(z) - F^{*}(z) F'(z)\right) \right],
\end{equation}
where $\oldhat{\alpha}\oldhat{\beta}=\oldhat{a}\oldhat{b}$ or $\oldhat{a}\oldhat{a}$ label the set of coefficients $Y_{\oldhat{a}\oldhat{b}},\,B_{\oldhat{a}\oldhat{b}},\, C_{\oldhat{a}\oldhat{b}},\, D_{\oldhat{a}\oldhat{b}}$ or $Y_{\oldhat{a}\oldhat{a}},\,B_{\oldhat{a}\oldhat{a}},\, C_{\oldhat{a}\oldhat{a}},\, D_{\oldhat{a}\oldhat{a}} $  associated with $|Q^{ab}|^2$ and $|Q^{aa}|^2$,
respectively. These hatted indices should therefore not be interpreted as
Cartesian indices to be summed over.
We define the prefactor $G_{0}$ as,
\begin{equation}
    G_{0}= \frac{16  a_{1}^2a_{2}^2  S_{i} S_{f} }{\mu^6 v_{i}^8 (1+\xi)^4(1-\xi)^6}.
\end{equation}
The only non-vanishing coefficient for $|Q^{aa}|^2$ is given by 
\begin{equation} \label{coefficientquadoperatoraa}
Y_{\oldhat{a}\oldhat{a}} = \frac{(\xi+1)^2}{4(z-1)^2}, 
\end{equation}
and, respectively, $B_{\oldhat{a} \oldhat{a}} =C_{\oldhat{a} \oldhat{a}}=D_{\oldhat{a} \oldhat{a}}=0$. For $|Q^{ab}|^2$ we obtain,
\begin{subequations} \label{coefficientquadoperatorab}
    \begin{align}
Y_{\oldhat{a}\oldhat{b}} & =  \frac{\xi^2\left[-2 (\xi-1)^2 z^2 - 8 \xi z + 11 (\xi+1)^2\right]+ 2 \nu_i^{\,2}\left[(\xi-1)^2 z + 4\xi\right]^2}{4 \xi^2 (z-1)^2}, \\
B_{\oldhat{a}\oldhat{b}} & = \frac{z\left[(\xi-1)^2 z + 4\xi\right]^2}{2 \xi(z-1)}-\frac{\xi\left[\xi^2 z (z+2)-2\xi(z^2+2)+z(z+2)\right]}{2 \nu_i^{2}}, \\
C_{\oldhat{a}\oldhat{b}} &= \frac{\left[(\xi-1)^2 z + 4\xi\right]\left[(\xi-1)^2 z^2 + 3\xi z + \xi\right]}{2\xi\,(z-1)^2}, \\
D_{\oldhat{a}\oldhat{b}} &= -\frac{(\xi+1)z}{4\,\nu_i\,\xi^2\,(z-1)^2} \left\{\xi^2\left[(\xi-1)^2 z^2 + 4\xi z - 4 (\xi+1)^2\right]-\nu_i^{\,2}\left[(\xi-1)^2 z + 4\xi\right]^2\right\}. 
    \end{align}
\end{subequations}
We note that retaining the $\delta^{ab}$-terms in the quadrupole tensor~\eqref{Qabp} in order to cover all considered models results in the coefficients~\eqref{coefficientquadoperatoraa}--\eqref{coefficientquadoperatorab} differing from the ones derived in~\cite{Galstov:1976Bremsstrahlung,Pradler:2020znn}. As expected, however, once inserted into the squared transverse emission amplitude in~\eqref{squaredmatrixquadrupoleV_T}, where only the traceless part contributes, our result agrees with~\cite{Pradler:2020znn}. Differences arise only for non-traceless amplitudes, which enter $V^{(L)}$- and $\phi$-emission.

The squared $\mathcal{K}$-term~\eqref{Kp} is given by
\begin{equation} \label{Ksquared}
    |\mathcal{K}|^2 = 4 \mu^2 \omega^2 G_{0}Y_{\oldhat{a}\oldhat{a}}|F(z)|^2= 4\mu^2 \omega^2 |Q^{aa}|^2,
\end{equation}
while its cross-term with the quadrupole tensor reads 
\begin{equation} \label{crossedQabK}
    Q^{aa} \mathcal{K}^{*}  = - 2 \mu \omega G_{0}Y_{\oldhat{a}\oldhat{a}}|F(z)|^2 =-2\mu \omega |Q^{aa}|^2.
\end{equation}
From these expressions, it is easily inferred that the relativistic corrections that appear in the case of $\phi$-emission only affect the traceful part of the amplitude. As a consequence, we can write the squared emission amplitudes~\eqref{squaredmatrixquadrupolephi} as a function of the quadrupole tensor only, and obtain for
$\chi_{1}\chi_{2}\to\chi_{1}\chi_{2}\phi$ and
$\tilde\chi_{1}\tilde\chi_{2}\to\tilde\chi_1\tilde\chi_2\phi$, 
\begin{equation} \label{scalaremissionquadchi}
\begin{aligned}
\left\langle |\mathcal{M_{Q}}|^2 \right\rangle_{\hat q}
=\left(\frac{y_{1}}{m_{1}^2} + \frac{y_2}{m_{2}^2}\right)^2\frac{\mu^2\omega}{30}\left[2(1-\kappa^2)^2 |Q^{ab}|^2+\left(6+8\kappa^2+\kappa^4\right)|Q^{aa}|^2\right],
\end{aligned}
\end{equation}
while for  $S_{1} S_{2} \to S_{1}S_{2} \phi$ and $\tilde{S}_{1} \tilde{S}_{2} \to \tilde{S}_{1} \tilde{S}_{2} \phi$, 
\begin{equation} \label{scalaremissionquadS}
    \begin{aligned}
    \left \langle |\mathcal{M_{\mathcal{Q}}}|^2 \right \rangle_{\hat{q}} &=\left( \frac{A_{1}}{m_{1}^3} +\frac{A_{2}}{m_{2}^3} \right)^2  \frac{\mu^2 \omega}{ 120}  \left[2(1-\kappa^2)^2 |Q^{ab}|^2+\left(26-12\kappa^2+\kappa^4\right)|Q^{aa}|^2\right],
    \end{aligned}
\end{equation}
where we have defined $\kappa=m_{\phi,V}/\omega$.

\paragraph{Double energy-differential cross section}
Using the definition of the squared and averaged amplitudes~\eqref{squaredmatrixquadrupoleV} and~\eqref{scalaremissionquadchi}--\eqref{scalaremissionquadS}, it is straightforward to obtain the double energy-differential cross section defined in~\eqref{crosssection}. In what follows, we give the expressions for the latter for all the models considered in this work, including the case of massive emission.

For $V$-emission, summing over the longitudinal and transverse contributions~\eqref{squaredmatrixquadrupoleV}, the double energy-differential cross section is given by
\begin{equation} \label{DEDcsV}
\begin{aligned} 
     \frac{ \omega  d \sigma }{ d\cos{\theta} d \omega} =& \frac{S_{i}S_{f}\,\mu^2\mathcal{F}^2_{\mathcal{Q}}\,\xi\left(1-\kappa^2\right)^{\frac{3}{2}}}{120 \pi^3(1-\xi)^2} 
     \left\{ \left[Y_{(1)} +\kappa^2Y_{(2)} + \left(C_{(1)} + \kappa^2 C_{(2)}\right) \frac{d}{dz}\right]|F(z)|^2 \right. \\ & \left. +  \left(B_{(1)} + \kappa^2 B_{(2)}\right)|F'(z)|^2 + 2 \left( D_{(1)} + \kappa^2 D_{(2)} \right)   \text{Im}\left[F^{*}(z)F'(z)\right]
     \right\},
\end{aligned}
\end{equation}
where 
\begin{equation}
X_{(1)}=3X_{\oldhat a\oldhat b}-X_{\oldhat a\oldhat a},
\qquad
X_{(2)}=2X_{\oldhat a\oldhat b}+X_{\oldhat a\oldhat a},
\qquad
X=Y,B,C,D \qquad (V\text{-emission}).
\end{equation}
The first terms correspond to the transverse part, while the second terms correspond to the longitudinal part. In the case where $\kappa=0$, our result agrees with \cite{Pradler:2020znn}.

Turning now to the case of $\phi$-emission, the double energy-differential cross sections obtained using the squared and averaged emission amplitudes~\eqref{scalaremissionquadchi}--\eqref{scalaremissionquadS} read
\begin{equation} \label{DEDcsphi}
\begin{aligned}
     \frac{ \omega  d \sigma }{ d\cos{\theta} d \omega} =& 
\frac{S_{i}S_{f}\,\mu^2\mathcal{F}^2_{\mathcal{Q}}\,\xi\sqrt{1-\kappa^2}}{120 \pi^3(1-\xi)^2}
     \left\{ \left(Y_{(2)} -2\kappa^2 Y_{(1)} + \kappa^4 Y_{(0)} \right)|F(z)|^2 \right. \\ & \left.+ \left(1-\kappa^2\right)^2 \left[ C_{(0)} \frac{d}{dz}|F(z)|^2 + B_{(0)}|F'(z)|^2 + 2 D_{(0)}  \text{Im}\left[F^{*}(z)F'(z)\right] \right] 
     \right\},
\end{aligned}
\end{equation}
where for both fermionic and scalar DM candidates,
\begin{equation}
X_{(0)}=2X_{\oldhat a\oldhat b}+X_{\oldhat a\oldhat a},
\qquad
X=Y,B,C,D \qquad (\phi\text{-emission}).
\end{equation}
The difference between the two types of DM candidates in~\eqref{DEDcsphi} appears in the coefficients
\begin{equation}
\left \{Y_{(1)},Y_{(2)} \right \}=
\begin{cases}
\left \{2 Y_{\oldhat{a}\oldhat{b}} - 4 Y_{\oldhat{a}\oldhat{a}},\;2Y_{\oldhat a\oldhat b}+6Y_{\oldhat a\oldhat a} \right \}
& \text{for } \ \substack{\displaystyle{
\chi_1 \chi_2\to \chi_1 \chi_2 \phi},\\[5pt]
\displaystyle{\tilde \chi_1 \tilde \chi_2\to \tilde \chi_1 \tilde \chi_2 \phi},
}\\[5mm]
\left \{2 Y_{\oldhat{a}\oldhat{b}} + 6 Y_{\oldhat{a}\oldhat{a}},\; 2Y_{\oldhat a\oldhat b}+26Y_{\oldhat a\oldhat a} \right\}
& \text{for } \ \substack{\displaystyle{
S_1 S_2\to S_1 S_2 \phi},\\[2pt]
\displaystyle{\tilde S_1 \tilde S_2\to \tilde S_1 \tilde S_2 \phi}.}
\end{cases}
\end{equation}

Finally, the quadrupole emission factors that appear in~\eqref{DEDcsV} and~\eqref{DEDcsphi} read 
\begin{equation} \label{factorQ}
\begin{aligned}
\mathcal{F_{Q}} =
 \begin{cases}
  \displaystyle{  g_{{1}} g_{{2}} \left( \frac{g_{{1}}}{m_{{1}}^2} + \frac{g_{{2}}}{m_{{2}}^2} \right) }
      &\text{for }\ \chi_1 \chi_2\to \chi_1 \chi_2 V,\ S_1 S_2\to S_1 S_2 V ,\\[10pt]
       \displaystyle{ y_{{1}} y_{{2}}  \left( \frac{y_{{1}}}{m_{{1}}^2} + \frac{y_{{2}}}{m_{{2}}^2}  \right) }
      &\text{for }\ \chi_1 \chi_2\to \chi_1 \chi_2 \phi,\   \tilde \chi_1 \tilde\chi_2\to \tilde\chi_1 \tilde\chi_2 \phi ,\\[10pt]
    \displaystyle{ \frac{1}{8} \frac{A_{{1}}}{m_{{1}}} \frac{A_{{2} } }{m_{{2}}}\left(\frac{A_{1 }}{m_{1}^3} + \frac{A_{2}}{m_{2}^3}   \right)} &{\text{for $\ S_1 S_2\to S_1 S_2 \phi , \ \tilde S_1 \tilde S_2\to \tilde S_1 \tilde S_2 \phi  $}. }
 \end{cases}
\end{aligned}
\end{equation}

\begin{figure} 
    \centering
  \makebox[\linewidth][c]{%
    \includegraphics[width=1\linewidth]{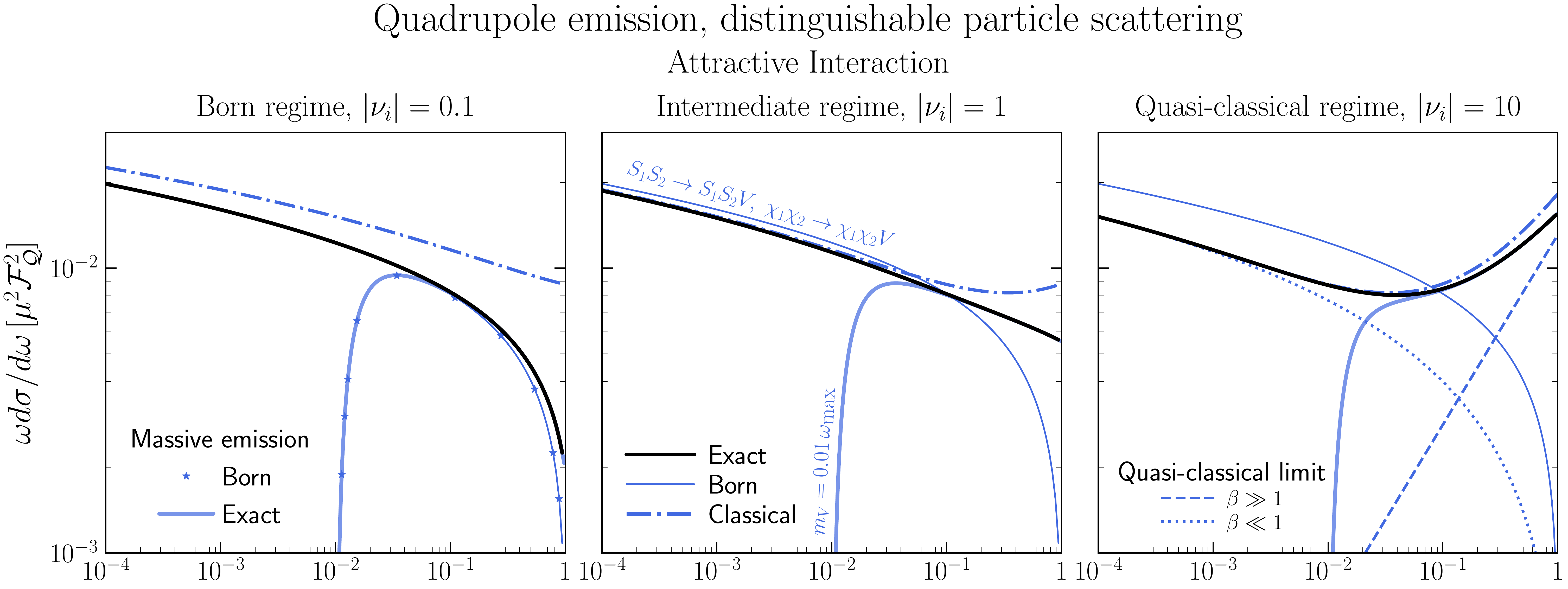}}
     \makebox[\linewidth][c]{%
    \includegraphics[width=1\linewidth]{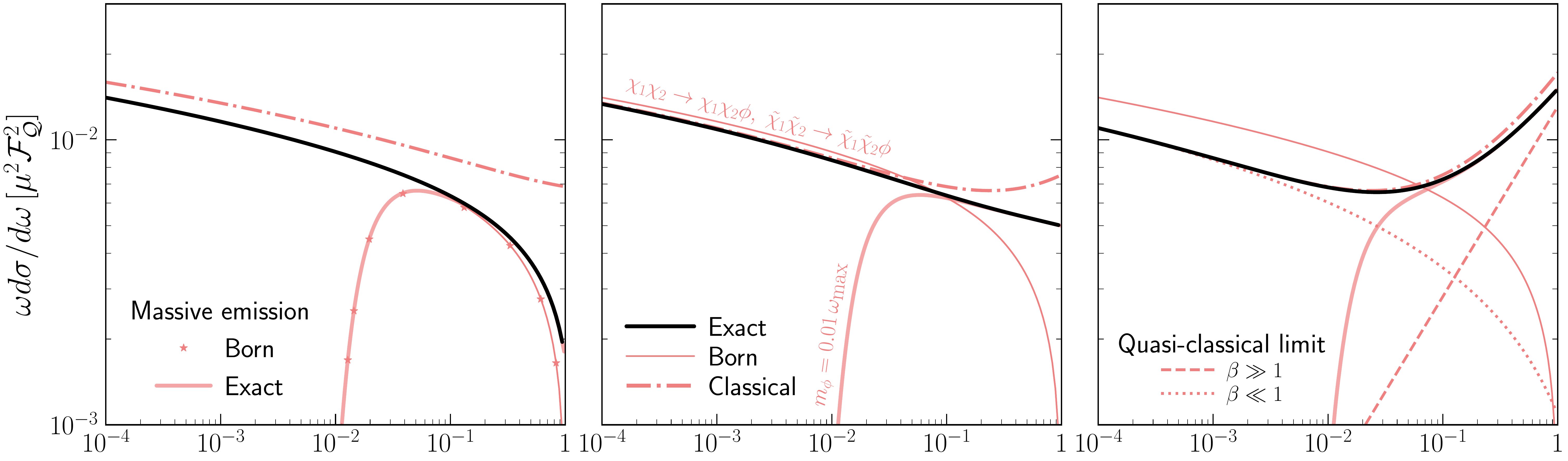}}
    \makebox[\linewidth][c]{%
    \includegraphics[width=1\linewidth]{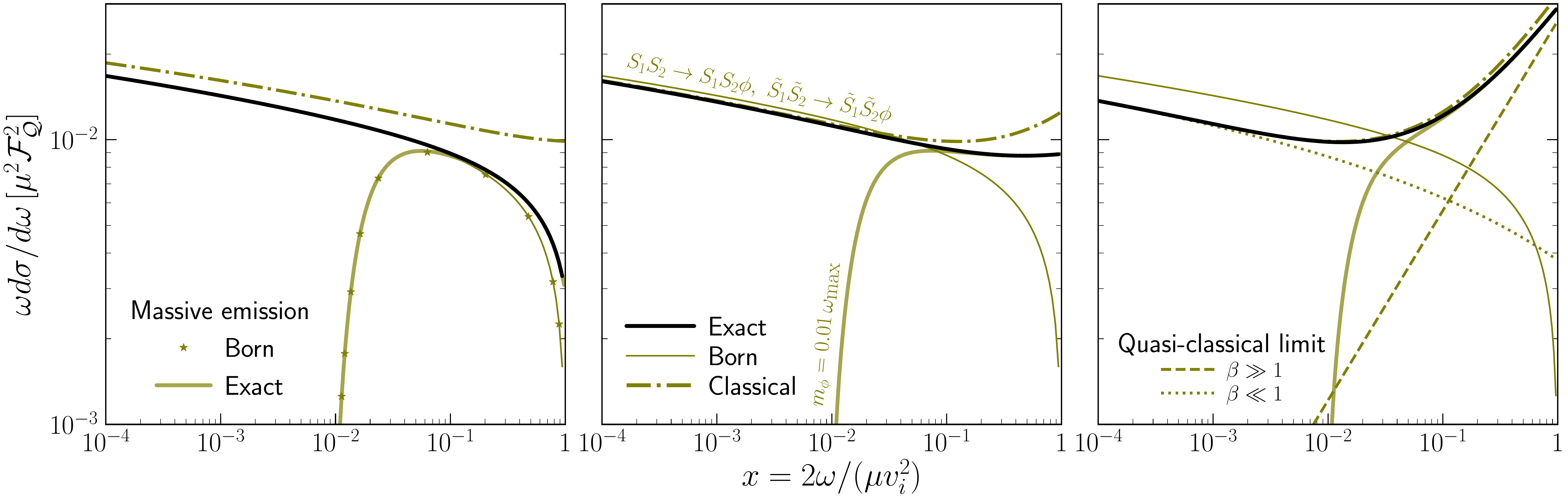}}
    \caption{Quadrupole energy-differential cross sections for distinguishable particles with an attractive interaction ($\zeta a_{1}a_{2}<0$), evaluated at $|\nu_i|=0.1,\,1,\,10$ (from left to right). \textit{Upper panels}: $\chi_{1}\chi_{2}\to\chi_{1}\chi_{2}V$ and $S_{1}S_{2}\to S_{1}S_{2}V$; \textit{middle panels}: $\chi_{1}\chi_{2}\to\chi_{1}\chi_{2}\phi$ and $\tilde{\chi}_{1}\tilde{\chi}_{2}\to\tilde{\chi}_{1}\tilde{\chi}_{2}\phi$; \textit{lower panels}: $S_{1}S_{2}\to S_{1}S_{2}\phi$ and $\tilde{S}_{1}\tilde{S}_{2}\to\tilde{S}_{1}\tilde{S}_{2}\phi$. The solid black lines correspond to the exact angle-integrated results~\eqref{DEDcsV} and~\eqref{DEDcsphi} for massless emission, while the solid colored lines show the corresponding massive results for $m_{\phi,V}=0.01\,\omega_{\text{max}}$. The thin colored lines and star markers correspond to the massless and massive Born expressions, respectively, derived in~\cite{Lankester--Broche:2025rkm}. The dash-dotted lines show the classical results~\eqref{eq:resultH} for $\phi$-emission and~\eqref{eq:resultHV} for $V$-emission. The dotted lines show the soft-classical expressions~\eqref{softquadclassicalV}--\eqref{softquadclassicalSphi}, valid for $\beta\ll1$, while the dashed lines show the quasi-classical results~\eqref{quasiclassical1}, valid for $\beta\gg1$.
    }
    \label{QuadrupoleDistinguishableAttractive}    
\end{figure}

\begin{figure} 
    \centering
        \makebox[\linewidth][c]{%
    \includegraphics[width=1\linewidth]{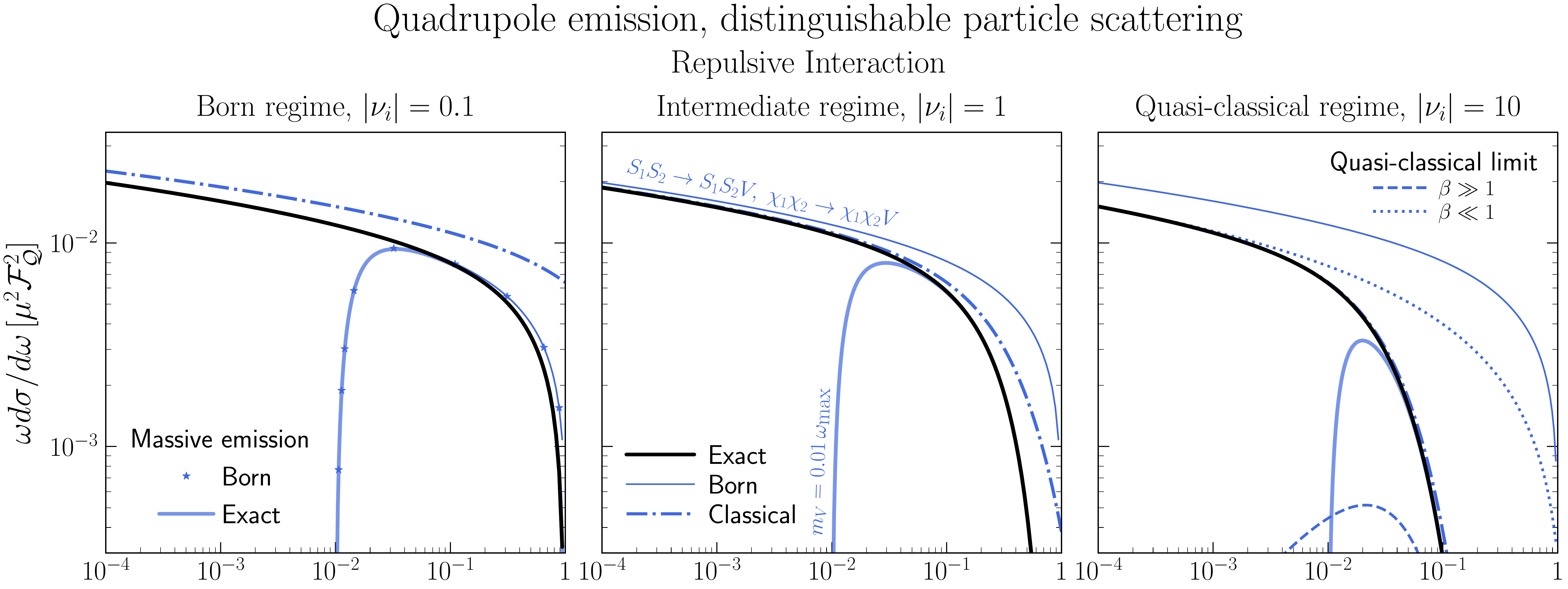}}
     \makebox[\linewidth][c]{%
    \includegraphics[width=1\linewidth]{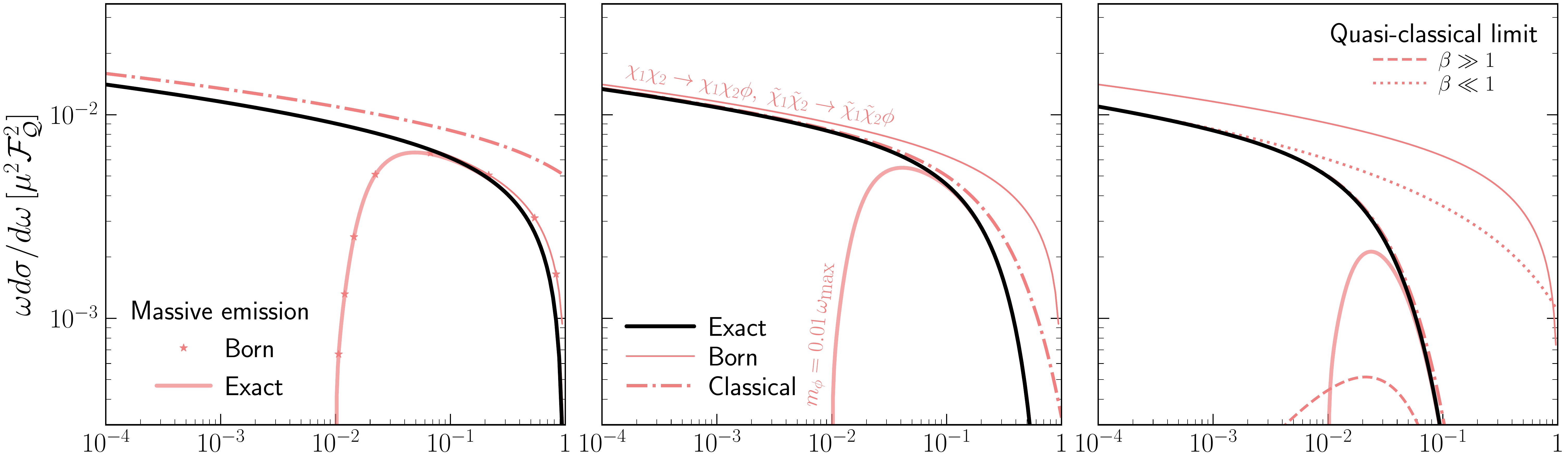}}
    \makebox[\linewidth][c]{%
    \includegraphics[width=1\linewidth]{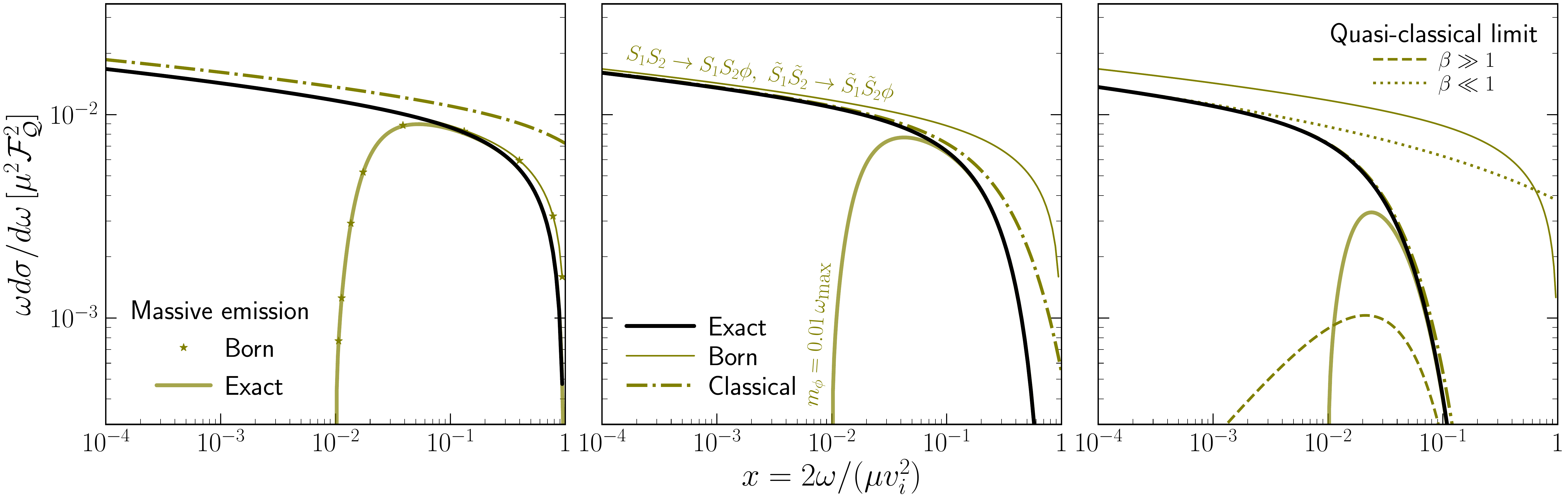}}
    
    \caption{Quadrupole energy-differential cross sections for distinguishable particles with a repulsive interaction ($\zeta a_{1}a_{2}>0$), evaluated at $|\nu_i|=0.1,\,1,\,10$ (from left to right). \textit{Upper panels}: $\chi_{1}\chi_{2}\to\chi_{1}\chi_{2}V$ and $S_{1}S_{2}\to S_{1}S_{2}V$; \textit{middle panels}: $\chi_{1}\chi_{2}\to\chi_{1}\chi_{2}\phi$ and $\tilde{\chi}_{1}\tilde{\chi}_{2}\to\tilde{\chi}_{1}\tilde{\chi}_{2}\phi$; \textit{lower panels}: $S_{1}S_{2}\to S_{1}S_{2}\phi$ and $\tilde{S}_{1}\tilde{S}_{2}\to\tilde{S}_{1}\tilde{S}_{2}\phi$.  Same description as in Fig.~\ref{QuadrupoleDistinguishableAttractive}, except that both the quasi-classical results~\eqref{quasiclassical1}, shown by the dashed lines and valid for $\beta\gg1$, and the classical results~\eqref{eq:resultH} and~\eqref{eq:resultHV} acquire an overall factor $\exp(-2\pi\beta)$.}
    \label{QuadrupoleDistinguishableRepulsive}  
\end{figure}

In Figs.~\ref{QuadrupoleDistinguishableAttractive} and~\ref{QuadrupoleDistinguishableRepulsive}, we show the energy-differential cross sections for attractive and repulsive interactions, respectively. These are obtained by numerically integrating~\eqref{DEDcsV} and~\eqref{DEDcsphi} over the scattering angle. Both figures include massless and massive emission for $|\nu_i|=0.1,\,1,\,10$.

\subsubsection{Identical particle scattering} \label{subsectioncsquadindentical}

In the case of identical particle scattering, the symmetric and anti-symmetric nature of the wave function under particle exchange must be considered. If the two identical incident particles carry spin-$1/2$, the total initial and final wave function is anti-symmetric under particle exchange, corresponding either to a spatially symmetric singlet state, $(\uparrow \downarrow)$, or to a spatially anti-symmetric triplet state $(\uparrow \uparrow)$. For what follows, we therefore define the \emph{spatially} symmetrized and anti-symmetrized combinations, 
\begin{equation}
\chi^{\uparrow \downarrow}_{\vec{p}_{i}}(\vec{r})
= \frac{1}{\sqrt{2}}
\left[
\chi_{\vec{p}_{i}}^{(+)}(\vec{r})
+ \chi_{\vec{p}_{i}}^{(+)}(-\vec{r})
\right],
\quad
\chi^{\uparrow \downarrow}_{\vec{p}_{f}}(\vec{r})
= \frac{1}{\sqrt{2}}
\left[
\chi_{\vec{p}_{f}}^{(-)}(\vec{r})
+ \chi_{\vec{p}_{f}}^{(-)}(-\vec{r})
\right],
\label{eq:chi-sym}
\end{equation}
\begin{equation}
\chi^{\uparrow \uparrow}_{\vec{p}_{i}}(\vec{r})
= \frac{1}{\sqrt{2}}
\left[
\chi_{\vec{p}_{i}}^{(+)}(\vec{r})
- \chi_{\vec{p}_{i}}^{(+)}(-\vec{r})
\right],
\quad
\chi^{\uparrow \uparrow}_{\vec{p}_{f}}(\vec{r})
= \frac{1}{\sqrt{2}}
\left[
\chi_{\vec{p}_{f}}^{(-)}(\vec{r})
- \chi_{\vec{p}_{f}}^{(-)}(-\vec{r})
\right],
\label{eq:chi-antisym}
\end{equation}
and account for the state-multiplicities (singlet vs.~triplet) when assembling the squared matrix elements below.  For spin-0 incident particles, the total initial and final wave functions are symmetric under particle exchange, corresponding to the decomposition~\eqref{eq:chi-sym}.
Accordingly, the tensor structures entering the matrix elements~\eqref{matrixquadrupoleV} and~\eqref{matrixquadrupolephi} are obtained by applying the substitutions $Q^{ab} \to Q^{ab}_{\uparrow\downarrow},\,Q^{ab}_{\uparrow\uparrow}$ and $\mathcal{K}\to \mathcal K_{\uparrow\downarrow},\,\mathcal K_{\uparrow\uparrow}$ with
\begin{subequations} 
\begin{align} 
    Q_{\uparrow\downarrow}^{ab} &= Q_{1}^{ab} + Q_{2}^{ab},\; \mathcal{K}_{\uparrow\downarrow} = \mathcal{K}_{1} + \mathcal{K}_{2}, \label{operatorsym} \\[5pt] Q_{\uparrow\uparrow}^{ab} &= Q_{1}^{ab} - Q_{2}^{ab},\; \mathcal{K}_{\uparrow\uparrow} = \mathcal{K}_{1} - \mathcal{K}_{2}. \label{operatorsantisym}
    \end{align}
\end{subequations}
The tensor structures entering the quadrupole matrix elements are
\begin{subequations}
\begin{align}
    Q^{ab}_{1} &=  \int d^3r \chi^{(-)*}_{\vec{p}_{f}}(\vec{r})r^{a}\partial^{b}\chi^{(+)}_{\vec{p}_{i}}(\vec{r})=
B_i B_f \lim_{\lambda\to 0}\partial_{k^{a}}\left[i|\vec{p}_{i}|\partial_{p_{i}^{b}}-p_{i}^{b}\partial_{\lambda}\right] \mathcal{I}_{N}(\lambda,\vec{k}, \vec{p}_{i},\vec{p}_{f}), \\  Q^{ab}_{2}&= \int d^3r \chi^{(-)*}_{\vec{p}_{f}}(-\vec{r})r^{a}\partial^{b}\chi^{(+)}_{\vec{p}_{i}}(\vec{r}) = B_i B_f \lim_{\lambda\to 0}\partial_{l^{a}}\left[i|\vec{p}_{i}|\partial_{p_{i}^{b}}-p_{i}^{b}\partial_{\lambda}\right] \mathcal{I}_{N}(\lambda,\vec{l}, \vec{p}_{i},-\vec{p}_{f}), \label{Qab2}
\end{align}
\end{subequations}
where we impose $\vec{l}=\vec{p}_{i}+\vec{p}_{f}$ after the differentiation, while the relativistic corrections read
\begin{subequations}
\begin{align}
   & \mathcal{K}_{1}=  -2\mu \int d^3r \chi^{(-)*}_{\vec{p}_{f}}(\vec{r}) V(\vec{r})\chi^{(+)}_{\vec{p}_{i}}(\vec{r})=
B_{i} B_{f} \lim_{\lambda\to 0} \frac{a^2 m}{4\pi} \mathcal{I}_{N}\left(\lambda,\vec{k},\vec{p}_{i},\vec{p}_{f}\right) \\   &\mathcal{K}_{2}= -2\mu \int d^3r \chi^{(-)*}_{\vec{p}_{f}}(-\vec{r})V(\vec{r})\chi^{(+)}_{\vec{p}_{i}}(\vec{r})= B_{i} B_{f} \lim_{\lambda\to 0} \frac{a^2 m}{4\pi}\mathcal{I}_{N}(\lambda,\vec{l}, \vec{p_{i}},-\vec{p}_{f}). \label{K2}
\end{align}
\end{subequations}
The contributions $Q^{ab}_{1}$ and $\mathcal{K}_{1}$ correspond to the ones already evaluated in~\eqref{Qabp} and~\eqref{Kp}, while the contributions $Q^{ab}_{2}$ and $\mathcal{K}_2$ are obtained from these expressions
by the replacement $\hat{p}_{f}\to - \hat{p}_{f}$, which implies the substitution $z \to \tilde{z}= -z-4\xi/(1-\xi)^2$. 
Finally, we note that, in identical particle scattering, vector and scalar mediation differ naturally through the sign of the interaction, which is repulsive in the vector case and attractive in the scalar case.

\paragraph{Squared emission amplitudes} We now turn to the expression of the squared and angular-averaged emission amplitudes.  In the case of scattering involving spin-$1/2$ particles, the unpolarized squared matrix elements are given by
\begin{equation}
\left \langle |\mathcal{M}_{\mathcal{Q}}|^2 \right\rangle_{\hat{q}} = \frac{1}{4}\left( \left \langle |\mathcal{M}^{\uparrow \downarrow}_{\mathcal{Q}}|^2\right\rangle_{\hat{q}} + 3\left \langle |\mathcal{M}^{\uparrow \uparrow}_{\mathcal{Q}}|^2\right\rangle_{\hat{q}} \right),
\end{equation}
where the first term is obtained by deriving the matrix elements~\eqref{matrixquadrupoleV}--\eqref{matrixquadrupolephi} using the spatially symmetric operators~\eqref{operatorsym} while the second term using its anti-symmetric counterparts~\eqref{operatorsantisym}. For spin-0 particles, only the symmetric contributions are present. 

Accordingly, the squared and angular-averaged using~\eqref{averagingquadrupole1} and~\eqref{averagingquadrupole2} matrix elements for identical particles of spin-0 ($s=0$) and spin-1/2 ($s=1/2$) read for transverse $V^{(T)}$-emission,
\begin{equation} \label{matrixquadrupoleVpp}
\left\langle | \mathcal{M_{Q}}|^2 \right\rangle_{\hat q} =  \frac{ g^2|\vec{q}|^2 }{30 m^2 \omega } 
      \left\{ \sum_{n=1}^{2} \left( 3|Q^{ab}_{n}|^2 - |Q^{aa}_{n}|^2 \right) + 2\frac{(-1)^{2s}}{2s+1} \operatorname{Re}\left[ 3Q_{1}^{ab}(Q_{2}^{ab})^* - Q_{1}^{aa}(Q_{2}^{bb})^* \right]  \right \},
\end{equation}
while for longitudinal $V^{(L)}$-emission they are given by
\begin{equation} \label{matrixquadrupoleVppL}
\left\langle | \mathcal{M_{Q}}|^2 \right\rangle_{\hat q} =  \frac{ g^2 |\vec{q}|^2 }{30 m^2 \omega } 
     \left(\frac{m_{V}}{\omega} \right)^2   \left\{ \sum_{n=1}^{2} \left( 2|Q^{ab}_{n}|^2 + |Q^{aa}_{n}|^2 \right) + 2\frac{(-1)^{2s}}{2s+1} \operatorname{Re}\left[ 2{Q_{1}^{ab}(Q_{2}^{ab}})^* + {Q_{1}^{aa}(Q_{2}^{bb}})^* \right]  \right\}. 
\end{equation}

In the case of $\phi$-emission, using the angular averaging definition~\eqref{averagingquadrupole2} we obtain
\begin{equation} \begin{aligned}  \label{matrixquadrupoleppphi} \left\langle | \mathcal{M_{Q}}|^2 \right\rangle_{\hat q} = \frac{a^2  }{ 2m^2 \omega} &\left\{ \sum_{n=1}^{2}\left[ \frac{|\vec q|^4}{15\omega^2}\left( 2|Q^{ab}_{n}|^2 + |Q^{aa}_{n}|^2 \right) + \frac{|\mathcal K_n|^2}{m^2} + \frac{2\eta|\vec q|^2}{3m\omega}\operatorname{Re}\!\left[Q_n^{aa}\mathcal K_n^*\right] \right] \right. \\ & \left. + 2\frac{(-1)^{2s}}{2s+1} \operatorname{Re}\left[ \frac{|\vec q|^4}{15\omega^2} \left( 2Q_1^{ab}(Q_2^{ab})^* + Q_1^{aa}(Q_2^{bb})^* \right)+ \frac{\mathcal K_2\mathcal K_1^*}{m^2} \right. \right. \\ & \left. \left. + \frac{\eta|\vec q|^2}{3m\omega} \left( Q_1^{aa}\mathcal K_2^* + Q_2^{aa}\mathcal K_1^* \right) \right] \right \}, \end{aligned} \end{equation}
where as before, $a=y,A/2m$ depending on the model and $\eta=+1$ for fermionic DM,
whereas $\eta=-1$ for scalar DM candidates. 

The terms $|Q_{n}^{\alpha \beta}|^2$, $|\mathcal{K}_{n}|^2$ and $Q^{aa}_{n}\mathcal{K}_{n}^{*}$ that appear in~\eqref{matrixquadrupoleVpp}--\eqref{matrixquadrupoleppphi} are obtained for $n=1$ from the matrix elements derived for distinguishable particle scattering~\eqref{Qabsquared} and~\eqref{Ksquared}--\eqref{crossedQabK}, and by replacing in the latter $z\to \tilde{z}$ for $n=2$. The interference terms are more cumbersome, and their derivation and explicit expressions are therefore collected in
App.~\ref{Identicalparticleappendix}.

As in the distinguishable particle case, the additional relativistic corrections for $\phi$-emission that appear in~\eqref{matrixquadrupoleppphi} only
modify the traceful contributions (see App.~\ref{Identicalparticleappendix} for details). Since the massive expressions are
lengthy, we only display here the massless limit, while the full massive
results are given in~\eqref{massiveppphichi} and~\eqref{massiveppphiS}. For both
$\chi\chi\to\chi\chi\phi$ and
$\tilde\chi\tilde\chi\to\tilde\chi\tilde\chi\phi$, we then obtain
\begin{equation}
    \begin{aligned}
     \langle |\mathcal{M_{\mathcal{Q}}}|^2 \rangle_{\hat{q}}=  \frac{y^2 \omega }{ 30m^2 }  &\left \{ \sum_{n=1}^{2}  \left(2|Q_{n}^{ab}|^2 + 6|Q_{n}^{aa}|^2 
\right)   
      - \operatorname{Re}\!\left[ 2 Q_1^{ab}(Q_2^{ab})^* + 6 Q_1^{aa}(Q_2^{bb})^*  \right] \right\},
    \end{aligned}
\end{equation}
while for  $S S \to SS \phi$ and $\tilde{S} \tilde{S} \to \tilde{S} \tilde{S} \phi$, 
\begin{equation}
    \begin{aligned}
     \langle |\mathcal{M_{\mathcal{Q}}}|^2 \rangle_{\hat{q}} &=     \frac{A^2 \omega }{ 120 m^4 }  \left \{ \sum_{n=1}^{2}  \left[2|Q_{n}^{ab}|^2 + 26|Q_{n}^{aa}|^2 
\right]     +  2 \operatorname{Re}\!\left[2 Q_1^{ab}(Q_2^{ab})^* + 26 Q_1^{aa}(Q_2^{bb})^*  \right] \right \}.
    \end{aligned}
\end{equation}

\paragraph{Double energy-differential cross section} 
In this section, we present the double energy-differential cross sections for
massless emission only. The corresponding expressions for massive emission are given in App.~\ref{Identicalparticleappendix}.

The double energy-differential cross sections for identical particle scattering, to be integrated over $\cos{\theta}\in[0,1]$, read
\begin{equation} \label{DEDidentical}
\begin{aligned}
\frac{ \omega d \sigma }{ d\cos{\theta} d \omega} =& \frac{a^6S_{i}S_{f} \xi}{120\pi^3m^2(1-\xi)^2}  \left[ \left(Y_{(k)} + C_{(k')} \frac{d}{dz}\right)|F(z)|^2 + B_{(k')}|F'(z)|^2  + 2 D_{(k')} \text{Im}\left[F^{*}(z)F'(z)\right] \right. \\& \left. + \left(\tilde{Y}_{(k)} + \tilde{C}_{(k')} \frac{d}{d\tilde{z}}\right)|F(\tilde{z})|^2  + \tilde{B}_{(k')}|F'(\tilde{z})|^2 + 2 \tilde{D}_{(k')} \text{Im}\left[F^{*}(\tilde{z})F'(\tilde{z})\right] \right.\\
& \left. +2\frac{(-1)^{2s}}{2s+1}\left\{Y_{(k)}^{+} \operatorname{Re}\!\left[R F(z)F^{*}(\tilde z)\right] + Y_{(k)}^{-} \operatorname{Im}\!\left[R F(z)F^{*}(\tilde z)\right]  + B_{(k')}^{+} \operatorname{Re}\!\left[R F'(z)F'^{*}(\tilde z)\right] \right. \right.\\
& \left. \left. + B_{(k')}^{-} \operatorname{Im}\!\left[R F'(z)F'^{*}(\tilde z)\right] + C_{(k')}^{+} \operatorname{Re}\!\left[R F(z)F'^{*}(\tilde z)\right]   + C_{(k')}^{-} \operatorname{Im}\!\left[R F(z)F'^{*}(\tilde z)\right] \right. \right.\\
& \left. \left. + D_{(k')}^{+} \operatorname{Re}\!\left[R F'(z)F^{*}(\tilde z)\right] + D_{(k')}^{-} \operatorname{Im}\!\left[R F'(z)F^{*}(\tilde z)\right] \right. \right\} \Bigg ],
\end{aligned}
\end{equation}
where $k=k'=1$ for $V$-emission and $k=2$ and $k'=0$ for $\phi$-emission. Here, $R$ corresponds to a phase defined as
\begin{equation} \label{phase}
     R= \left(\frac{\tilde{z}-1}{z-1}\right)^{-i (\nu_{i}+\nu_{f})}.
\end{equation}
The latter goes to unity in the Born limit ($|\nu_{i,f}|\ll 1$). In the quasi-classical regime, $|\nu_{i,f}|\gg1$, the phase becomes rapidly oscillatory and its integration over $z$ suppresses the interference contribution. It therefore plays a significant role only in the intermediate regime, where neither limiting behavior applies.

The model dependence is entirely encoded in the coupling $a$ and in the
linear combinations defining the coefficients
$Y,B,C,D$, and their tilded and interference counterparts. Explicitly, for
$V$-emission $a=g$, and
\begin{equation}
X_{(1)}=3X_{\oldhat a\oldhat b}-X_{\oldhat a\oldhat a},
\qquad
X_{(1)}^\pm=3X_{\oldhat a\oldhat b}^\pm-X_{\oldhat a\oldhat a}^\pm,
\qquad
X=Y,B,C,D .
\end{equation}
The tilde $\tilde{X}$ coefficients are obtained by the replacement
$z\rightarrow \tilde z$ in their untilded analogs. 

For $\phi$-emission, the coefficients common to fermionic and scalar DM
candidates are obtained from
\begin{equation}
X_{(0)}=2X_{\oldhat a\oldhat b}+X_{\oldhat a\oldhat a},
\qquad
X_{(0)}^\pm=2X_{\oldhat a\oldhat b}^\pm+X_{\oldhat a\oldhat a}^\pm,
\qquad
X=B,C,D .
\end{equation}
The coupling $a$ and coefficient $Y_{(2)}$ depend on the DM candidates,
\begin{equation}
\left \{a,Y_{(2)} \right \}=
\begin{cases}
\left \{y,\,2Y_{\oldhat a\oldhat b}+6Y_{\oldhat a\oldhat a} \right \} &\text{for } \ \substack{\displaystyle{
\chi \chi \to \chi \chi \phi},\\[5pt]
\displaystyle{\tilde \chi \tilde \chi \to \tilde \chi \tilde \chi \phi},
}\\[5mm]
\left \{A/2m,\, 2Y_{\oldhat a\oldhat b}+26Y_{\oldhat a\oldhat a} \right\} & \text{for } \ \substack{\displaystyle{
S S \to S S \phi},\\[2pt]
\displaystyle{\tilde S \tilde S \to \tilde S \tilde S \phi},}
\end{cases}
\end{equation}
with the same combinations of $Y^{\pm}_{\oldhat{a} \oldhat{b}}$ and $Y^{\pm}_{\oldhat{a} \oldhat{a}}$ for $Y_{(2)}^\pm$.
Again, all tilded coefficients are obtained from their untilded counterparts by the replacement $z\rightarrow\tilde z$.

\begin{figure} 
    \centering
    \makebox[\linewidth][c]{%
    \includegraphics[width=1\linewidth]{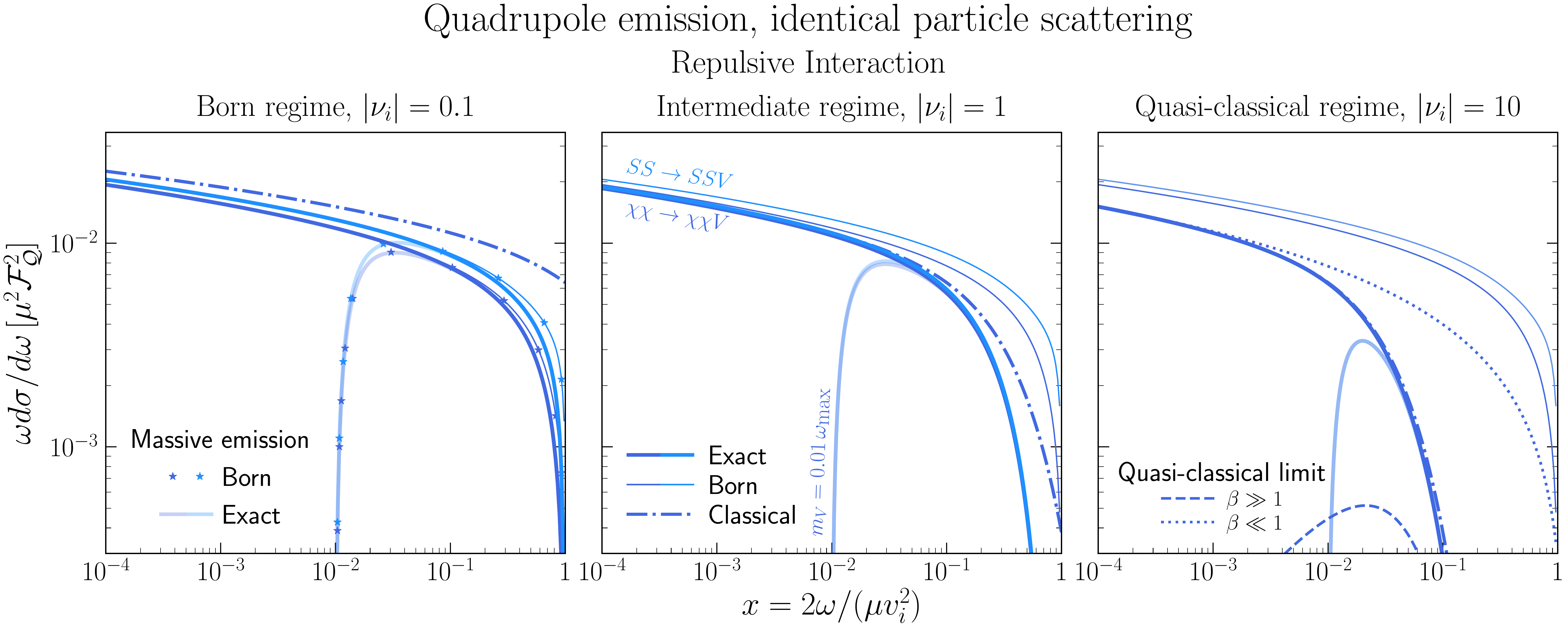}}
    \makebox[\linewidth][c]{%
    \includegraphics[width=1\linewidth]{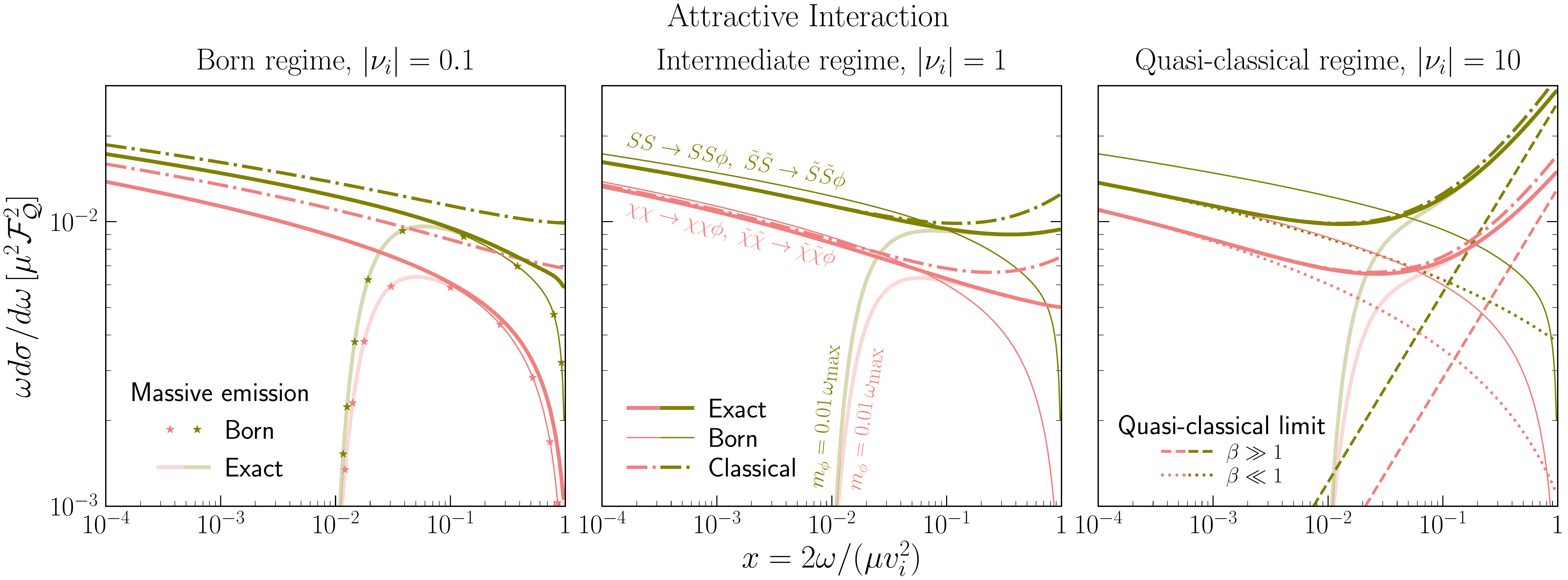}} 
    \caption{Quadrupole energy-differential cross sections for identical particle scattering, evaluated at $|\nu_i|=0.1,\,1,\,10$ (from left to right). \textit{Upper panels}: $V$-emission with a repulsive interaction ($\zeta a_{1}a_{2}>0$); \textit{lower panels}: $\phi$-emission with an attractive interaction ($\zeta a_{1}a_{2}<0$). The solid lines correspond to the angle-integrated exact results~\eqref{DEDidentical} for massless emission,
while the lighter, semi-transparent lines of the same color show the corresponding
massive results~\eqref{identicalDEDcsV} for $V$-emission and~\eqref{identicalDEDcsphi} for $\phi$-emission, both evaluated at
$m_{\phi,V}=0.01\,\omega_{\text{max}}$. The thin colored lines and star markers correspond to the massless and massive Born expressions, respectively, derived in~\cite{Lankester--Broche:2025rkm}. The dash-dotted lines show the classical results~\eqref{eq:resultH} for $\phi$-emission and~\eqref{eq:resultHV} for $V$-emission. The dotted lines show the soft-classical expressions~\eqref{softquadclassicalV}--\eqref{softquadclassicalSphi}, valid for $\beta\ll1$, while the dashed lines show the quasi-classical results~\eqref{quasiclassical1}, valid for $\beta\gg1$. For a repulsive interaction, both the exact classical and the quasi-classical results for $\beta\gg1$ acquire an overall factor of $\exp(-2\pi\beta)$. }
    \label{QuadrupoleIdenticalParticle}    
\end{figure}

In Fig.~\ref{QuadrupoleIdenticalParticle}, we plot the energy-differential cross sections for attractive ($\phi$-emission) and repulsive ($V$-emission) interactions at $|\nu_i|=0.1,\,1,\,10$. These are obtained by numerical integration of~\eqref{DEDidentical} for massless emission and of~\eqref{identicalDEDcsV} and~\eqref{identicalDEDcsphi} for massive emission.

\section{The Born, Classical and Soft-Emission limits} \label{asymptoticlimit}
The exact QM expressions derived in the previous section are rather lengthy, and, at quadru\-pole order, require numerical evaluation. In this section, we derive asymptotics and ready-to-use expressions of the energy-differential cross section in the Born $(|\nu_{i,f}|\ll1)$ and the quasi-classical $(|\nu_{i,f}|\gg1 )$ regimes. We conclude this section by discussing the treatment of the energy-differential cross sections in the soft-emission limit.

\subsection{Born limit} \label{BornSection}

In the Born regime $|\nu_{i,f}|\ll 1$, the hypergeometric function and its derivative reduce to
\begin{equation}
    F(z)\approx 1, \quad F'(z)\approx \frac{\nu_{i}^2}{\xi}\frac{\ln(1-z)}{z} \qquad (|\nu_{i,f}|\ll 1),
\end{equation}
while the Sommerfeld factors $S_{i,f}$ approach unity. In this limit, the dipole energy-differential cross section derived in Sec.~\ref{subsectioncsdipole}, and the quadrupole double energy-differential cross sections derived in Secs.~\ref{subsectioncsquaddistin}--\ref{subsectioncsquadindentical}, once integrated over $d\cos{\theta}$, reduce identically to the results derived in~\cite{Lankester--Broche:2025rkm}. The corresponding expressions are plotted in Figs.~\ref{Figuredipolecs}--\ref{QuadrupoleIdenticalParticle}, and are in excellent agreement with the exact results for $|\nu_{i}|= 0.1$.\footnote{The deviation towards the endpoint stems from the growth of $|\nu_f| = |\nu_i|/\sqrt{1-x}$; see Sec.~\ref{regimes}.}

\subsection{Quasi-classical limit} \label{Quasiclassicalsection}
The quasi-classical limit of the exact QM results is obtained by taking $\hbar \to 0$, corresponding to the regime~$|\nu_{i,f}|= |a_{1}a_{2}|/(4\pi \hbar v_{i,f}) \gg 1$. This limit requires evaluating the hypergeometric function and its derivative for large imaginary
parameters. Simultaneously, this regime overlaps with the quantum soft-emission
region, since $x={\hbar 2 \omega}/({\mu v_{i}^2}) \ll1$, implying that the
hypergeometric argument also satisfies $z\to -\infty$. To evaluate which of these large parameters dominates, the appropriate expansion of the hypergeometric function is determined by the $\hbar$-independent parameter~\cite{Berestetskii:1982qgu,Pradler:2020znn},
\begin{equation}
    \beta \equiv \frac{|\nu_{i}|x}{2} %
    = \frac{|\nu_{i}|(1-\xi^2)}{2},
\end{equation}
which distinguishes two asymptotic regimes: $\beta \gg 1 $ corresponds to classical hard emission. We remark that this regime is compatible with the soft-emission regime of the quantum-mechanical calculation in the region~$1 \gg  x \gg {2}/{|\nu_{i}|}$. The opposite limit, $\beta \ll 1$, i.e.,~$x \ll 2/|\nu_{i}|$, corresponds to classical soft emission, which thereby automatically satisfies the soft-emission condition $x\ll 1$ of the quantum-mechanical treatment. In the following, we focus on the former regime and derive the corresponding asymptotic expressions for the energy-differential cross sections in the case of massless emission.

Importantly, the asymptotic results derived in this section make contact with independent exact classical calculations presented in App.~\ref{Appendixclassical}.
The regime $\beta \ll 1$ is also addressed directly in this appendix. These classical energy-differential cross sections are plotted in Figs.~\ref{Figuredipolecs}--\ref{QuadrupoleIdenticalParticle}.
\paragraph{Saddle-point method}
The $\beta \gg1$  quasi-classical limit of the results derived in Sec.~\ref{sectionfullQMtreatment} 
can be evaluated for attractive interaction using the saddle-point approximation, following the treatment of Sommerfeld~\cite{Sommerfeld:1951Atombau2}, as applied in~\cite{Galtsov:1974grc,Berestetskii:1982qgu,Pradler:2020znn}. This treatment amounts to evaluating the hypergeometric function and its derivative for $|\nu_{i,f}| \to \infty$ at fixed $0< \xi < 1$.

The hypergeometric function and its derivative can be expressed as contour integrals and read
\begin{equation} \label{contourhyper}
   F^{(\prime)}(z)=\frac{e^{-\pi \nu_{i}}}{2\pi i} \oint_{0^-}^{1+} du \overset{(\sim)}{g}(u) e^{\nu_{f}f(u)}, 
\end{equation}
where the contour encircles the points $u=0$ and $u=1$ in the positive, counterclockwise sense, while the point $u=1/z$ lies outside the contour. The prefactor is $g(u)=1/u$ for $F(z)$, whereas $\tilde g(u)=i\nu_f/(1-uz)$ for $F'(z)$. The exponential dependence is set by
\begin{equation}
\begin{aligned}
    f(u)= i \ln{ \left(\frac{u^\xi}{(1-u)^{\xi}(1-u z)}\right)},
\end{aligned}
\end{equation}
with $\xi=|\vec{p}_{f}|/|\vec{p}_{i}|\equiv |\nu_{i}|/|\nu_{f}|$ as before.
For large $|\nu_f|$, the integrals in~\eqref{contourhyper} are dominated by the contribution from the neighborhood of the saddle point, which reads for an attractive interaction~\cite{Sommerfeld:1951Atombau2},
\begin{equation} \label{saddlepointu+}
    u_{0}= \frac{1-\xi}{2}\left(1+i\cot{\frac{\theta}{2}}\right).
\end{equation}
The integration contour can then be deformed to pass through this saddle along the path of steepest descent, i.e., where the phase of the exponent is constant, and its real part has a local maximum. Accordingly, the leading asymptotic behavior of~\eqref{contourhyper} follows from expanding  around $u_0$ $f(u)$ at third order and $g(u)$ at second order and reads~\cite{Pradler:2020znn},
\begin{subequations}\label{eq:hypergeom}
\begin{align}
        F(z)&\approx -\frac{e^{-\pi \nu_{i} + \nu_{f}f(u_{0})}}{2\pi i u_{0} \nu_{f}^{1/3} } \left[ \mathcal{I}_{1} -\frac{\mathcal{I}_{2}}{u_{0} \nu_{f}^{1/3}} \right], \\
        F'(z)&\approx -\frac{\nu_{f}^{2/3} e^{-\pi \nu_{i} + \nu_{f}f(u_{0})}}{2\pi(1-u_{0}z) } \left[\mathcal{I}_{1} + \frac{z\mathcal{I}_{2}}{(1-zu_{0})\nu_{f}^{1/3}}\right], 
\end{align}
\end{subequations}
where we define the following integrals
\begin{equation} \label{I1I2}
    \mathcal{I}_{1}=\int_{-\infty}^{\infty} dx \, e^{- h_{1}x^2 + ih_{2}x^3} 
    ,\quad \mathcal{I}_{2}=\int_{-\infty}^{\infty} dx\, x e^{-h_{1} x^2 + ih_{2}x^3}, 
 \end{equation}
with $h_{1}=-\nu_{f}^{1/3}f''(u_{0})/2$ and $h_{2}=-if'''(u_{0})/6$. The explicit expressions of these integrals depend on whether dipole or quadrupole emission is considered, and will therefore be given in the corresponding sections below.

\subsubsection{Dipole order}
The derivation of the quasi-classical limit for massless dipole  $V$-emission can be found in \cite{Berestetskii:1982qgu,Pradler:2020znn}. As the $\phi$-emission case differs from the latter only by the factor $f_{\phi,V}$, we restrict ourselves to outlining the main steps of the calculation in what follows. 

The expression of the dipole energy-differential cross section~\eqref{dipolegeneralexpression} fixes $\theta=\pi$, which in turn implies that $f''(u_{0})=0$. Evaluating accordingly the integrals~\eqref{I1I2} yields for the asymptotic expressions~\eqref{eq:hypergeom},
\begin{subequations}
\begin{align}
    F(z)|_{\theta=\pi} &\simeq  -\frac{e^{-\pi \nu_{i} + \nu_{f} \left. f(u_{0})\right|_{\theta=\pi}}}{2\pi i \nu_{f}^{1/3} u_{0}h_{2}^{1/3}\sqrt{3}} \left[\Gamma(1/3) -  \frac{i \Gamma(2/3)}{h_{2}^{1/3}u_{0}\nu_{f}^{1/3}}  \right],\\
    F^{\prime}(z)|_{\theta=\pi} &\simeq -\frac{e^{-\pi \nu_{i} + \nu_{f} \left. f(u_{0})\right|_{\theta=\pi}} \nu_{f}^{2/3}}{2\pi(1-u_{0}z_{\text{min}}) h_{2}^{1/3}\sqrt{3}}\left[\Gamma(1/3) +  \frac{iz_{\text{min}}\Gamma(2/3)}{(1-u_{0}z_{\text{min}}) \nu_{f}^{1/3} h_{2}^{1/3}} \right],
\end{align}
\end{subequations} 
with $\left. f(u_{0})\right|_{\theta=\pi}=2\pi\xi +i(1+\xi)\ln{(({1-\xi)}/{(1+\xi)})}$ and $h_{2}= {16 \xi}/[3(1-\xi^2)^2]$. 
Plugging these expressions in~\eqref{dipolegeneralexpression}, and expressing the Sommerfeld factors $S_{i,f}$ in the limit $|\nu_{i,f}|\gg1$, leads to the quasi-classical dipole energy-differential cross section~\cite{Sommerfeld:1951Atombau2,Berestetskii:1982qgu,Pradler:2020znn},
\begin{equation}\label{dipolequasiclassicalcs}
\left. \omega\frac{ d \sigma }{ d\omega } \right|_{\text{quasi-class.}}=  \frac{\mathcal{F}^2_{\mathcal{D}}f_{\phi,V}}{24\sqrt{3}\pi^2v_{i}^2} \qquad \left(\beta \gg 1, \, \zeta a_{1}a_{2}<0 \right), \end{equation}
which is in agreement with the exact classical derivations provided in App.~\ref{Appendixclassical}. In the case of $V$-emission, this result agrees with the classical rate for photon absorption derived in~\cite{Kramers:1923}. For $\phi$-emission, the factor of two compared to $V$-emission was discussed purely classically in~\cite{Ren:1993bs} for a moving point scalar source, and using the Larmor formula in~\cite{2303.00778}. Finally, it should be noted that~\eqref{dipolequasiclassicalcs} shares the same velocity scaling as the Born expressions derived in~\cite{Pradler:2020znn,2303.00778,2303.03123,Lankester--Broche:2025rkm}. In contrast, the repulsive interaction counterpart can be inferred from the exact classical calculation and is obtained by multiplying~\eqref{dipolequasiclassicalcs} by the factor $\exp(-2\pi\beta)$~\cite{Sommerfeld:1951Atombau2,Landau:1975pou,Galstov:1976Bremsstrahlung}, modifying this correspondence with the Born results.

The corresponding expressions are shown in the right panels of Fig.~\ref{Figuredipolecs} and match the asymptotic behavior of the exact QM and classical energy-differential cross sections for $|\nu_{i}|=10$ in the hard-emission region of the energy spectrum.

\subsubsection{Quadrupole}
While for dipole emission the angular dependence is trivial and the quasi-classical expression can be derived from the energy-differential cross section straightforwardly, this is not the case at quadrupole order where we instead rely on the double-differential cross sections~\eqref{DEDcsV},~\eqref{DEDcsphi} for distinguishable particle and~\eqref{DEDidentical} for identical particle scattering, respectively. In the latter case, the interference terms are suppressed upon performing the $d\cos{\theta}$ integration. As a result, the corresponding energy-differential cross sections reduce to their distinguishable particle scattering counterparts. In the following, we therefore restrict our derivation to the case of distinguishable particles.

The integrals $\mathcal{I}_{1,2}$ must be evaluated while keeping $\theta$ arbitrary, yielding
\begin{subequations} \label{I12theta}
\begin{align}
    \mathcal{I}_{1}
    &=\frac{2}{3\sqrt{3}}\frac{h_1}{h_2}
    e^{{2h_1^3}/{27h_2^2}}
    K_{1/3}\left(\frac{2 h_1^3}{27h_2^2}\right), \\
    \mathcal{I}_{2}
    &=-\frac{2 i}{9\sqrt{3}}\frac{h_1^2}{h_2^2}
    e^{{2h_1^3}/{27h_2^2}}
    \left[
    K_{1/3}\left(\frac{2 h_1^3}{27h_2^2}\right)
    -
    K_{2/3}\left(\frac{2 h_1^3}{27h_2^2}\right)
    \right],
\end{align}   
\end{subequations}
where we correct the overall sign in the expression of $\mathcal{I}_{2}$ presented in~\cite{Pradler:2020znn}.

From these expressions, it can be inferred that the hypergeometric function $F(z)$ and its derivative $F'(z)$ in the large-$\beta$ limit are sharply peaked in the region $\theta' \equiv \pi-\theta \to 0$, whereas the coefficients~\eqref{coefficientquadoperatoraa}--\eqref{coefficientquadoperatorab} mainly determine how rapidly the full result approaches this backward enhancement. We emphasize that this enhancement is consistent with the exact classical calculation, where the integral yielding the energy-differential cross section reduces to a boundary term evaluated at vanishing impact parameter; see App.~\ref{Appendixclassical} for more details.
Accordingly, the quasi-classical expressions of the quadrupole double energy-differential cross sections follow from first expanding the prefactor of~\eqref{I12theta} in the $\theta'\to0$ limit, while evaluating the Bessel and exponential functions at the leading order of their argument~\cite{Sommerfeld:1951Atombau2,Galstov:1976Bremsstrahlung,Pradler:2020znn},
\begin{equation}
\frac{2h_1^3}{27h_2^2}\simeq\frac{\beta\theta'^3}{3(1+\xi)^3}\equiv r\qquad(\theta'\to0).
    \end{equation}
This relation highlights that the backward-scattering region controls the large-$\beta$ limit at fixed argument~$r$.
The change of variables from $\theta'$ to $r$ is then performed at the level of the resulting double energy-differential cross sections, before taking the large-$\beta$ limit.

\paragraph{Double-differential cross sections} 
Applying this prescription to the double energy-differential cross sections~\eqref{DEDcsV} and~\eqref{DEDcsphi}, we obtain, for attractive interaction ($\zeta a_{1} a_{2} <0$) and massless emission,
\begin{equation} \label{doublecsquasiclassical}
\begin{aligned}
     \frac{\omega d \sigma}{d\omega d\cos{\theta'}} =\frac{ \mathcal{F}_{\mathcal{Q}}^2\mu^2 \beta^{4/3} r^{2/3} }{60 \sqrt[3]{3}\pi^3(1+\xi)^2} &\left[(c_{1}r^2+c_{2})K_{1/3}(r)^2 + c_{1}r^2K_{2/3}(r)^2 \right. \\ & \left. -c_{3}rK_{1/3}(r)K_{2/3}(r)\right]\quad (\beta \gg1,\, \zeta a_{1} a_{2} <0),
\end{aligned}
\end{equation}
where the coefficients are
\begin{equation} \label{coefficientc123}
\left \{c_{1}, c_{2},c_{3} \right \}=
\begin{cases}
\left \{27,\, 1, \, 9 \right \} &\text{for } \ 
\chi_{1} \chi_{2} \to \chi_{1} \chi_{2} V,\,
S_{1}S_{2} \to S_{1}S_{2}V,
\\[2mm]
\left \{18,\, 4, \, 6 \right \} &\text{for } \ 
\chi_{1} \chi_{2} \to \chi_{1} \chi_{2} \phi,\,
\tilde{\chi}_{1} \tilde{\chi}_{2} \to \tilde{\chi}_{1}\tilde{\chi}_{2}\phi,
\\[2mm]
\left \{18,\, 14, \, 6 \right \} &\text{for } \ 
S_{1} S_{2} \to S_{1} S_{2} \phi,\,
\tilde{S}_{1} \tilde{S}_{2} \to \tilde{S}_{1}\tilde{S}_{2}\phi.
\end{cases}
\end{equation}
Here the expression for $V$-emission is in agreement with the gravitational-bremsstrahlung result of~\cite{Galtsov:1974grc}.\footnote{The matching is obtained by the replacement $G \to {\mu^2}/{16\pi^2}\left({g_1}/{m_1^2}+{g_2}/{m_2^2}\right)^2$ and by accounting for the different normalization of the Coulomb charges.} 

\paragraph{Energy-differential cross sections}
From~\eqref{doublecsquasiclassical}, approximating at leading order $\sin{\theta'}\simeq \theta'$ and performing the integration over $r\in[0,\infty]$ following~\cite{Sommerfeld:1951Atombau2}, the energy-differential cross sections are trivially obtained and read both for identical and distinguishable scattering,
\begin{equation} \label{quasiclassical1}
    \omega \frac{d\sigma}{d\omega}=  \frac{(1+\delta_{S\phi})\mathcal{F}_{\mathcal{Q}}^2\mu^2}{12 \sqrt[3]{2} \, \sqrt[6]{3} \pi^{13/6} \Gamma(1/6) } \left( \frac{|a_{1}a_{2}|\omega}{\mu v_{i}^3}\right)^{2/3} \quad (\beta \gg1,\, \zeta a_{1} a_{2} <0),
\end{equation}
with $a_{j}=g_{j},y_{j},A_{j}/2m_{j}$ and $\delta_{S\phi}=1$ for $S_{1}S_{2}\to S_{1}S_{2}\phi, \tilde S_{1} \tilde S_{2}\to \tilde S_{1} \tilde S_{2}\phi$ and 0 otherwise. We point out that although the double-differential cross sections~\eqref{doublecsquasiclassical} are model dependent, the angularly integrated energy-differential cross sections depend only on a specific linear combination of the coefficients~\eqref{coefficientc123}, namely $4c_1+9c_2-3c_3$. For $V$-emission and $\phi$-emission from fermionic DM, this combination is identical, and therefore their energy-differential cross sections reduce to the same asymptotic limit. Moreover, the non-integer power-law scaling of~\eqref{quasiclassical1} can be understood from the perspective of classical radiation~\cite{Galtsov:1974grc,Galstov:1976Bremsstrahlung}. We discuss its origin in more detail in Sec.~\ref{ENRsection}, where we introduce the effective energy loss rates.

While for $V$-emission our result agrees with those of~\cite{Galstov:1976Bremsstrahlung,Pradler:2020znn},\footnote{The expression in~\cite{Galstov:1976Bremsstrahlung} agrees with ours up to trivial prefactors arising from the normalization of the quadrupole operator. We note that they obtain this result by using a different asymptotic expansion of the hypergeometric function which keeps $|\nu_{f}|-|\nu_{i}|$ fixed rather than $\xi$.} the asymptotic expressions obtained here agree with the corresponding limits of the exact classical treatment for all models. Furthermore, the asymptotic energy-differential cross sections for repulsive interactions are obtained by multiplying~\eqref{quasiclassical1} by the factor $\exp(-2\pi\beta)$~\cite{Sommerfeld:1951Atombau2,Galstov:1976Bremsstrahlung, Landau:1975pou}. Both points are discussed in more detail in App.~\ref{Appendixclassical}.

The expressions~\eqref{quasiclassical1} are plotted in the right panels of Figs.~\ref{QuadrupoleDistinguishableAttractive}--\ref{QuadrupoleIdenticalParticle} corresponding to $|\nu_{i}|=10$, and follow the asymptotic behavior of the full energy-differential cross sections from Sec.~\ref{sectionfullQMtreatment} and of the classical results derived in App.~\ref{Appendixclassical} in the hard-emission region of the energy spectrum.

\subsection{Soft emission \label{SoftSection} }
In this section, we extend the discussion of soft particle emission carried out in~\cite{Lankester--Broche:2025rkm} beyond the Born approximation and derive the corresponding soft energy-differential cross sections.

\paragraph{Vector emission}
For gauge $V$-emission, the beyond-Born soft approximation was introduced in~\cite{Weinberg:2019mai} for dipole emission and subsequently applied to quadrupole emission in~\cite{Pradler:2020znn}. It relies on the factorization %
of the soft double-differential cross section into the differential Coulomb cross section (see, e.g.,~\cite{Landau:1981wop}), multiplied by a soft factor $\mathcal{A}$ encoding the emission kinematics~\cite{Low:1958sn,Weinberg:1965nx},
\begin{equation} \label{softprescriptioncs}
\left. \omega \frac{d\sigma}{d\omega d\cos{\theta}} \right|_{\text{soft}} = \left. \mathcal{A}_{k} \, \frac{d\sigma}{d\cos{\theta}} \right|_{\vec{v}_{i}\to \vec{v}_{f}}.
\end{equation}
Here, the subscript $k=\mathcal{D},\mathcal{Q}$ distinguishes between the dipole and quadrupole soft factors, respectively.
For distinguishable particle scattering, the elastic differential cross section is given by 
\begin{equation}
\label{distinguish2-2}
\left. \frac{d\sigma}{d\cos\theta} \right|^{\text{Disting.}}_{\vec{v}_{i}\to \vec{v}_{f}}
=
\frac{a_1^2 a_2^2}{2\pi\mu^2}
\frac{1}{|\vec v_i-\vec v_f|^4},
\end{equation}
which is exact to all orders in the Coulomb potential and coincides with the Born expression. As a result, the soft double-differential cross section obtained from~\eqref{softprescriptioncs} also agrees with its Born expression for arbitrary $|\nu_{i,f}|$, \textit{prior} to integration over the scattering angle. Conversely, for identical particle scattering, the factorization~\eqref{softprescriptioncs} stays valid, but the elastic differential cross section contains beyond-Born contributions. We discuss this case in detail below for quadrupole emission.

The angular integration of~\eqref{softprescriptioncs} requires some care, since it probes the forward region where $\theta$ and $x$ may simultaneously approach zero. In this region, two asymptotic regimes can be distinguished. For $x\ll\theta$, the all-order Coulomb corrections reduce to pure phases and leave the soft energy-differential cross section unchanged. In the opposite regime, $\theta\ll x$, a non-trivial correction multiplies the Born expression, $\left.S_iS_f\right|_{x\to0}={\pi^2\nu_i^2}/{\sinh^2(\pi\nu_i)}$.\footnote{These corrections are exact at dipole order. At quadrupole order, in the forward region $\theta\ll x$, the exact QM squared amplitudes reduce to their Born counterparts multiplied by $S_iS_f|_{x\to0}(1+c\,\nu_i^2)$, with $c=9/16$, $3/7$ and $1/4$ for $V$-emission, $\phi$-emission from fermionic DM and $\phi$-emission from scalar DM, respectively. The additional term $c \, \nu_i^2 $ in the soft prescription modifies the resulting energy-differential cross sections by less than $1\%$ in all kinematic regimes considered here, such that it can be neglected.} A critical angle $\theta_c$ can therefore be introduced where the two asymptotic regions are matched, leading to the following approximation of the soft energy-differential cross section~\cite{Weinberg:2019mai},
\begin{equation}
\label{Weinbergsoftprescription}
    \left.\omega\frac{d\sigma}{d\omega}\right|_{\rm soft}\simeq\int_{\theta>\theta_c}\left. d\cos{\theta} \frac{\omega d\sigma}{d\omega\,d\cos\theta}
    \right|_{\rm soft} +\left.S_iS_f\right|_{x\to0}\int_{\theta<\theta_c}\left. d\cos{\theta}\, \frac{\omega d\sigma}{d\omega\,d\cos\theta}\right|_{\rm soft}.
\end{equation}
Hence, while this correction becomes irrelevant for $|\nu_i|\ll1$, where $S_iS_f|_{x\to0}\to1$, it strongly suppresses the forward contribution for $|\nu_i|\gg1$, where $S_iS_f|_{x\to0}\to0$. In the former case,~\eqref{Weinbergsoftprescription} reduces to its Born counterpart, while in the latter, the critical angle $\theta_{c}$ can be matched to the soft classical expressions derived in App.~\ref{Appendixclassical}. We point out that this correction can be identified with the product of the initial- and final-state Sommerfeld factors in the $x\to0$ limit~\cite{Pradler:2020znn}.

\paragraph{Scalar emission}
In contrast, the soft behavior associated with $\phi$-emission is less directly constrained and has received comparatively less attention~\cite{1703.07885,Cheung:2021yog,2208.05023,Derda:2024jvo,Hardy:2024gwy}. Nevertheless, for scalar and fermionic DM candidates, the soft factorization of the amplitudes in the Born regime successfully reproduces the correct $x\ll1$ limit at dipole and quadrupole order~\cite{Lankester--Broche:2025rkm}. In the soft approximation~\eqref{Weinbergsoftprescription}, the beyond-Born corrections enter only as a multiplicative factor to the corresponding soft Born results in the forward scattering region. We therefore also apply this prescription to $\phi$-emission, without assuming the validity of soft factorization to all orders in the Coulomb interaction. Yet, we find that this prescription provides a good approximation to the exact results.

\subsubsection{Dipole} 
\begin{figure}[h]
  \centering
 \setlength{\dipoletitlesize}{\dimexpr\textwidth*72/2844\relax}%
  \font\dipoletitlefont=cmr17 at \dipoletitlesize
  {\dipoletitlefont Dipole emission}\\[4pt]
   
   \includegraphics[width=0.5\textwidth]{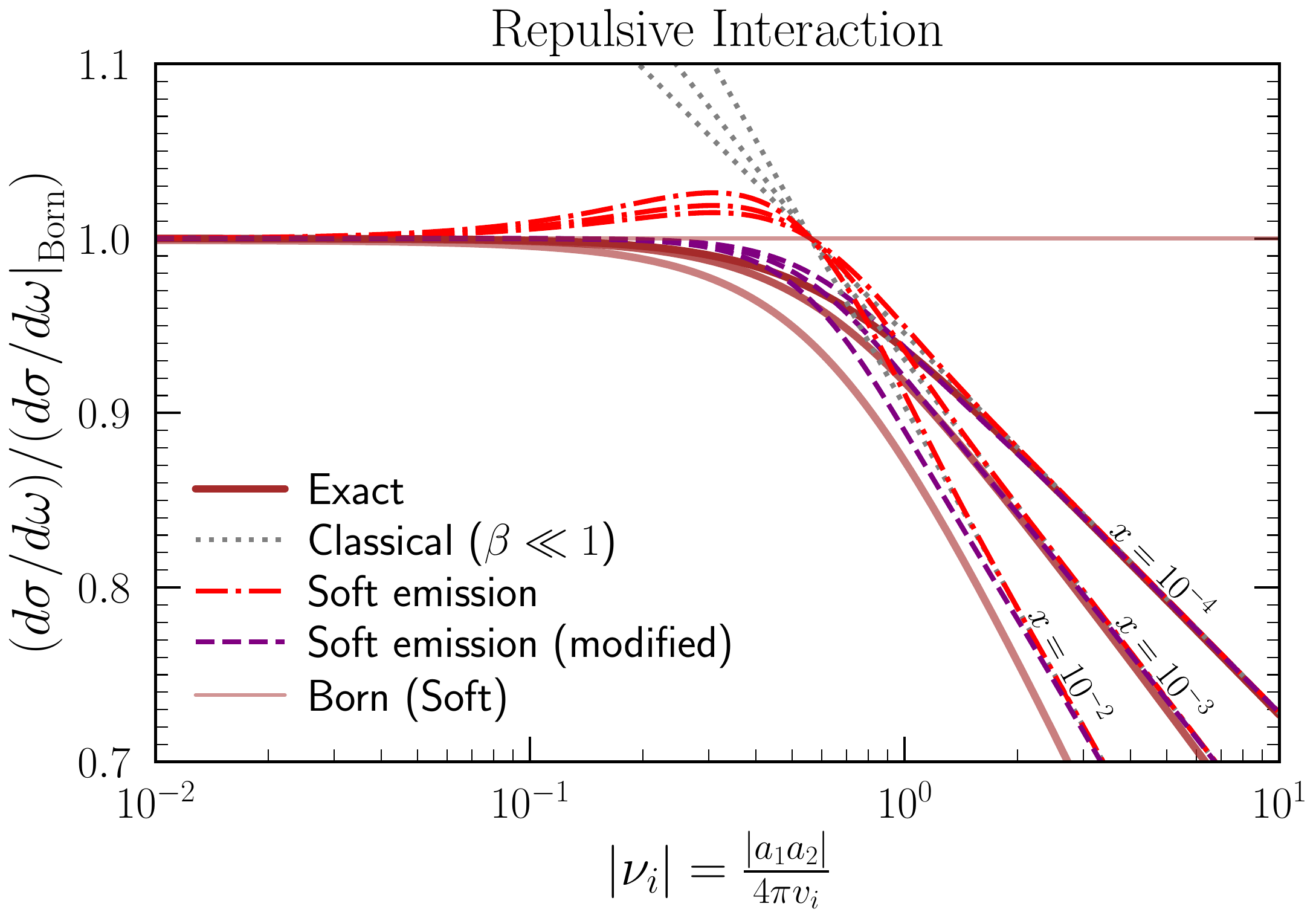}%
  \includegraphics[width=0.5\textwidth]{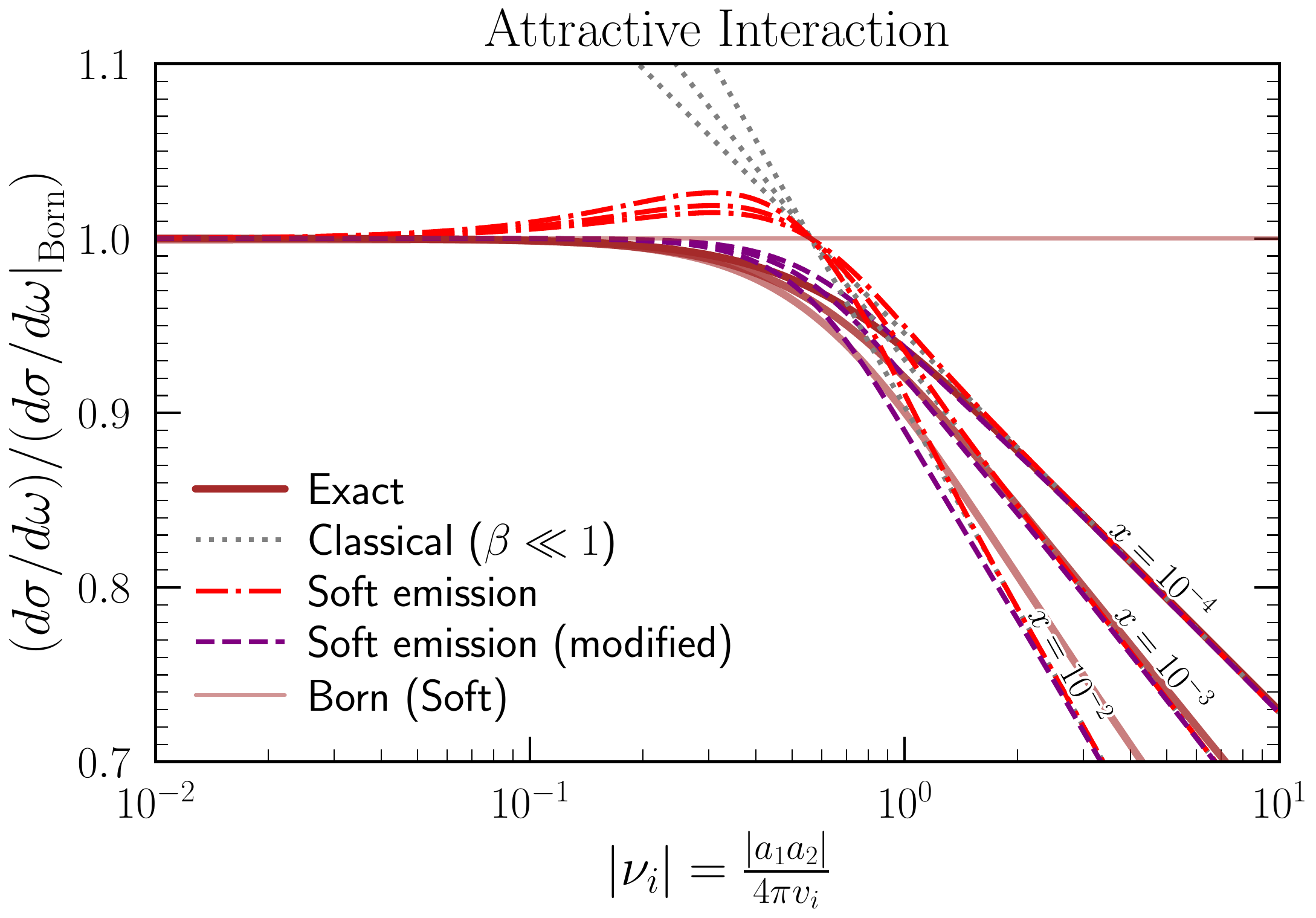}
  \caption{Dipole energy-differential cross section evaluated at fixed $x$-values and normalized to the soft Born expression from~\cite{Lankester--Broche:2025rkm}. \textit{Left panel}: repulsive interaction ($\zeta a_{1}a_{2}>0$); \textit{right panel}: attractive interaction ($\zeta a_{1}a_{2}<0$). The thick solid brown lines correspond to the exact QM result~\eqref{dipolegeneralexpression}, with increasing color intensity corresponding to $x=10^{-2},10^{-3},10^{-4}$, respectively. The red dash-dotted lines show the soft approximation~\eqref{dipolesoftcs} for $\vartheta_{\mathcal{D}}=|\nu_{i}|e^{\gamma}$ and the purple dashed lines for $\vartheta_{\mathcal{D}}^2=1+\nu_{i}^2e^{2\gamma}$. The thin horizontal brown line represents the soft Born expression from~\cite{Lankester--Broche:2025rkm}, and the gray dotted lines denote the soft-classical expression~\eqref{softdipoleclassical}.}
  \label{dipolesoftfigure}
\end{figure}

For $V$-emission, the soft dipole expression was derived in the original work~\cite{Weinberg:2019mai} and discussed in~\cite{Pradler:2020znn}. Since the dipole soft factor $\mathcal{A}_{\mathcal{D}}$ differs between $\phi$- and $V$-emission only by the overall prefactor $f_{\phi,V}$, the derivation proceeds identically in both cases. We therefore simply quote the generalized expression,
\begin{equation} \label{dipolesoftcs}
\begin{aligned}
\left. \omega \frac{d\sigma}{d\omega} \right|_{\text{soft}} = \mathcal{F}_{\mathcal{D}}^2\frac{f_{\phi,V}}{24 \pi^3 v_{i}^2} \left[\ln\left(\frac{4}{x\, \vartheta_{\mathcal{D}} }  \right)+S_{i}S_{f}|_{x\to0} \ln\left(\vartheta_{\mathcal{D}}\right)\right] ,
\end{aligned}
\end{equation}
where $\vartheta_{\mathcal{D}}=\sqrt{1+16\sin^2(\theta_c/2)/x^2}$ is obtained from integrating~\eqref{Weinbergsoftprescription} and taking the small-$x$ limit. In the limit $|\nu_{i}| \ll 1$, the Sommerfeld factor product $S_{i}S_{f}|_{x\to0} \to 1$, and the expression reduces to its Born limit as derived in~\cite{Pradler:2020znn,Lankester--Broche:2025rkm}. In the opposite regime, where $|\nu_{i}| \gg 1$, the parameter $S_{i}S_{f}|_{x\to0} \to 0$, and the value of $\vartheta_{\mathcal{D}}$ is obtained by matching to its classical counterpart~\eqref{softdipoleclassical}, yielding $\vartheta_{\mathcal{D}}\simeq |\nu_{i}|e^{\gamma} \gg1 $ where $\gamma \approx 0.5772 $ is the Euler-Mascheroni constant. The corresponding expression is plotted in Fig.~\ref{dipolesoftfigure}, and the limitations of this soft approximation are discussed in more detail at the end of this section.

\subsubsection{Quadrupole} 
For quadrupole emission, in addition to distinguishable particle scattering, the case of
identical particle scattering must be investigated. The associated differential elastic
cross section (see, e.g.,~\cite{Landau:1981wop}) reads,
\begin{equation} \label{identical2-2}
\begin{aligned}
    \left.\frac{d\sigma}{d\cos{\theta}} \right|^{\text{Iden.}}_{\vec{v}_{i}\to \vec{v}_{f}}
    &=\frac{a^4}{2\pi\mu^2} \left[ \frac{1}{|\vec{v}_{i}-\vec{v}_{f}|^4}
    +  \frac{1}{|\vec{v}_{i}+\vec{v}_{f}|^4} \right. \\ & \left.
    + 2\frac{(-1)^{2s}}{2s+1} \frac{1}{|\vec{v}_{i}-\vec{v}_{f}|^2 |\vec{v}_{i}+\vec{v}_{f}|^2}
    \cos\left(\nu_{i}\ln\frac{|\vec{v}_{i}-\vec{v}_{f}|^2}{|\vec{v}_{i}+\vec{v}_{f}|^2}\right) \right],
\end{aligned}
\end{equation}
and must be multiplied by the quadrupole soft factors $\mathcal{A}_{\mathcal{Q}}$. In contrast to the dipole case, the latter are model-dependent beyond an overall numerical prefactor and are given for each model below. Nevertheless, all quadrupole soft factors share the angular dependence $\mathcal{A}_{\mathcal{Q}}|_{x\to0}\propto 1-\cos^2\theta$, thereby canceling the forward singularity of the oscillatory interference terms in~\eqref{identical2-2}. As a result, these terms can be treated
separately from the soft prescription~\eqref{Weinbergsoftprescription} for each model. Their integrand
remains bounded as $x\to0$, such that the angular integration can be performed directly using their soft leading-order expression and yields interference terms proportional to 
\begin{equation}\label{interfintegral}
\int_0^1 d\cos\theta\,
\cos\left(\nu_i\ln\frac{1-\cos\theta}{1+\cos\theta}\right)
=\sqrt{\left.S_{i}S_{f} \right|_{x\to0}},
\end{equation}
which goes to unity for $|\nu_i|\ll1$, and vanishes
for $|\nu_{i}|\gg 1$ as expected from the classical regime. Once these interference terms are treated separately, the angular integration of the direct
and exchange terms of~\eqref{identical2-2} over $\cos\theta\in[0,1]$ reduces to the
distinguishable case.

\paragraph{$V$-emission}
For  $\chi_{1}\chi_{2}\to\chi_{1}\chi_{2}V$ and $S_{1}S_{2}\to S_{1} S_{2}V$, the soft factor reads at quadrupole order~\cite{Pradler:2020znn,Lankester--Broche:2025rkm},
\begin{equation}
 \mathcal{A}^{V}_{\mathcal{Q}} = \left(\frac{g_{1}}{m_{1}^2}+ \frac{g_{2}}{m_{2}^2}\right)^2\frac{\mu^4v_{i}^4}{30\pi^2} \left[4x^2+3(x-1)\cos^2\theta-3x+3\right],
\end{equation}
leading to the following expression of the soft quadrupole energy-differential cross section,
\begin{equation} 
\label{softweinbergV}
\begin{aligned}
\left.\omega\frac{d\sigma}{d\omega}\right|_{\text{soft}}
=\frac{\mu^2\mathcal{F}_\mathcal{Q}^2}{120\pi^3} &\left[-3+\frac{6}{\vartheta_{\mathcal{Q}}^2+1}+6\ln\vartheta_{\mathcal{Q}}
+\left.S_iS_f\right|_{x\to0}\left(13-\frac{6}{\vartheta_{\mathcal{Q}}^2+1}+6\ln\left(\frac{4}{x\,\vartheta_{\mathcal{Q}}}\right)\right) \right. \\& \left.
+\frac{3\Theta(-1)^{2s}}{2s+1} \sqrt{\left.S_iS_f\right|_{x\to0}} \right].
\end{aligned}
\end{equation}
Here, $\vartheta_{\mathcal{Q}}\equiv\cot(\theta_c/2)$, $\Theta=0\, (1)$ for distinguishable (identical) particle scattering and $s=0\,(1/2)$ for bosonic (fermionic) DM.\footnote{This expression improves on the one derived in~\cite{Pradler:2020znn}, where the Sommerfeld factors were applied to the region $\theta>\theta_c$ instead of the forward region, and the interference term was treated differently.}
\paragraph{$\phi$-emission}
We now turn to quadrupole $\phi$-emission, where we use the soft factors obtained in~\cite{Lankester--Broche:2025rkm}. For $\chi_{1}\chi_{2}\to \chi_{1}\chi_{2} \phi,\, \tilde{\chi}_{1}\tilde{\chi}_{2}\to \tilde{\chi}_{1}\tilde{\chi}_2 \phi$, the latter reads,
\begin{equation}  
 \mathcal{A}^{\phi\chi}_{\mathcal{Q}} = \left(\frac{y_{1}}{m_{1}^2}+ \frac{y_{2}}{m_{2}^2}\right)^2\frac{\mu^4v_{i}^4}{60\pi^2} \left[7x^2+4(x-1)\cos^2{\theta}-4x+4\right],
\end{equation}
which yields the following soft quadrupole energy-differential cross section,
\begin{equation} 
\begin{aligned}
\label{softweinbergFphi}
\left.\omega\frac{d\sigma}{d\omega}\right|_{\text{soft}}
=\frac{\mu^2\mathcal{F}_\mathcal{Q}^2}{120\pi^3} &\left[-2+\frac{4}{\vartheta_{\mathcal{Q}}^2+1}+4\ln\vartheta_{\mathcal{Q}}
+\left.S_iS_f\right|_{x\to0}\left(12-\frac{4}{\vartheta_{\mathcal{Q}}^2+1}+4\ln\left(\frac{4}{x\,\vartheta_{\mathcal{Q}}}\right)\right) \right. \\ & \left. 
-\Theta \sqrt{\left.S_iS_f\right|_{x\to0}} \right].
\end{aligned}
\end{equation}

Finally, for $S_{1}S_{2}\to S_{1} S_{2}\phi$ and $\tilde S_{1} \tilde S_{2}\to \tilde S_{1} \tilde S_{2}\phi$, using the soft factor, 
\begin{equation} 
 \mathcal{A}^{\phi S}_{\mathcal{Q}}= \left(\frac{A_{1}}{m_{1}^3}+ \frac{A_{2}}{m_{2}^3}\right)^2\frac{\mu^4v_{i}^4}{60\pi^2} \left[3x^2+(x-1)\cos^2{\theta}-x+1\right],
\end{equation}
we obtain the soft quadrupole energy-differential cross section,
\begin{equation} \label{softweinbergSphi}
\begin{aligned}
\left.\omega\frac{d\sigma}{d\omega}\right|_{\text{soft}}
=\frac{\mu^2\mathcal{F}_\mathcal{Q}^2}{30\pi^3} &\left[-\frac{1}{2}+\frac{1}{\vartheta_{\mathcal{Q}}^2+1}+\ln\vartheta_{\mathcal{Q}}
+\left.S_iS_f\right|_{x\to0}\left(\frac{11}{2}-\frac{1}{\vartheta_{\mathcal{Q}}^2+1}+\ln\left(\frac{4}{x\,\vartheta_{\mathcal{Q}}}\right)\right) \right. \\ &\left.
+\frac{\Theta}{2}\sqrt{\left.S_iS_f\right|_{x\to0}}\right].
\end{aligned}
\end{equation}

In the limit $|\nu_i|\gg1$, where $S_iS_f|_{x\to0}\to0$, these results can be matched to their classical soft
counterparts~\eqref{softquadclassicalV}--\eqref{softquadclassicalSphi} which yields
\begin{equation}
\label{xiQmatched}
\vartheta_{\mathcal{Q}}=\frac{2e^{-\gamma}}{\beta}\times
\begin{cases}
e^{13/6}
& \text{for } S_1 S_2\to S_1 S_2 V,\quad
\chi_1 \chi_2\to \chi_1 \chi_2 V,\\[3mm]
e^{3}
& \text{for } \chi_1 \chi_2\to \chi_1 \chi_2 \phi,\quad
\tilde\chi_1 \tilde\chi_2\to \tilde\chi_1 \tilde\chi_2 \phi,\\[3mm]
e^{11/2}
& \text{for } S_1 S_2\to S_1 S_2 \phi,\quad
\tilde S_1 \tilde S_2\to \tilde S_1 \tilde S_2 \phi.
\end{cases}
\end{equation}
We note that the terms proportional to $1/(\vartheta_{\mathcal{Q}}^2+1)$ in~\eqref{softweinbergV}, \eqref{softweinbergFphi} and~\eqref{softweinbergSphi} vanish identically in the Born
limit $|\nu_i|\ll1$, where $S_iS_f|_{x\to0}\to1$, and are of order $\beta^2$ in the quasi-classical
regime, since $\vartheta_{\mathcal{Q}}\gg1$ for $\beta\ll1$. They can therefore be neglected. Accordingly, inserting the matched value that parametrizes the critical scattering angle
\eqref{xiQmatched}, the three expressions take the common form
\begin{equation} \label{softquadmatched}
\left.\omega\frac{d\sigma}{d\omega}\right|_{\text{soft}}
=\frac{\mu^2\mathcal F_{\mathcal Q}^2}{120\pi^3}\left[c_B+c_L\left(\ln\frac{4}{x}-\left(1-\left.S_iS_f\right|_{x\to 0}\right)\ln\Xi\right)+c_I\Theta\sqrt{\left.S_iS_f\right|_{x\to0}}\right],
\end{equation}
where we define $\Xi=|\nu_i|e^{\gamma}$ and the coefficients read,
\begin{equation}
\{c_B,c_L,c_I\}=
\begin{cases}
\displaystyle\left\{10,6,\frac{3(-1)^{2s}}{2s+1}\right\}
& \text{for } S_1 S_2\to S_1 S_2 V,\quad
\chi_1 \chi_2\to \chi_1 \chi_2 V,\\[4mm]
\left\{10,4,-1\right\}
& \text{for } \chi_1 \chi_2\to \chi_1 \chi_2 \phi,\quad
\tilde\chi_1 \tilde\chi_2\to \tilde\chi_1 \tilde\chi_2 \phi,\\[4mm]
\left\{20,4,2\right\}
& \text{for } S_1 S_2\to S_1 S_2 \phi,\quad
\tilde S_1 \tilde S_2\to \tilde S_1 \tilde S_2 \phi.
\end{cases}
\end{equation}
We note that the soft prescription~\eqref{Weinbergsoftprescription} only modifies the argument of the logarithm, as in the dipole case~\eqref{dipolesoftcs}. Indeed, the coefficients $c_B$, when multiplied by the corresponding overall prefactor, reproduce the non-logarithmic terms of both the soft Born expressions for distinguishable particle scattering derived in~\cite{Lankester--Broche:2025rkm} and their soft classical counterparts~\eqref{softquadclassicalV}--\eqref{softquadclassicalSphi}.

Finally, the soft dipole and quadrupole approximations derived within this section apply to both attractive and repulsive interactions. This is trivial in the Born regime and remains true in the quasi-classical regime, since the characteristic suppression factor $\exp(-2\pi\beta)$ for repulsive interactions approaches unity for $\beta\ll1$.

\begin{figure} 
    \centering
    \makebox[\linewidth][c]{%
    \includegraphics[width=1\linewidth]{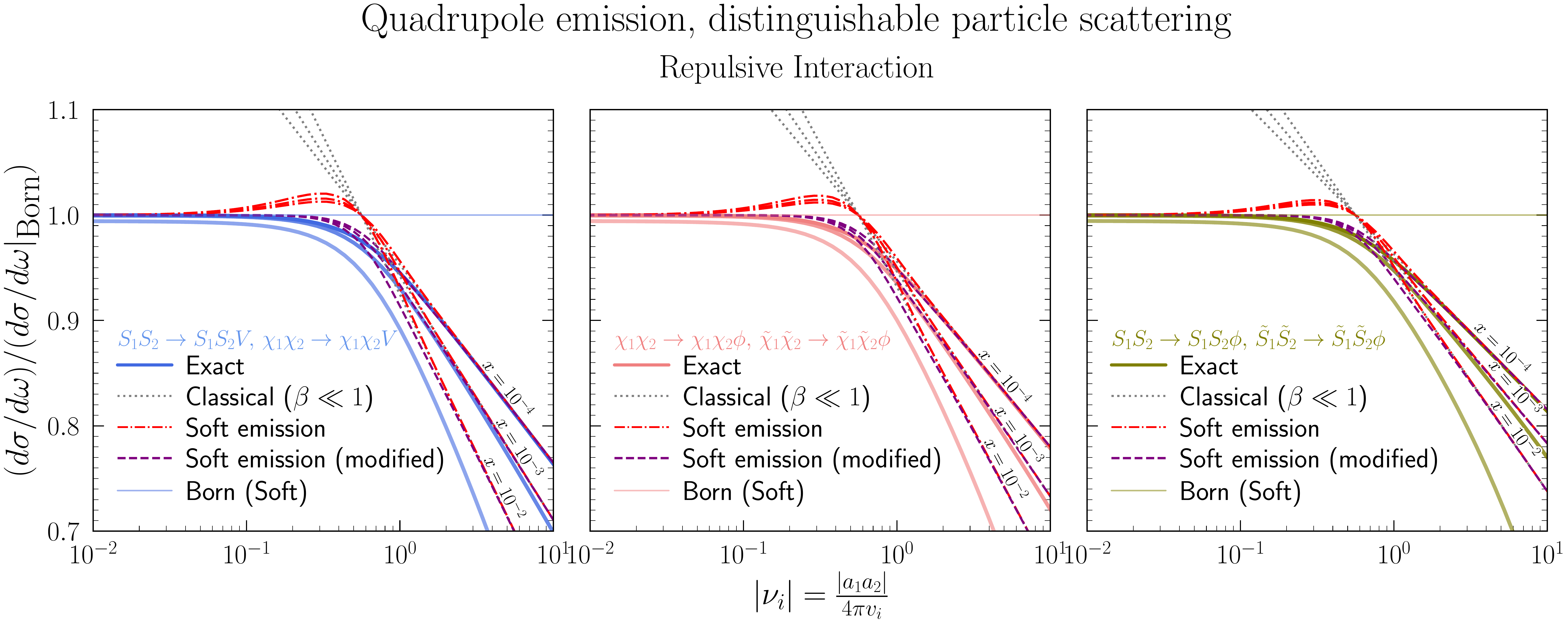}} 
    
    \makebox[\linewidth][c]{%
    \includegraphics[width=1\linewidth]{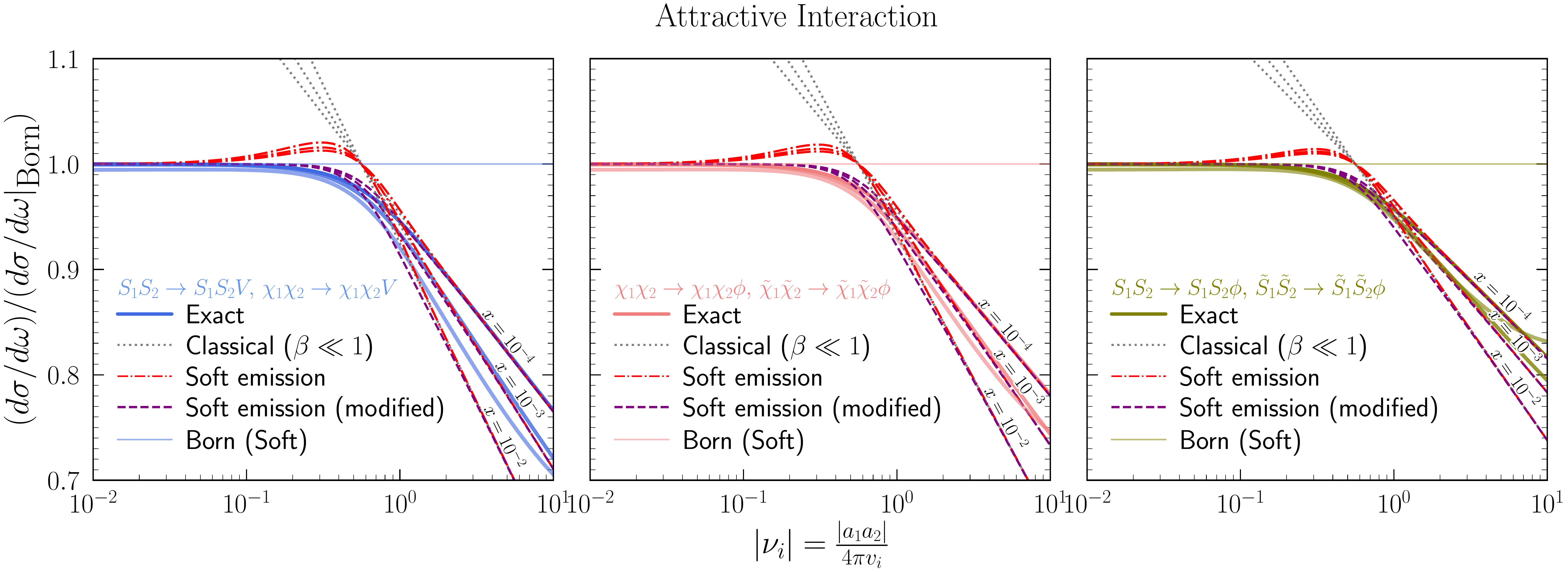}}
    \caption{Quadrupole energy-differential cross sections for distinguishable particle scattering, evaluated at fixed $x$-values and normalized to the soft Born expressions from~\cite{Lankester--Broche:2025rkm}. \textit{Upper panels}: repulsive interaction ($\zeta a_{1}a_{2}>0$); \textit{lower panels}: attractive interaction ($\zeta a_{1}a_{2}<0$). \textit{Left panels}: $\chi_{1}\chi_{2}\to\chi_{1}\chi_{2}V$ and $S_{1}S_{2}\to S_{1}S_{2}V$; \textit{middle panels}: $\chi_{1}\chi_{2}\to\chi_{1}\chi_{2}\phi$ and $\tilde{\chi}_{1}\tilde{\chi}_{2}\to\tilde{\chi}_{1}\tilde{\chi}_{2}\phi$; \textit{right panels}: $S_{1}S_{2}\to S_{1}S_{2}\phi$ and $\tilde{S}_{1}\tilde{S}_{2}\to\tilde{S}_{1}\tilde{S}_{2}\phi$. The solid lines correspond to the exact QM results~\eqref{DEDcsV} and~\eqref{DEDcsphi}, with increasing color intensity corresponding to $x=10^{-2},10^{-3},10^{-4}$, respectively. The red dash-dotted lines show the soft approximations~\eqref{softquadmatched} evaluated at $\Theta=0$ for $\Xi=|\nu_{i}|e^{\gamma}$, and the purple dashed lines for $\Xi^{2}=1+\nu_{i}^{2}e^{2\gamma}$. The thin horizontal light lines represent the soft Born expressions from~\cite{Lankester--Broche:2025rkm}, and the gray dotted lines denote the classical soft expressions~\eqref{softquadclassicalV}--\eqref{softquadclassicalSphi}.}
    \label{FigSoftQuadrupoleDiff}    
\end{figure}

\begin{figure} 
    \centering
    \makebox[\linewidth][c]{%
    \includegraphics[width=1\linewidth]{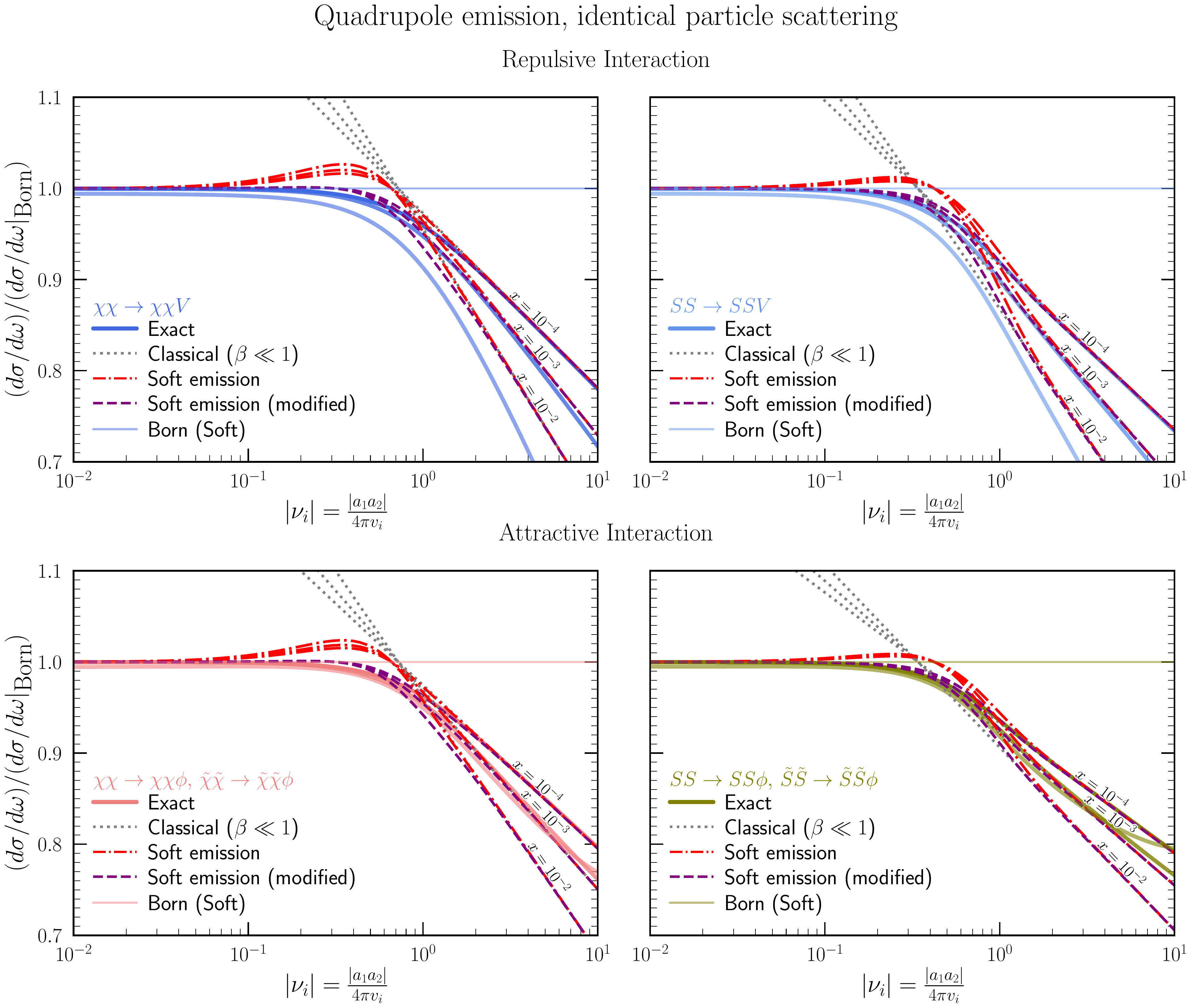}}
    
    \caption{Same as in Fig.~\ref{FigSoftQuadrupoleDiff}, but for identical particle scattering. \textit{Upper panels}: repulsive interaction ($\zeta a_{1}a_{2}>0$), with $\chi\chi\to\chi\chi V$ (\textit{left}) and $SS\to SSV$ (\textit{right}). \textit{Lower panels}: attractive interaction ($\zeta a_{1}a_{2}<0$), with $\chi\chi\to\chi\chi\phi$ and $\tilde{\chi}\tilde{\chi}\to\tilde{\chi}\tilde{\chi}\phi$ (\textit{left}) and $SS\to SS\phi$ and $\tilde{S}\tilde{S}\to\tilde{S}\tilde{S}\phi$ (\textit{right}). The exact QM results are given by~\eqref{DEDidentical}, while the soft approximations are obtained from~\eqref{softquadmatched} with $\Theta=1$.}
    \label{FigSoftQuadrupoleIdent}    
\end{figure}

The dipole~\eqref{dipolesoftcs} and quadrupole~\eqref{softquadmatched} soft energy-differential cross sections are plotted in Figs.~\ref{dipolesoftfigure}--\ref{FigSoftQuadrupoleIdent} against their exact QM and soft classical counterparts.  Two remarks can be drawn from these comparisons. First, the restrictive soft classical condition $x|\nu_{i}|/2\ll 1$ limits the range of applicability of the soft approximations compared to the Born regime, which only requires $x\ll 1$.  Second, these soft energy-differential cross sections exhibit a similar behavior across all models in the Born and in the quasi-classical regime, including those involving $\phi$-emission.

\paragraph{Limitation of the soft prescription} By construction, the soft approximation~\eqref{Weinbergsoftprescription} recovers the correct features of the exact QM results in the Born~$|\nu_{i}|\ll1$ and in the quasi-classical regime for~$|\nu_{i}|\gg1$ and~$\beta \ll 1$. However, this is not the case in the intermediate regime $|\nu_i|\sim1$. In particular, once the argument $|\nu_{i}|e^{\gamma}$ of the logarithm  in~\eqref{dipolesoftcs} and~\eqref{softquadmatched} drops below unity, 
the soft expressions exceed the soft Born result as illustrated in Figs.~\ref{dipolesoftfigure}--\ref{FigSoftQuadrupoleIdent}. To overcome this limitation, we consider the simple substitution $|\nu_{i}|e^{\gamma} \to \sqrt{1+|\nu_{i}|^2e^{2\gamma}}$ in the logarithmic arguments of~\eqref{dipolesoftcs} and~\eqref{softquadmatched}.\footnote{At dipole order, this substitution amounts to evaluating for small $x$ and $\theta_c$ the parameter  $\vartheta_{\mathcal{D}}^2\simeq 1+4\theta_c^2/x^2$, using the critical angle $\theta_c\simeq x|\nu_i|e^{\gamma}/2$ obtained by matching in the regime $|\nu_i|\gg1$. Although a different parametrization, $\vartheta_{\mathcal{Q}}=\cot(\theta_c/2)$, is employed at quadrupole order, the forward angular integrals exhibit the same logarithmic dependence on $\theta_c$, motivating us to apply the same substitution for $\Xi$.} This substitution leaves the asymptotic predictions of the latter unchanged in both the Born regime, where the dependence on the argument of the logarithm drops out, and the quasi-classical regime. At the same time, it improves the agreement with the exact QM results in the intermediate regime and prevents~\eqref{Weinbergsoftprescription}, once matched, from exceeding its Born counterpart.

\section{Effective energy loss rate } \label{ENRsection}

A quantity of particular interest is the effective energy loss rate~\cite{Landau:1975pou,Pradler:2020znn}, 
\begin{equation} \label{partialenergylossrate}
    \Sigma(v_{i}) =\int_{m_{\phi,V}}^{\mu v_{i}^2/2} d\omega \,\omega  \frac{d \sigma}{d\omega},
\end{equation}
which highlights the velocity dependence of the dissipative process across the different kinematic regimes. For a system described by any of the dSIDM scenarios considered, this quantity determines the dissipated energy once averaged over the velocity distribution of the DM particles. 
The energy radiated per unit time and volume is given by
\begin{equation}
\label{avgcool}
\dot{\epsilon} = \frac{n_{1}n_{2}}{1+\delta_{12}} \left\langle v_{i}\, \Sigma(v_{i}) \right\rangle, 
\end{equation}
where $n_{1,2}$ are the DM particle number densities. The average is over the NR relative velocity distribution of~$v_i$ and $\delta_{12}=1$ for identical particle scattering with $n_1=n_2$ and zero otherwise. For a Maxwell--Boltzmann distributed gas, Eq.~\eqref{avgcool} reduces to~(5.3) of Part~I~\cite{Lankester--Broche:2025rkm}.
Thus, the results presented in this section can be used to establish the link between the microscopic description of dissipative processes and macroscopic cooling; see, e.g.,~\cite{Foot:2014uba,1705.10341,Pradler:2021lus,Roy:2026qjv} for applications.

While the effective energy loss rate~\eqref{partialenergylossrate} for massless emission can be evaluated analytically in the different asymptotic regimes studied in Sec.~\ref{asymptoticlimit}, numerical tools are required to evaluate the exact expressions derived in Sec.~\ref{sectionfullQMtreatment}, as well as the corresponding results for massive emission.\footnote{For an attractive interaction, an approximate expression at dipole order, valid for all $|\nu_i|$, was given in~\cite{Pradler:2021lus} in terms of the Gaunt factor of electron-ion bremsstrahlung.} For this purpose, we rely on \textsc{Arb}~\cite{7891956}, a C library for arbitrary-precision ball arithmetic, allowing us to evaluate the hypergeometric functions in the quasi-classical regime, where both $|\nu_{i,f}|$ and $z$ become large.

In the following, we give the expressions for the effective energy loss rates in the Born and quasi-classical limits studied in Secs.~\ref{BornSection} and~\ref{Quasiclassicalsection}, respectively. We further investigate the behavior of these emission rates in the intermediate regime and for massive emission, where neither of these asymptotic limits gives an accurate description.  While the difference in velocity and coupling dependence between these regimes is already discussed for photon emission in~\cite{Pradler:2020znn} and for graviton emission in~\cite{Steane:2023gme}, we additionally discuss how the model dependence manifests itself in each regime.
\subsection{Born limit }
In this section, we quote the Born-level results derived in~\cite{Lankester--Broche:2025rkm}, prior to the assumption of a Maxwell--Boltzmann velocity distribution and without the velocity average. We refer the reader to this paper for comparisons of the corresponding velocity-averaged rates with the literature. 

For massless emission, the effective energy loss rates can be obtained analytically. For distinguishable particle scattering, they read
\begin{equation} \label{ENRborndist}
   \Sigma(v_i)\big|_{\text{Born,dist.}} = \frac{f_{\phi,V}\,\mu}{24\pi^3}\left[\mathcal{F}_\mathcal{D}^2 + c_\Sigma\,\mu^2\mathcal{F}_\mathcal{Q}^2\, v_i^2\right] \qquad (|\nu_{i,f}|\ll 1),
\end{equation}
where $\mathcal{F_{D,Q}}$ and $f_{\phi,V}$ are given in~\eqref{prefactordipole} and~\eqref{factorQ}, and
\begin{equation} 
c_\Sigma =
\begin{cases}
5/6 & \text{for } \chi_1\chi_2\to\chi_1\chi_2V,\ S_1S_2\to S_1S_2V,\\
4/3 & \text{for } \chi_1\chi_2\to\chi_1\chi_2\phi,\ \tilde\chi_1\tilde\chi_2\to\tilde\chi_1\tilde\chi_2\phi,\\
2 & \text{for } S_1S_2\to S_1S_2\phi,\ \tilde S_1\tilde S_2\to\tilde S_1\tilde S_2\phi.
\end{cases}
\end{equation}
The identical particle scattering counterparts are given by
\begin{subequations} \label{ENRborniden}
\begin{numcases}{
 \displaystyle
 \left. \Sigma(v_{i}) \right|_{\text{Born},\,\text{iden.}}
 =
 \frac{v_{i}^2}{2304\,m\pi^3} \times
}
\displaystyle g^6 \, 5\left(44-3\pi^2\right)
& for $\chi \chi \to \chi \chi V$, \label{ENRbornVchi}\\[3mm]
\displaystyle g^6\,10\left(3\pi^2-20\right)
& for $SS \to SS V$, \label{ENRbornVS} \\[3mm]
\displaystyle y^6\,4\left(44-3\pi^2\right)
& for $\chi \chi \to \chi \chi \phi$,
$\tilde{\chi}\tilde{\chi} \to \tilde{\chi}\tilde{\chi}\phi$, \label{ENRbornphichi} \\[3mm]
\displaystyle \left(\frac{A}{m}\right)^6
\, \frac{3}{16}\left(3\pi^2-20\right)
& for $SS \to SS \phi$,
$\tilde{S}\tilde{S} \to \tilde{S}\tilde{S}\phi$. \label{ENRbornphiS}
\end{numcases}
\end{subequations}
Our results for $V$-emission, at dipole and quadrupole order, agree with the ones derived in~\cite{Pradler:2020znn}.

One important feature of the Born regime is that the effective energy loss rate is insensitive to the sign of the interaction, while distinguishing between identical and non-identical particle scattering, leading to the different numerical prefactor between~\eqref{ENRborndist} and~\eqref{ENRborniden}. However, this sensitivity does not affect the overall velocity dependence of the rates, with quadrupole emission being velocity-suppressed by a factor of $v_{i}^2$ relative to its dipole counterpart in both cases. 

\paragraph{Model dependence} The model dependence of the rates only reduces to a difference in the numerical prefactors. At dipole order, the effective energy loss rate for $V$-emission is enhanced by a factor of 2 compared to massless $\phi$-emission, whereas at quadrupole order the differences are more diverse and must be compared on a case-by-case basis~\cite{Lankester--Broche:2025rkm}. 

In Fig.~\ref{FigNERdipole} we plot the first term of the effective rate~\eqref{ENRborndist}. 
The second term of~\eqref{ENRborndist} and the rates for identical particle scattering~\eqref{ENRborniden} are shown in the upper and lower panels of Fig.~\ref{ENRQuadrupole}, respectively. We note that at dipole and quadrupole order (for both identical and distinguishable particle scattering), independently of the dissipative model chosen, the Born expressions given in this section show good agreement with the exact QM results for $|\nu_{i}| \lesssim 10^{-1}$.

\subsection{Quasi-classical limit} \label{quasi-classicalNRG}
We now turn to the quasi-classical limit. We emphasize that in contrast to the Born regime, the effective energy loss rates are sensitive to the sign of the interaction, and each case needs a dedicated treatment. However, for a given dissipative model, identical and distinguishable particle scattering yield the same results. Consequently, the expressions presented below apply to both cases. In the cooling rate~\eqref{avgcool}, they only differ by the factor $1/(1+\delta_{12})$.

\subsubsection{Attractive Interaction} For attractive interaction, we start by considering the asymptotic quasi-classical expressions derived in Sec.~\ref{Quasiclassicalsection} for $\beta\gg 1$.
The associated effective energy loss rates up to the quadrupole order read,
\begin{equation} \label{ENRclassicalassympatt}
\begin{aligned}
 \left. \Sigma(v_{i}) \right|_{\text{class.}}
    =\frac{\mu}{\pi^2} \left[ \frac{ f_{\phi,V}\mathcal{F}^2_{\mathcal{D}}}{48\sqrt{3}} + (1+\delta_{S\phi})\mu^2\mathcal{F}^2_{\mathcal{Q}}\frac{(|a_{1}a_{2}|)^{2/3}v_{i}^{4/3}}{80\sqrt[6]{3\pi}\Gamma(1/6) } \right] \quad (\zeta a_1a_2<0)
\end{aligned}
\end{equation}
with $a_{j}=g_{j},\,y_{j},\,A_{j}/2m_{j}$ and $\delta_{S\phi}=1$ for $S_1S_2\to S_1S_2\phi,\, \tilde S_1 \tilde S_2\to \tilde S_1 \tilde S_2 \phi $ and 0 otherwise. Our results at dipole and quadrupole order for $V$-emission agree with~\cite{Pradler:2020znn}.

While the dipole term exhibits the same velocity and coupling dependencies as the Born results~\eqref{ENRborndist}, it is not the case at quadrupole order. Parametrically, at fixed masses and couplings, the ratio of the quadrupole to the dipole rate reads,
\begin{equation}
  \frac{\left. \Sigma_{\mathcal{Q}}(v_{i}) \right|_{\text{class.}}}{\left. \Sigma_\mathcal{D}(v_{i}) \right|_{\text{class.}}}\propto v_{i}^2 |\nu_{i}|^{2/3}   \quad (\zeta a_1a_2<0).
\end{equation}
While the non-integer scaling of the quadrupole emission contribution stems from the asymptotic energy-differential cross sections~\eqref{quasiclassical1}, its physical origin can be inferred from the exact classical framework provided in App.~\ref{Appendixclassical}. Indeed, for an attractive interaction, the classical effective energy loss diverges due to the contribution from vanishing impact parameters $\rho\to0$.\footnote{This asymptotic behavior can be directly observed from the derivation provided in App.~\ref{App.TotalENRrepu} where the quadrupole contribution for an attractive interaction ($\zeta a_{1}a_{2}<0$) yields
\begin{equation}
    \lim_{\rho \to 0}   \frac{1}{\rho} \frac{d}{d\rho}(\left.\Sigma_{\mathcal{Q}}(v_{i}) \right|_{\text{class.}}) \propto \rho^{-7}.
\end{equation}} This region corresponds to increasingly small distances of closest approach, leading to the emission of arbitrarily hard radiation modes. The QM treatment imposes the kinematic upper bound $\omega_{\max}=\mu v_i^2/2$, which regulates this divergence and yields this anomalous velocity scaling previously identified in~\cite{Galtsov:1974grc,Galstov:1976Bremsstrahlung}.

Considering the soft counterparts, obtained by integrating~\eqref{softdipoleclassical}--\eqref{softquadclassicalSphi}, we note that the condition $\beta \ll 1$ introduces an upper cutoff at $\omega\sim \mu v_{i}^2/|\nu_{i}|$. Using the latter, one finds that the hard contribution dominates over the soft one by
\begin{equation}
    \frac{\Sigma(v_{i})|_{\beta\gg1}}{\Sigma(v_{i})|_{\beta\ll1}}\propto \begin{cases}
      |\nu_{i}|\quad &\text{for dipole emission,}\\
      |\nu_{i}|^{5/3}\quad &\text{for quadrupole emission.}
    \end{cases}
    \qquad (\zeta a_1a_2<0)
\end{equation}

\subsubsection{Repulsive Interaction}
In the case of a repulsive interaction, the quasi-classical energy-differential cross sections are exponentially suppressed for $\beta\gg1$, such that this region no longer dominates the effective energy loss rate~\cite{Pradler:2020znn}. In fact, the contributions from the $\beta\ll1$ and $\beta\gg1$ regimes are parametrically of the same order. We therefore derive the total classical effective energy loss~\eqref{classicalsigmaepsilon} directly from the radiated intensities~\eqref{IntensityV} and~\eqref{Intensityphi} following~\cite{Landau:1975pou}, rather than relying on separate asymptotic expressions. The details of the calculation are given in App.~\ref{App.TotalENRrepu}. We obtain
\begin{subequations} \label{ENRclassicalrepulsive}
\begin{numcases}
 {\left. \Sigma(v_{i}) \right|_{\text{class.}}
    = \frac{\mu f_{\phi,V}\mathcal{F}^2_{\mathcal{D}}}{144\pi^2|\nu_{i}|} + \mu^3\mathcal{F}^2_{\mathcal{Q}}\frac{v_{i}^2}{\pi^2|\nu_{i}|}\times}
\displaystyle{\frac{1}{72}} & for $\ \substack{\displaystyle{S_1S_2\to S_1S_2 V},\\[5pt]
\displaystyle{\chi_1\chi_2\to \chi_1\chi_2 V},}$ \label{ENRclassrepuchiV} \\[5pt]
\displaystyle{\frac{1}{60}} & for $\ \substack{\displaystyle{S_1S_2\to S_1S_2 \phi},\\[5pt]
\displaystyle{\tilde{S}_1\tilde{S}_2\to \tilde{S}_1\tilde{S}_2 \phi},}\qquad (\zeta a_1a_2>0)$ \label{ENRclassrepuphiS} \\[5pt]
\displaystyle{\frac{1}{90}} & for $\ \substack{\displaystyle{\chi_1\chi_2\to \chi_1\chi_2 \phi},\\[5pt]
\displaystyle{\tilde{\chi}_1\tilde{\chi}_2\to \tilde{\chi}_1\tilde{\chi}_2 \phi}.}$ \label{ENRclassrepuchiS}
\end{numcases}
\end{subequations}
In contrast to the attractive case, there is no inherent divergence at small impact parameters, and the quadrupole emission rate remains suppressed by $v_{i}^2$ relative to dipole emission, as in the Born regime. However, the emission rates~\eqref{ENRclassicalrepulsive} are further suppressed by a factor of $|\nu_{i}|^{-1}$ compared to their Born counterparts, reflecting the strong exponential suppression of the hard emission modes. This relative suppression of the rates for repulsive compared to attractive interactions agrees at dipole order with the result obtained in~\cite{PhysRevA.33.3002} for electron and positron bremsstrahlung.

\paragraph{Model dependence} The difference arising from the choice of the dissipative model reduces to a difference in the numerical prefactor as in the Born regime. At dipole order, $\phi$-emission is half of the $V$-emission for the two signs of interaction.\footnote{This result is consistent with~\cite{Ren:1993bs}, where the total power of a radiating scalar charge is derived classically and found to be half of its electromagnetic counterpart.} At quadrupole order, the model dependence varies between attractive and repulsive interactions. This is a direct consequence of the part of the energy spectrum that contributes to the derivation of the rates~\eqref{ENRclassicalassympatt}--\eqref{ENRclassicalrepulsive}. For attractive interaction, the latter are dominated by hard emission modes. As a result, $V$-emission and $\phi$-emission from fermionic DM share the same emission rate. On the other hand, for a repulsive interaction, the effective energy loss rates are sensitive to the soft-emission region of the spectrum. The model dependence of the latter varies from one model to another, as can be inferred from~\eqref{softquadclassicalV}--\eqref{softquadclassicalSphi}, and is reflected by the quadrupole terms of~\eqref{ENRclassicalrepulsive}.

\begin{figure} 
 \centering
 \setlength{\dipoletitlesize}{\dimexpr\textwidth*72/2844\relax}%
  \font\dipoletitlefont=cmr17 at \dipoletitlesize
  {\dipoletitlefont Dipole emission}\\[4pt]
     \makebox[\linewidth][c]{%
        \includegraphics[width=0.50\linewidth]{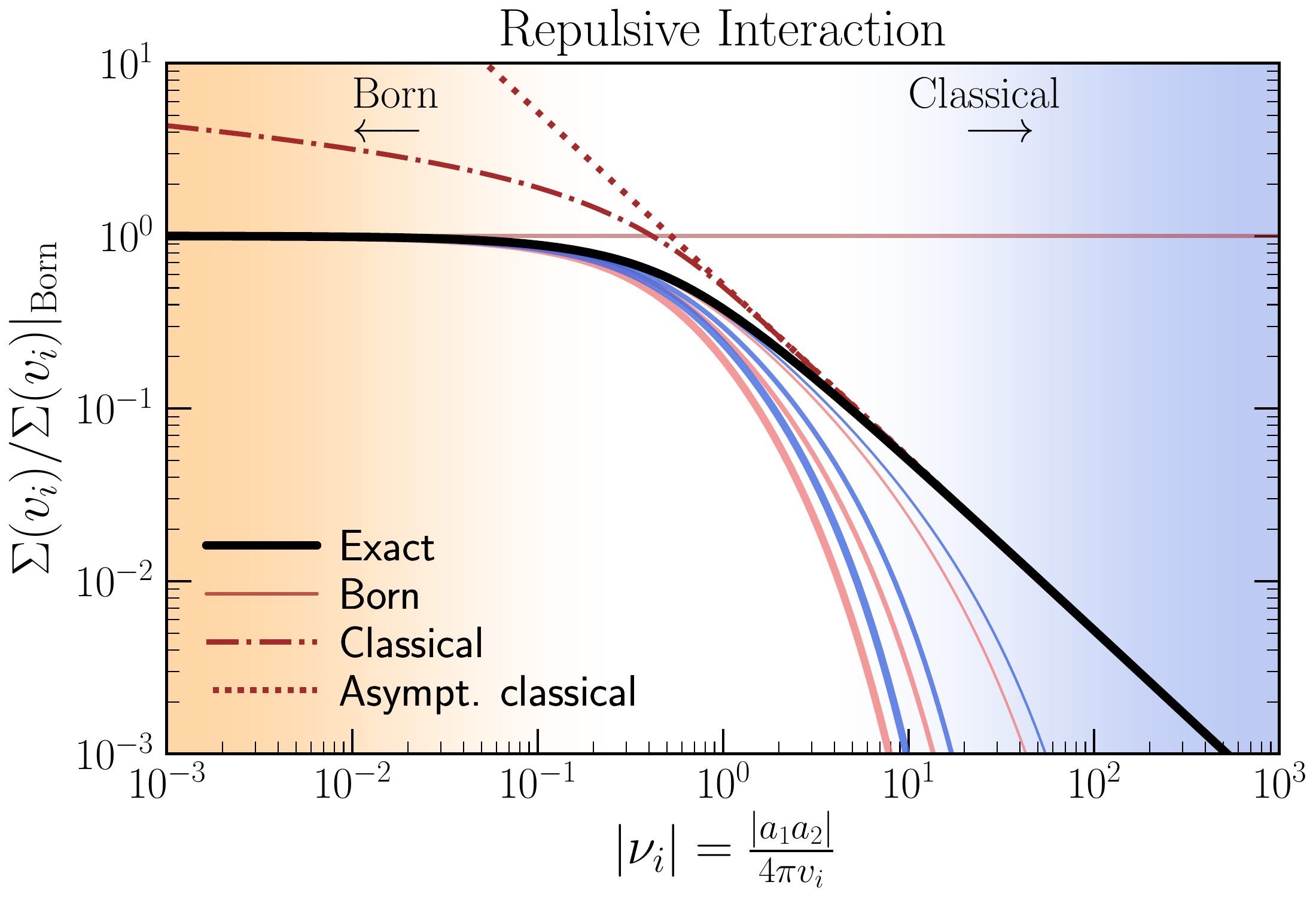}%
        \includegraphics[width=0.50\linewidth]{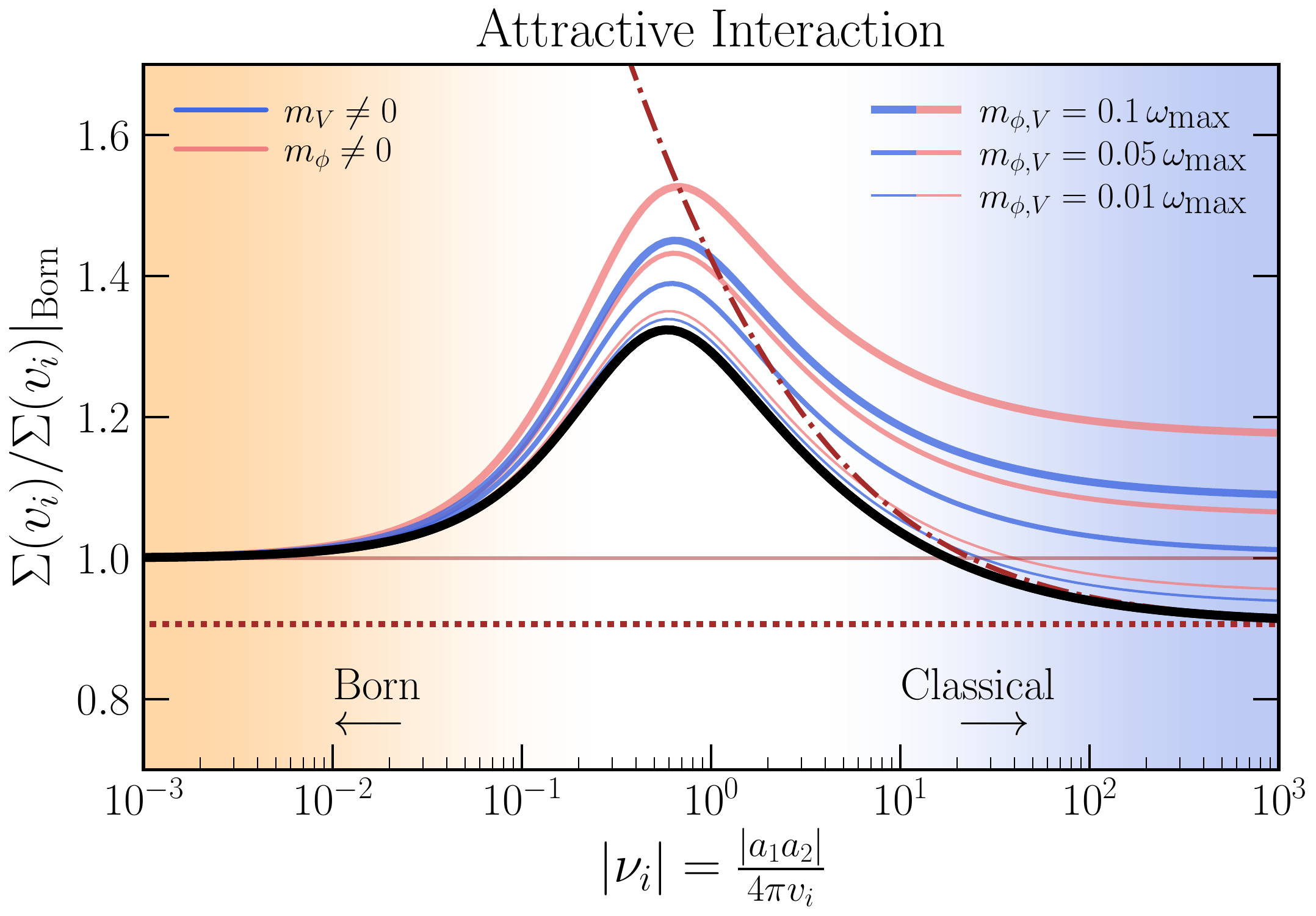}%
    }
    \caption{Dipole effective energy loss rate normalized to the Born result for the same value of~$m_{\phi,V}$. \textit{Left panel}: repulsive interaction ($\zeta a_{1}a_{2}>0$); \textit{right panel}: attractive interaction ($\zeta a_{1}a_{2}<0$). The solid black lines show the exact QM result obtained from~\eqref{dipolegeneralexpression} for massless emission, while the solid pink and blue lines show the corresponding results for massive $\phi$-emission and $V$-emission, respectively, at $m_{\phi,V}/\omega_{\text{max}}=0.01,\,0.05,\,0.1$ (from thinnest to thickest). The thin solid brown line represents the Born result for massless emission, given by the first term of~\eqref{ENRborndist}. For massive emission, the Born results are obtained from the expressions derived in~\cite{Lankester--Broche:2025rkm}. The dash-dotted lines show the classical results obtained from~\eqref{classicaldipolecsfinal} and~\eqref{classicaldipolecsfinalrepulsive}, while the dotted lines show their asymptotic expressions, given by the first terms of~\eqref{ENRclassicalassympatt} and~\eqref{ENRclassicalrepulsive}. The orange (blue) shading illustrates the gradual transition into the Born (classical) regime.}
    \label{FigNERdipole}    
\end{figure}

\begin{figure} 
    \centering
\begin{center}
    \centering
     \makebox[\linewidth][c]{%
        \includegraphics[width=1\linewidth]{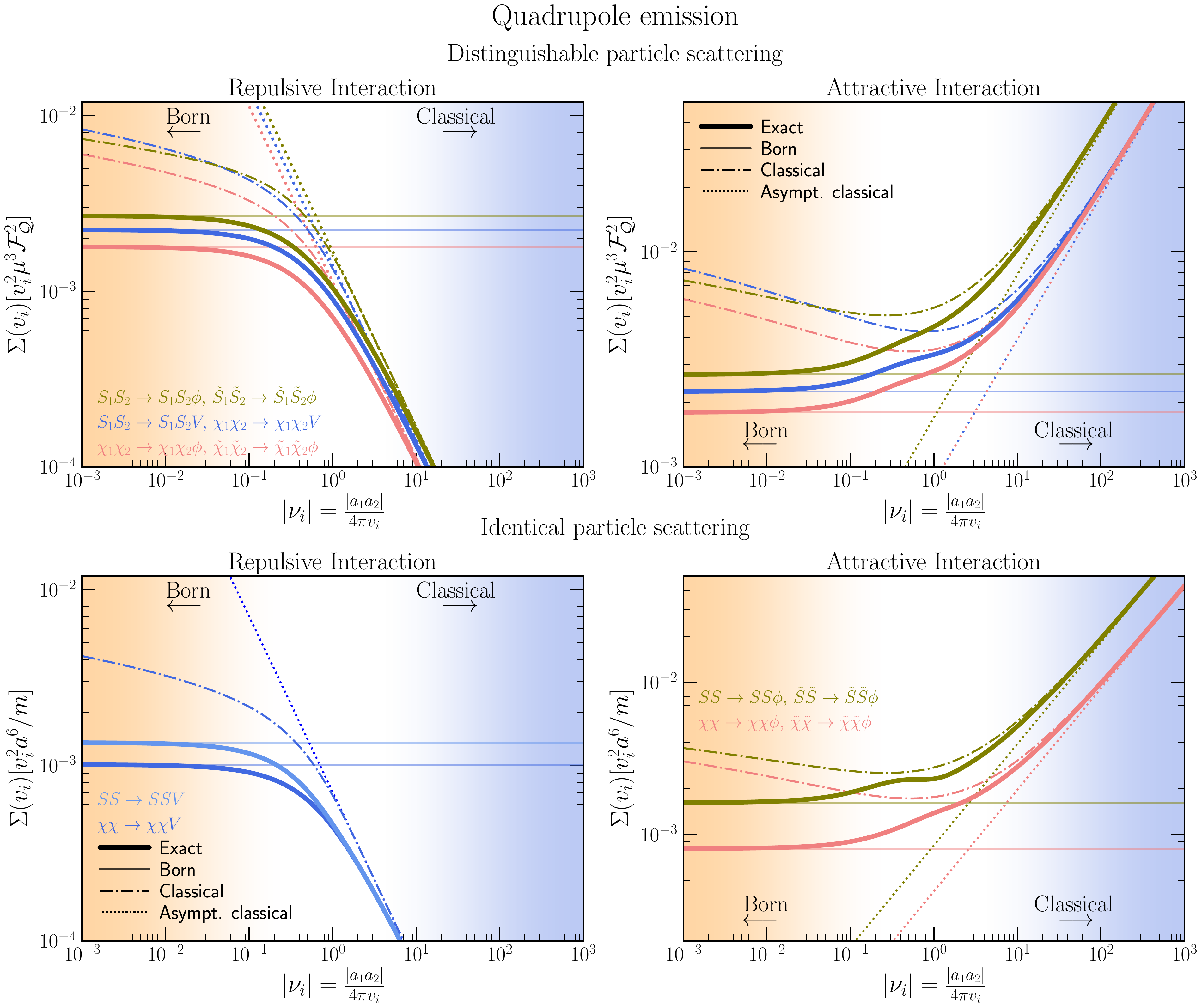}
    }
\end{center}
    \caption{Quadrupole effective energy loss rates for massless emission. \textit{Left panels}: repulsive interaction ($\zeta a_{1}a_{2}>0$); \textit{right panels}: attractive interaction ($\zeta a_{1}a_{2}<0$).
The full classical results for an attractive interaction, obtained from~\eqref{eq:resultHV} for $V$-emission and~\eqref{eq:resultH} for $\phi$-emission, are shown as dash-dotted lines. Their repulsive counterparts are obtained by multiplying the corresponding attractive energy-differential cross sections by a factor of $\exp(-2\pi\beta)$. The asymptotic classical expressions, given by the second terms of~\eqref{ENRclassicalassympatt} and~\eqref{ENRclassicalrepulsive}, are shown as dotted lines. \textit{Upper panels}: distinguishable particle scattering. The thick solid colored lines correspond to the exact QM results obtained from~\eqref{DEDcsV} for $V$-emission and~\eqref{DEDcsphi} for $\phi$-emission, while the thin solid colored lines represent the Born results given by the second term of~\eqref{ENRborndist}. \textit{Lower panels}: identical particle scattering. The coupling $a$ is given by $g$, $y$, or $A/(2m)$, depending on the model. The thick solid colored lines correspond to the exact QM results obtained from~\eqref{DEDidentical}, while the thin solid colored lines represent the Born results given by~\eqref{ENRborniden}. The orange (blue) shading illustrates the gradual transition into the Born (classical) regime.}
    \label{ENRQuadrupole}    
\end{figure}

In Fig.~\ref{FigNERdipole} for dipole emission and Fig.~\ref{ENRQuadrupole} for quadrupole emission, we compare the asymptotic expressions~\eqref{ENRclassicalassympatt} and~\eqref{ENRclassicalrepulsive} with the effective energy loss rates obtained by numerically integrating both the exact QM and classical energy-differential cross sections. The agreement between the asymptotic expressions and the exact classical and QM results is consistent across the different models, for $|\nu_{i}| \gtrsim 10^{1}$ in the repulsive case and $|\nu_{i}| \gtrsim 10^{2}$--$10^{3}$ in the attractive case.

\subsection{Intermediate regime and massive emission}
We conclude this section by discussing the behavior of the effective energy loss rates in the intermediate regime and their dependence on the mass of the emitted particle. In both cases, we rely on the numerical integration of the exact QM energy-differential cross sections from Sec.~\ref{sectionfullQMtreatment}.

\subsubsection{Intermediate regime}
In the intermediate regime, around $|\nu_{i}|\sim 1$, the full dependence on the Sommerfeld parameter and kinematics is relevant in the underlying energy-differential cross sections. The associated rates are sensitive to the sign of the interaction, and in the repulsive case, the suppression found in the quasi-classical limit is already apparent in this regime. From Fig.~\ref{ENRQuadrupole}, it can be inferred that the quadrupole rates depend also on two other distinct features: the nature of the dissipative model and whether the scattering particles are identical or distinguishable. This latter point can be understood by recalling that for identical particle scattering, the interference terms are sensitive to the phase~\eqref{phase}. Finally, aside from dipole emission, the dependence on the underlying particle content becomes non-trivial, and the rates associated with different dSIDM scenarios can no longer be related by a constant numerical prefactor.

\subsubsection{Massive emission}
The mass of the emitted particle enters in two ways: directly in the emission amplitudes, as discussed in Sec.~\ref{Universalityemissionamplitude}, and through the phase space of the emitted particle. The latter introduces a cutoff $\omega \geq m_{\phi,V}$ on the allowed energy spectrum. 

\begin{figure}[h!]
    \centering
     \setlength{\dipoletitlesize}{\dimexpr\textwidth*72/2844\relax}%
  \font\dipoletitlefont=cmr17 at \dipoletitlesize
  {\dipoletitlefont Quadrupole emission, distinguishable particle scattering}\\[4pt]
     \makebox[\linewidth][c]{%
        \includegraphics[width=0.50\linewidth]{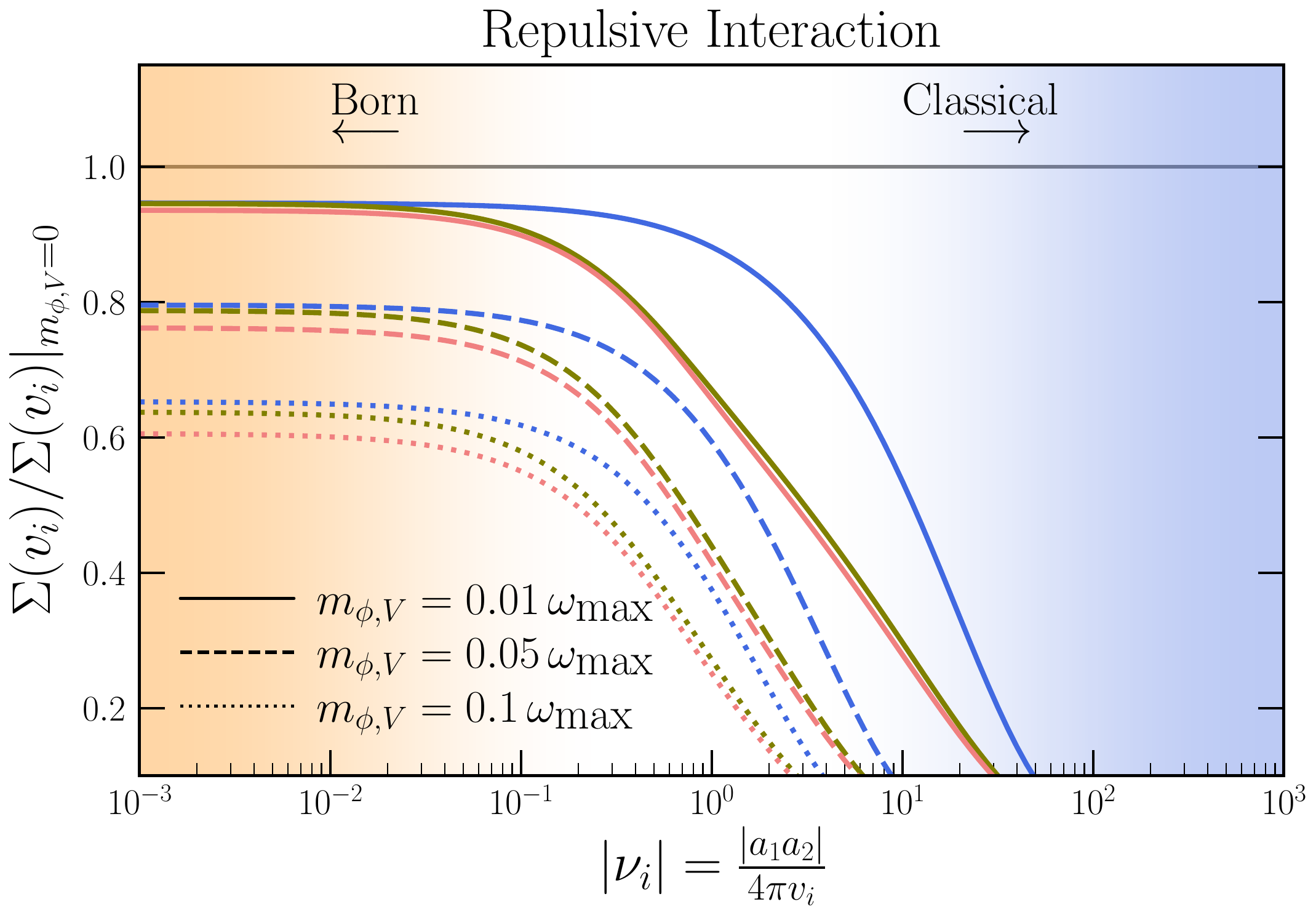}%
        \includegraphics[width=0.50\linewidth]{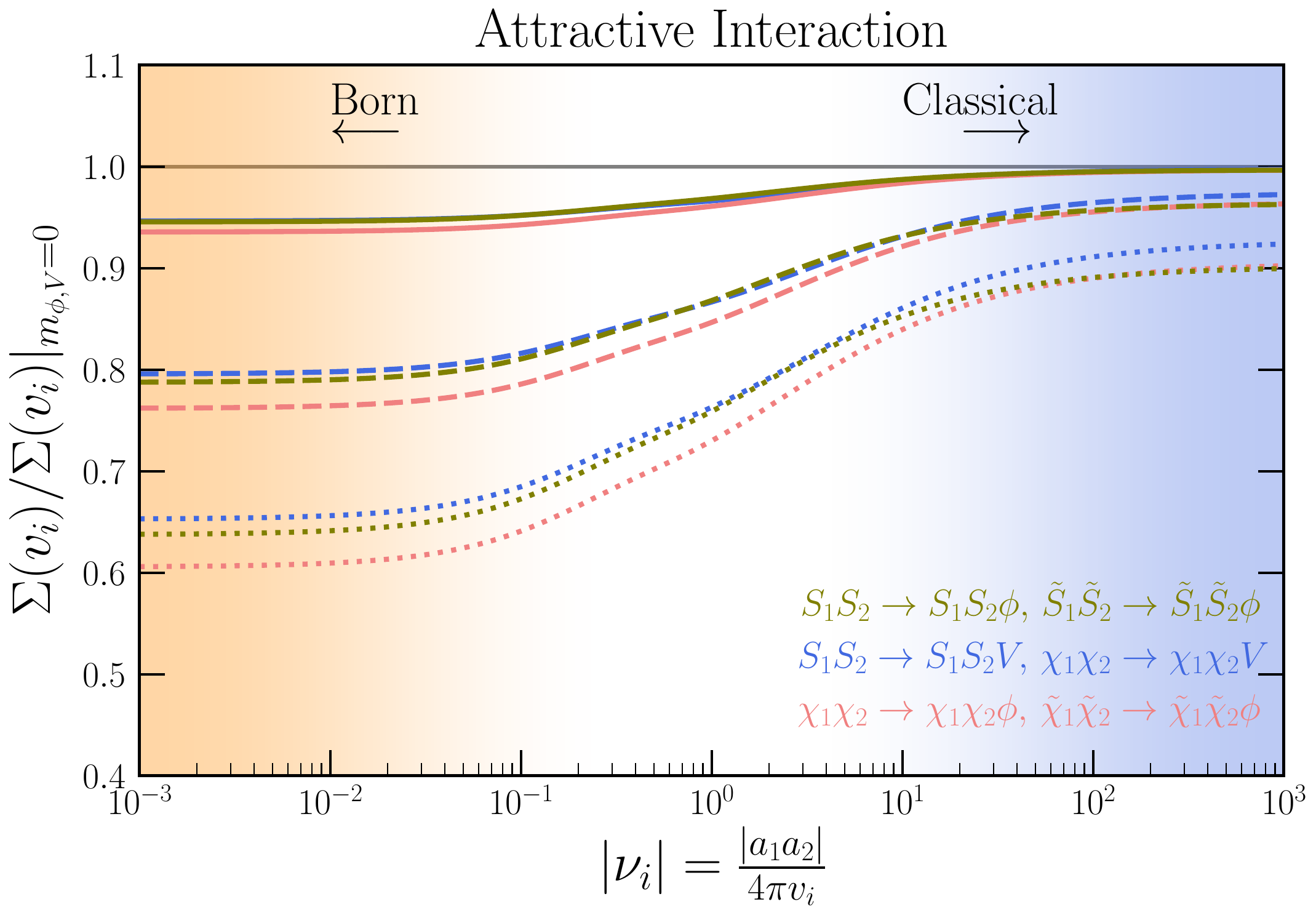}%
    }
    \caption{Ratio of the quadrupole effective energy loss rates for massive emission to that for massless emission in distinguishable particle scattering. \textit{Left panel}: repulsive interaction ($\zeta a_{1}a_{2}>0$); \textit{right panel}: attractive interaction ($\zeta a_{1}a_{2}<0$). The results are obtained from the exact QM energy-differential cross sections~\eqref{DEDcsV} for $V$-emission and~\eqref{DEDcsphi} for $\phi$-emission. The solid, dashed and dotted lines correspond to $m_{\phi,V}/\omega_{\text{max}}=0.01,\,0.05,\,0.1$, respectively. The horizontal gray line indicates the massless case. The orange (blue) shading illustrates the gradual transition into the Born (classical) regime.}
    \label{FigSoftQuadrupolemassive}    
\end{figure}

At dipole order, Fig.~\ref{FigNERdipole} shows how increasing $m_{\phi,V}$ enhances the ratio of the exact QM result to the corresponding massive Born result for attractive interactions, while driving this ratio further below unity for repulsive interactions. This behavior follows from the relative importance of soft and hard emission modes, as discussed in Sec.~\ref{quasi-classicalNRG}. To illustrate this point further, we compare the effective energy loss rates for massive and massless quadrupole emission in Fig.~\ref{FigSoftQuadrupolemassive}. The $m_{\phi,V}$-corrections exhibit some model dependence as expected from the underlying emission amplitudes. Nevertheless, the same qualitative behaviors are observed across the different dSIDM scenarios. For attractive interactions, the massive emission leads to a constant suppression of the rates in the Born and classical regimes, with the suppression more pronounced in the former. In contrast, for repulsive interactions, the suppression becomes increasingly pronounced as one approaches the quasi-classical regime.

\newpage
\section{Conclusion}
In this work, we investigate a comprehensive set of minimal dissipative scenarios, mediated by long-range forces. Specifically, we consider processes in which the  bosonic force carrier is also emitted. Two distinct DM species are included in each scenario, allowing the study of both distinguishable and identical DM scattering. For attractive and repulsive interactions, we focus on dissipative processes in free-free DM scattering. Our exact QM treatment accounts for the Coulomb potential to all orders, thereby extending our previous work~\cite{Lankester--Broche:2025rkm} beyond the Born regime.

Assuming non-relativistic DM collisions, we systematically derive the emission operators from the underlying relativistic Lagrangians and organize them by their scaling with the initial relative velocity $v_i$. We identify the leading and next-to-leading order terms in this expansion with the dipole and quadrupole emission operators, respectively. The former generally dominates in distinguishable particle scattering, while the latter is responsible for emission in identical particle scattering and in distinguishable particle scattering with equal coupling-to-mass ratios. The dipole emission operator is universal and follows from the multipole expansion of the radiated $V$- and $\phi$-fields. In contrast, differences between the dissipative scenarios arise at quadrupole order. These originate from model-dependent relativistic corrections that enter at the same $v_{i}$-order as the relevant subleading term in the multipole expansion of the radiated $\phi$-field. Yet the six dSIDM scenarios give rise to only three distinct classes of quadrupole emission operators. The $V$-emission operators are independent of the DM spin, while for $\phi$-emission, the operators are identical for Dirac and Majorana fermionic DM, and likewise for complex and real scalar DM. Finally, we find that the corrections associated with massive emission originate from the same operator for $\phi$-emission from both scalar and fermionic DM and for longitudinal $V$-emission.

Equipped with these emission operators, we obtain analytical expressions for the exact QM dipole and quadrupole emission amplitudes for all the dSIDM models considered, including massive emission. We summarize the associated energy-differential cross sections in Tab.~\ref{tab:energydifferentialcross-sectionfinal}. We emphasize that while at dipole order a closed-form expression is obtained from the QM result, the increased complexity of the angular integration at quadrupole order leads us to present the double-differential cross sections instead.

These exact QM expressions allow us to make contact with two distinct asymptotic regimes, in which we obtain closed-form expressions for the energy-differential cross sections. First, for $|\nu_{i,f}|\ll1$, we recover the Born results previously derived in~\cite{Lankester--Broche:2025rkm}. Second, for $|\nu_{i,f}|\gg1$, we obtain quasi-classical expressions. In this regime, for $\beta\gg1$, which probes the hard emission spectrum, $\phi$-emission from fermionic DM and $V$-emission share the same energy-differential cross section. This universality is lost for $\beta\ll1$, as well as in the intermediate and Born regimes, where the energy-differential cross sections reflect the model-dependent features of the quadrupole emission amplitudes. In an independent, purely classical derivation, we obtain exact analytical expressions for the energy-differential cross sections at dipole and quadrupole order and find good agreement with the quasi-classical limit of the exact QM expressions. Finally, across all scenarios considered, our exact QM results exhibit an exponential suppression of the hard-emission spectrum for repulsive interactions in the quasi-classical limit.

Building on the soft factors derived in Part~I of this work, we then discuss the soft emission regime. We follow the prescription introduced by Weinberg~\cite{Weinberg:2019mai}, and obtain soft expressions for the energy-differential cross sections for both distinguishable and identical particles. Remarkably, although originally formulated for QED, this prescription also reproduces the correct soft behavior of the exact QM results for $\phi$-emission in both the Born and quasi-classical limits. For the latter regime, we provide the exact soft classical expressions for all the models considered. We further propose a simple heuristic modification of this prescription that improves its predictions in the intermediate regime $|\nu_{i,f}|\sim1$ while leaving both asymptotic limits unchanged.

In a final section, we compute asymptotic expressions for the effective energy loss rates in the Born and quasi-classical limits. For repulsive interactions, we additionally obtain the exact classical expressions. The corresponding results are compiled in Tab.~\ref{tab:energylossratefinal}.  In the Born regime, the effective energy loss rates are 
insensitive to the sign of the interaction potential, 
but differ by numerical factors between distinguishable 
and identical particle scattering. In contrast, in the (quasi-)classical regime, the distinction between identical and distinguishable particle scattering disappears, and the rates become sensitive to the sign of the interaction potential. Attractive interactions give rise to an anomalous scaling of all quadrupole emission rates with velocity and coupling strength. As a result, the $v_i^2$ suppression of quadrupole emission relative to dipole emission found in the Born regime persists in the quasi-classical regime only for repulsive interactions. In this case, the effective energy loss rates are also suppressed relative to both their Born and attractive counterparts.

The differences in effective energy loss rates among the various dSIDM scenarios reduce to simple numerical factors in both the Born and quasi-classical limits, once the model-dependent coupling and mass factors are accounted for. At dipole order, the massless $V$-emission rate is twice that for $\phi$-emission across all kinematic regimes. At quadrupole order, the hierarchy among the different models depends on the scattering regime and, beyond the Born limit, on the sign of the interaction. Notably, for $|\nu_i|\gg1$ and attractive interactions, $\phi$-emission from fermionic DM and $V$-emission share the same quadrupole effective energy loss rate. In the intermediate regime $|\nu_i|\sim1$, these simple correspondences between the rates generally do not hold, as the dependence on the kinematic variables and the Sommerfeld parameter is non-trivial.

In Part~III of this series, we plan to release the code developed to numerically compute the exact QM energy-differential cross sections at quadrupole order and the effective energy loss rates in all the kinematic regimes. This framework will facilitate the use of our results beyond the asymptotic formulae derived here and can be adapted to a wide range of couplings and DM masses across the different dSIDM scenarios. This future work will also include a phenomenological study of the dissipative processes considered in Parts~I and~II, including a detailed comparison with other relevant dissipative channels.

\paragraph{Acknowledgments.} Funded by the European Union (ERC, NLO-DM, 101044443). This work was also supported by the Research Network Quantum Aspects of Spacetime (TURIS). We acknowledge the financial support by the Vienna Doctoral School in Physics (VDSP). All calculations and writing have been done by the authors. Anthropic's  Claude was used to optimize the scripts for making the plots and, in a final pass, to identify typos in the draft and check its integrity. It suggested an improved soft-limit prescription in the quantum-to-classical crossover regime, and showed how to solve one integral over Hankel functions, which we subsequently applied to the cases presented in the quadrupole classical limit of App.~\ref{Appendixclassical}.

\begin{table}[h]
  \centering\small
  \setlength{\tabcolsep}{1.5pt}
  \begin{tabular}{l|c|c|c|c}
    \toprule
   $ \omega d\sigma/d\omega $
    & \multicolumn{2}{c|}{\textbf{Gauge emission $V$}}
    & \multicolumn{2}{c}{\textbf{Scalar emission $\phi$}} \\
    \midrule
    dSIDM
      & $\chi_{1}\chi_{2}\!\to\!\chi_{1}\chi_{2}V$
      & $S_{1}S_{2}\!\to\!S_{1}S_{2}V$
      & \makecell{$\chi_{1}\chi_{2}\!\to\!\chi_{1}\chi_{2}\phi,$\\
                 $\tilde{\chi}_{1}\tilde{\chi}_{2}\!\to\!\tilde{\chi}_{1}\tilde{\chi}_{2}\phi$}
      & \makecell{$S_{1}S_{2}\!\to\!S_{1}S_{2}\phi$,\\
                 $\tilde{S}_{1}\tilde{S}_{2}\!\to\!\tilde{S}_{1}\tilde{S}_{2}\phi$}
       \\[2pt]
    \midrule
    \midrule
    \multicolumn{1}{l}{\textbf{Dipole radiation}}
    & \multicolumn{2}{|c|}{$f_{\phi,V}=2$}
    & \multicolumn{2}{c}{$f_{\phi,V}=1$} \\
    \midrule
    \multicolumn{5}{l}{Exact:}\\[3pt]
    QM
        & \multicolumn{4}{c}{\eqref{dipolegeneralexpression}} \\
    Classical $\nu_{i}>0$
        & \multicolumn{4}{c}{\eqref{classicaldipolecsfinal}} \\ 
    \noalign{\vskip-4pt}\multicolumn{5}{@{}c@{}}{\dotfill}\\[0pt]
    \multicolumn{5}{l}{Asymptotic regimes:}\\[3pt]
    Born~\cite{Lankester--Broche:2025rkm}
        & \multicolumn{4}{c}{eq.~(3.28)} \\[2pt]
    Quasi-classical $(\nu_{i}>0,\beta \gg 1)$
        & \multicolumn{4}{c}{\eqref{dipolequasiclassicalcs}} \\
    Classical $( \beta \ll 1)$
        & \multicolumn{4}{c}{\eqref{softdipoleclassical}} \\
    Soft emission
        & \multicolumn{4}{c}{\eqref{dipolesoftcs}} \\

    \midrule \midrule
    \multicolumn{5}{l}{\textbf{Quadrupole radiation}}\\[2pt]
    \midrule

    \multicolumn{5}{l}{\textit{Distinguishable particle scattering}}\\[3pt]

    \multicolumn{5}{l}{Exact:}\\[3pt]
    QM $\left[\omega d\sigma/(d\cos{\theta} d\omega)\right]$
        & \multicolumn{2}{c|}{\eqref{DEDcsV}}
        & \multicolumn{2}{c}{\eqref{DEDcsphi}} \\
    Classical $\nu_{i}>0$
        & \multicolumn{2}{c|}{\eqref{eq:resultHV}}
        & \multicolumn{2}{c}{\eqref{eq:resultH}} \\ 
    \noalign{\vskip-4pt}\multicolumn{5}{@{}c@{}}{\dotfill}\\[0pt]
    \multicolumn{5}{l}{Asymptotic regimes:}\\[3pt]
   Born~\cite{Lankester--Broche:2025rkm}
    & \multicolumn{4}{c}{eq.~(3.35)} \\[2pt]
   Quasi-classical $(\nu_{i}>0,\beta \gg 1)$
    & \multicolumn{4}{c}{\eqref{quasiclassical1}} \\
    Classical $( \beta \ll 1)$
    & \multicolumn{2}{c|}{\eqref{softquadclassicalV}}
    & \eqref{softquadclassicalFphi}
    & \eqref{softquadclassicalSphi} \\[2pt]
    Soft emission
    & \multicolumn{4}{c}{\eqref{softquadmatched}, $\Theta=0$} \\[2pt]
    \midrule
    \multicolumn{5}{l}{\textit{Identical particle scattering}}\\[3pt]

    \multicolumn{5}{l}{Exact:}\\
    QM $[\omega d\sigma/(d\cos{\theta} d\omega)]$
        & \multicolumn{2}{c|}{\eqref{identicalDEDcsV}}
        & \multicolumn{2}{c}{\eqref{identicalDEDcsphi}} \\
    \noalign{\vskip-4pt}\multicolumn{5}{@{}c@{}}{\dotfill}\\[0pt]
    \multicolumn{5}{l}{Asymptotic regimes:}\\ [5pt]
    Born~\cite{Lankester--Broche:2025rkm}
        &  eq.~(3.43)
        &  eq.~(3.46)
        &  eq.~(3.47)
        & eq.~(3.48)\\
    Soft emission
        & \multicolumn{4}{c}{\eqref{softquadmatched}, $\Theta=1$} \\

    \midrule
    \bottomrule
  \end{tabular}

  \caption{
  Summary of the energy-differential cross sections derived in this work,
  valid from the Born (perturbative) to the classical regime. The exact QM results for quadrupole emission are obtained by numerically integrating over the scattering angle the expressions reported in the table. For the full classical results, including the asymptotic $\beta \gg1$ limit, only the attractive case is shown. The corresponding repulsive results are obtained by multiplying the attractive expressions by a factor $\exp(-2\pi\beta)$. The equation numbers for the Born results refer to~\cite{Lankester--Broche:2025rkm}.
  }
  \label{tab:energydifferentialcross-sectionfinal}
\end{table}

\begin{table}[h]
  \centering\small
  \setlength{\tabcolsep}{1.5pt}
  \begin{tabular}{l|c|c|c|c}
    \toprule
   $\Sigma(v_{i}) \quad (m_{\phi,V}=0)$ & \multicolumn{2}{c|}{\textbf{Gauge emission $V$  }}
    & \multicolumn{2}{c}{\textbf{Scalar emission $\phi$ }} \\ 
    \midrule
    dSIDM
      & $\chi_{1}\chi_{2}\!\to\!\chi_{1}\chi_{2}V$
      & $S_{1}S_{2}\!\to\!S_{1}S_{2}V$
      & \makecell{$\chi_{1}\chi_{2}\!\to\!\chi_{1}\chi_{2}\phi,$\\
                 $\tilde{\chi}_{1}\tilde{\chi}_{2}\!\to\!\tilde{\chi}_{1}\tilde{\chi}_{2}\phi$}
      & \makecell{$S_{1}S_{2}\!\to\!S_{1}S_{2}\phi$,\\ $\tilde{S}_{1}\tilde{S}_{2}\!\to\!\tilde{S}_{1}\tilde{S}_{2}\phi$}
       \\[2pt]
    \midrule
    \midrule
    \multicolumn{1}{l}{\textbf{Dipole radiation}}
& \multicolumn{2}{|c|}{$f_{\phi,V}=2$}
& \multicolumn{2}{c}{$f_{\phi,V}=1$} \\
    \midrule
\multicolumn{5}{l}{ Asymptotic regime:} \\[3pt]
Born
    & \multicolumn{4}{c}{LO \eqref{ENRborndist}} \\[3pt]
Quasi-classical $\nu_{i} >0$
    & \multicolumn{4}{c}{ LO \eqref{ENRclassicalassympatt}  } \\
Classical $\nu_{i} <0$
    & \multicolumn{4}{c}{LO \eqref{ENRclassicalrepulsive} } \\
    \midrule \midrule
    \multicolumn{5}{l}{\textbf{Quadrupole radiation}}\\[2pt]
    \midrule
    \multicolumn{5}{l}{\textit{Distinguishable particle scattering  }}\\[2pt]
\multicolumn{5}{l}{Asymptotic regime:} \\[3pt]
Born  
    & \multicolumn{2}{c|}{NLO  \eqref{ENRborndist}, $c_{\Sigma}=5/6$} 
    & NLO  \eqref{ENRborndist}, $c_{\Sigma}=4/3$ 
    & NLO  \eqref{ENRborndist}, $c_{\Sigma}=2$ \\[3pt]
Quasi-classical $\nu_{i}>0$ 
    & \multicolumn{2}{c|}{NLO~\eqref{ENRclassicalassympatt}, $\delta_{S\phi}=0$}
    & NLO~\eqref{ENRclassicalassympatt}, $\delta_{S\phi}=0$
    & NLO~\eqref{ENRclassicalassympatt},  $\delta_{S\phi}=1$ \\
Classical $\nu_{i} <0$ 
    & \multicolumn{2}{c|}{~\eqref{ENRclassrepuchiV}}
    & \eqref{ENRclassrepuchiS}
    & \eqref{ENRclassrepuphiS} \\
    [2pt]
    \midrule
    \multicolumn{5}{l}{\textit{Identical particle scattering}}\\
    \multicolumn{5}{l}{Asymptotic regime:} \\[3pt]
    Born
      & \eqref{ENRbornVchi} & \eqref{ENRbornVS}
      & \eqref{ENRbornphichi} & \eqref{ENRbornphiS} \\
      \midrule \midrule
    \bottomrule
  \end{tabular}
  \caption{Summary of the effective energy loss rates for massless emission derived in this work, valid in the Born (perturbative) and quasi-classical regimes. The exact QM and classical results are obtained by integrating numerically the expressions reported in Tab.~\ref{tab:energydifferentialcross-sectionfinal}.
  “LO” denotes the first non-vanishing term in the velocity $v_{i}$-expansion of the effective energy loss rate, while “NLO” denotes the next-to-leading contribution. }
  \label{tab:energylossratefinal}
\end{table}

\clearpage
\appendix

\section{Mathematical relations} \label{AppendixA}
This appendix gathers various relations that have been extensively used in the derivation of the exact QM results in Secs.~\ref{matrixelementssection} and~\ref{sectionfullQMtreatment}.

\subsection{Operator identities}
In the following, we present the relations between the position and momentum operators that allow us to express the different matrix elements introduced in Sec.~\ref{matrixelementssection} in terms of common operators.
To derive these relations, we use $E_i-E_{\bar{f}}\simeq\omega$, neglecting the recoil energy, which scales as $v_i^4$ in our power counting.

First, using the commutator of the Hamiltonian with the position operator, we obtain~\cite{Weinberg_2015} 
\begin{equation}
\bra{ f} \Vec{p}\ket{i}
\simeq - i \omega \mu \bra{ f} \Vec{r}\ket{i},
\label{relationoperators1}
\end{equation}
which can be used to rewrite all the dipole emission amplitudes with the same emission operators. Next, for the quadrupole tensor~\eqref{Qab}, using in addition the canonical relations and the orthogonality of the initial and final states, we obtain
\begin{equation}
 \bra{f}r^{a}p^{b}\ket{i} + \bra{f}r^{b}p^{a}\ket{i} \simeq -i\mu \omega \bra{f}r^{a}r^{b} \ket{i}. 
\end{equation}
We point out that the anti-symmetric part of the quadrupole tensor~\eqref{Qab} is proportional to the matrix element of the orbital angular momentum operator $\vec{L}$~\cite{Weinberg_2015},
\begin{equation}
\bra{f}r^{a}p^{b}- r^{b}p^{a}\ket{i}=\epsilon^{abc}\bra{f}L^{c}\ket{i}.
\end{equation}
This part vanishes as a result of the orbital angular momentum being conserved for a central potential, $[H_{0},L^{c}]=0$, yielding $Q^{ab}=Q^{ba}$. Combining the two results gives
\begin{equation}
  Q^{ab}\simeq \frac{\mu \omega}{2} \bra{f}r^{a}r^{b} \ket{i}, 
\end{equation}
which allows us to express the next-to-leading-order terms of the emission amplitudes~\eqref{Mscalar},~\eqref{Mscalar2} and~\eqref{MVL} in terms of the quadrupole tensor~\eqref{Qab}.

\subsection{Hypergeometric functions} \label{hypergeomtricfunctionproperties}
The derivation of the quadrupole tensor~\eqref{QabNordsieck} in terms of $F(z)$ and $F'(z)$ relies on the following identities of the hypergeometric function~\cite{NIST:DLMF},
\begin{subequations}
\begin{align}
    {}_2F_1(a,b;1;z) &= (1-z)^{-b}{}_2F_1\left(b,1-a;1;\frac{z}{z-1}\right), \\
    {}_2F_1(a+1,b;1;z)&={}_2F_1(a,b;1;z)+\frac{z}{a}\,\frac{d}{dz}{}_2F_1(a,b;1;z), \\
    {}_2F_1(a+1,b;2;z)&=\frac{1}{(1-b)}\left[ {}_2F_1(a,b;1;z) -\frac{(1-z)}{a}\frac{d}{dz}{}_2F_1(a,b;1;z)\right], \\
{}_2F_1(a+2,b;3;z) &= \frac{2}{a(a+1)(b-2)(b-1)z}\biggl[a\,{}_2F_1(a,b;1;z)\left(z(a-b+1)+b\right) \notag\\ &\qquad +(z-1)\frac{d}{dz}{}_2F_1(a,b;1;z)\left(z(a-b+1)+1\right) \biggr].
\end{align}
\end{subequations}

\section{Identical particle scattering} \label{Identicalparticleappendix}
In this appendix, we first present the interference terms entering the quadrupole emission amplitude for identical particle scattering. We then give the double energy-differential cross sections for massive emission for each of the models considered in this work.

\subsection{Matrix elements}

The interference terms between $Q_{1}^{ab}$ and $Q^{ab}_{2}$ can be decomposed similarly to the distinguishable particle case as
\begin{equation} \label{ReQ1Q2}
\begin{aligned}
\text{Re}[Q_{1}^{\alpha\beta}(Q_{2}^{\gamma\delta})^*]
=G_0\Big\{&Y^{+}_{\oldhat{\alpha}\oldhat{\beta}}\operatorname{Re}\!\left[R F(z)F^{*}(\tilde z)\right]+Y^{-}_{\oldhat{\alpha}\oldhat{\beta}}\operatorname{Im}\!\left[R F(z)F^{*}(\tilde z)\right] +B^{+}_{\oldhat{\alpha}\oldhat{\beta}}\operatorname{Re}\!\left[R F'(z)F'^{*}(\tilde z)\right] \\&
+B^{-}_{\oldhat{\alpha}\oldhat{\beta}}\operatorname{Im}\!\left[R F'(z)F'^{*}(\tilde z)\right] +C^{+}_{\oldhat{\alpha}\oldhat{\beta}}\operatorname{Re}\!\left[R F(z)F'^{*}(\tilde z)\right]+C^{-}_{\oldhat{\alpha}\oldhat{\beta}}\operatorname{Im}\!\left[R F(z)F'^{*}(\tilde z)\right] \\& 
+D^{+}_{\oldhat{\alpha}\oldhat{\beta}}\operatorname{Re}\!\left[R F'(z)F^{*}(\tilde z)\right]+D^{-}_{\oldhat{\alpha}\oldhat{\beta}}\operatorname{Im}\!\left[R F'(z)F^{*}(\tilde z)\right]\Big\},
\end{aligned}
\end{equation}
where $R$ corresponds to a phase defined in~\eqref{phase}. In the case where $\alpha\beta=aa$ and $\gamma \delta=b b$ the coefficient of~\eqref{ReQ1Q2} reads
\begin{equation}
\begin{aligned}
Y_{\oldhat{a}\oldhat{a}}^{+} &= \frac{(\xi+1)^2}{4(\tilde{z}-1)(z-1)},
\end{aligned}
\end{equation}
while $Y_{\oldhat{a}\oldhat{a}}^{-}=B^{\pm}_{\oldhat{a}\oldhat{a}}=C^{\pm}_{\oldhat{a}\oldhat{a}}=D^{\pm}_{\oldhat{a}\oldhat{a}}=0$. In the case $\alpha \beta= \gamma \delta=a b$, we obtain the coefficients,\begin{subequations}\label{coefficientabpp}
\begin{align}
Y_{\oldhat{a}\oldhat{b}}^{+} &= \frac{1}{4(\tilde z-1)^2 (\xi-1)^6 (z-1)^2} \Big\{-4\cos^2\theta \Big[ 8\xi^2\left((\nu_i-1)\xi-\nu_i\right) \left(\nu_i(\xi-1)+\xi\right) \cos^2\theta \notag\\
&\quad +2\nu_i^2(\xi-1)^2(\xi^4-10\xi^2+1) +(9\xi^4-2\xi^2+9)\xi^2 \Big] +\xi^2(11 \xi^6 -8\xi^4 + 26 \xi^2 -8) \notag\\
&\quad +8\nu_i^2(\xi-1)^2(\xi^4-6\xi^2+1) +11 \Big\}, \displaybreak[0]\\[5pt]
Y_{\oldhat{a}\oldhat{b}}^{-}&=\frac{4\nu_i (\xi+1)^3 \cos\theta}{(\tilde z-1)^2 (\xi-1)^2 (z-1)^2}, \displaybreak[0]\\[5pt]
B_{\oldhat{a}\oldhat{b}}^{+}&= -\frac{2 \xi^3 \left(\cos^2\theta - 1\right)}{\nu_i^2\, (\tilde z - 1)(\xi-1)^6(z-1)} \Big\{4\left[(\nu_i-1)\xi-\nu_i\right] \left[\nu_i(\xi-1)+\xi\right] \cos^2\theta \notag\\
&\quad +(\xi^2+1)^2 -4\nu_i^2(\xi-1)^2 \Big\}, \displaybreak[0]\\[5pt]
B_{\oldhat{a}\oldhat{b}}^{-} &= \frac{4 \xi^3 (\xi+1) \cos\theta\, \left(\cos^2\theta - 1\right)}{\nu_i\, (\tilde z - 1)(\xi-1)^4(z-1)}, \displaybreak[0]\\[5pt]
C_{\oldhat{a}\oldhat{b}}^{+} &= \frac{\xi (\cos\theta+1)}{(\tilde z-1)(\xi-1)^4(z-1)^2}\Big\{4\cos\theta \Big[ \xi\cos\theta\left(-2\xi\cos\theta+\xi^2+\xi+1\right) \notag\\
&\quad +\xi^2(\xi-2)(\xi+1)-\xi +1 \Big] +\xi^2\left(6-\xi^2\right)-1 \Big\}, \displaybreak[0]\\[5pt]
C_{\oldhat{a}\oldhat{b}}^{-} &= -\frac{2\xi(\xi+1) (\cos\theta+1)}{\nu_i(\tilde z-1)(\xi-1)^6(z-1)^2} \Big\{\cos^2\theta \Big[ -2\xi\left((\nu_i-1)\xi-\nu_i\right) \left(\nu_i(\xi-1)+\xi\right)\cos\theta \notag\\
&\quad +\left(4\xi-3\xi^2-3\right)\xi^2 -\nu_i^2(\xi-1)^2\left(\xi^2-4\xi+1\right) \Big] +\nu_i^2(\xi-1)^2\left[(\xi-4)\xi+1\right] \notag\\
&\quad +2\xi\cos\theta\left[ \xi(-\xi^2+\xi-1)+\nu_i^2(\xi-1)^2 \right] +(\xi^2+1)\left[(\xi-1)\xi+1\right]^2  \Big\}, \displaybreak[0]\\[5pt]
D_{\oldhat{a}\oldhat{b}}^{+} &= \frac{\xi (\cos\theta-1)}{(\tilde z-1)^2(\xi-1)^4(z-1)}\Big\{4\cos\theta \Big[ -\xi\cos\theta\left(2\xi\cos\theta+\xi^2+\xi+1\right) \notag\\
&\quad +\xi^2(\xi-2)(\xi+1)-\xi +1 \Big] + \xi^2\left(\xi^2-6\right)+1 \Big\}, \displaybreak[0]\\[5pt]
D_{\oldhat{a}\oldhat{b}}^{-} &= \frac{2\xi(\xi+1)}{\nu_i(\tilde z-1)^2(\xi-1)^6(z-1)}\Big\{\cos^3\theta \Big[ -2\xi\left((\nu_i-1)\xi-\nu_i\right) \left(\nu_i(\xi-1)+\xi\right)\cos\theta \notag\\
&\quad +3\xi^2(\xi-1)^2 +\nu_i^2(\xi-1)^4 \Big]  +\cos^2\theta \left[ \left((6-5\xi)\xi-5\right)\xi^2-\nu_i^2(\xi-1)^2\left((\xi-6)\xi+1\right) \right] \notag\\
&\quad -\cos\theta \left[(\xi^4+\xi^2+1)(\xi-1)^2 + \nu_i^2(\xi-1)^4 \right] +(\xi^2+1)\left[(\xi-1)\xi+1\right]^2 \notag\\
&\quad +\nu_i^2(\xi-1)^2\left[(\xi-4)\xi+1\right] \Big\}.
\end{align}
\end{subequations}

The interference terms involving the relativistic corrections $\mathcal{K}_{1}$ and $\mathcal{K}_{2}$, both with each other and with the quadrupole tensors, are given by
\begin{equation}
\begin{aligned}
    \text{Re}[\mathcal{K}_{2}\mathcal{K}_{1}^*]&= 4\mu^2 \omega^2 G_{0} Y_{\oldhat{a}\oldhat{a}}^{+} \operatorname{Re}\!\left[RF(z)F^{*}(\tilde{z}) \right] \\
\operatorname{Re}\!\left[Q_{1}^{aa}\mathcal{K}_{2}^{*} + Q_{2}^{aa}\mathcal{K}_{1}^{*}\right]&=-4\mu \omega G_{0} Y_{\oldhat{a}\oldhat{a}}^{+} \text{Re}\left[RF(z)F^{*}(\tilde{z}) \right]
\end{aligned}
\end{equation}

We note that using the relations above, we can rewrite the squared and angular-averaged amplitudes for $\phi$-emission~\eqref{matrixquadrupoleppphi} as a combination of the quadrupole tensors $Q_{n}^{ab}$ and $Q_{n}^{aa}$ only. For $\chi \chi \to \chi \chi \phi$ and $\tilde{\chi} \tilde{\chi} \to \tilde{\chi} \tilde{\chi} \phi$ we obtain   
\begin{equation}
\label{massiveppphichi}
\begin{aligned}
\left\langle |\mathcal{M}_{\mathcal{Q}}|^2 \right\rangle_{\hat q}=\frac{y^2\omega}{30m^2}\Bigg\{&\sum_{n=1}^{2}
\left[2(1-\kappa^2)^2 |Q_n^{ab}|^2+\left(6+8\kappa^2+\kappa^4\right)|Q_n^{aa}|^2\right]
\\&-\operatorname{Re}\!\left[2(1-\kappa^2)^2 Q_1^{ab}(Q_2^{ab})^*+\left(6+8\kappa^2+\kappa^4\right)Q_1^{aa}(Q_2^{bb})^*\right]\Bigg\},
\end{aligned}
\end{equation}
while for  $S S \to SS \phi$ and $\tilde{S} \tilde{S} \to \tilde{S} \tilde{S} \phi$
\begin{equation}
\label{massiveppphiS}
\begin{aligned}
\left\langle |\mathcal{M}_{\mathcal{Q}}|^2 \right\rangle_{\hat q}=\frac{A^2\omega}{120m^4}\Bigg\{&\sum_{n=1}^{2}\left[2(1-\kappa^2)^2 |Q_n^{ab}|^2+\left(26-12\kappa^2+\kappa^4\right)|Q_n^{aa}|^2\right]\\&+2\operatorname{Re}\!\left[2(1-\kappa^2)^2 Q_1^{ab}(Q_2^{ab})^*+\left(26-12\kappa^2+\kappa^4\right)Q_1^{aa}(Q_2^{bb})^*\right]\Bigg\}.
\end{aligned}
\end{equation}

\subsection{Double energy-differential cross sections}
We present the double energy-differential cross sections for identical particle scattering, which include the massive emission case. For $\kappa=0$, the corresponding expressions reduce to the ones presented in Sec.~\ref{subsectioncsquadindentical} with an integration range in $\cos\theta \in [0,1]$.
\paragraph{$V$-emission}
For $V$-emission we obtain,
\begin{equation} \label{identicalDEDcsV}
\begin{aligned}
     \frac{ \omega  d \sigma  }{ d\cos{\theta} d \omega} = & \frac{g^6 S_{i}S_{f} \,\xi \left(1-\kappa^2\right)^{3/2}}{120 m^2 \pi^3 (1-\xi)^2}
     \left. \Biggl\{ \left(Y_{(1)} + \kappa^2Y_{(2)}\right)|F(z)|^2   + \left(\tilde{Y}_{(1)} + \kappa^2\tilde{Y}_{(2)}\right)|F(\tilde{z})|^2  \right. \\& \left. +  \left(C_{(1)} + \kappa^2C_{(2)}\right) \frac{d}{dz}|F(z)|^2 +  \left(B_{(1)} + \kappa^2B_{(2)}\right)|F'(z)|^2  \right.   \\& \left.  +  \left(\tilde{C}_{(1)} + \kappa^2\tilde{C}_{(2)}\right) \frac{d}{d\tilde{z}}|F(\tilde{z})|^2 +  \left(\tilde{B}_{(1)} + \kappa^2\tilde{B}_{(2)}\right)|F'(\tilde{z})|^2 
     \right. \\& \left.+ 2 \left(D_{(1)} + \kappa^2D_{(2)}\right)  \text{Im}\left[F^{*}(z)F'(z)\right] + 2 \left(\tilde{D}_{(1)} + \kappa^2\tilde{D}_{(2)}\right)  \text{Im}\left[F^{*}(\tilde{z})F'(\tilde{z})\right] \right. \\& \left.+2\frac{(-1)^{2s}}{2s+1} I(z,\tilde{z}) \right\},
\end{aligned}
\end{equation}
with the following interference terms,
\begin{equation}
\begin{aligned}
I(z,\tilde{z}) &=   \left. \biggl\{ \left( Y_{(1)}^{+} + \kappa^2 Y_{(2)}^{+}\right)
\operatorname{Re}\!\left[R F(z)F^{*}(\tilde z)\right] +
\left( Y_{(1)}^{-} + \kappa^2 Y_{(2)}^{-}\right)
\operatorname{Im}\!\left[R F(z)F^{*}(\tilde z)\right] \right. \\& \left.  +
\left( B_{(1)}^{+} + \kappa^2 B_{(2)}^{+}\right)
\operatorname{Re}\!\left[R F'(z)F'^{*}(\tilde z)\right]   +
\left( B_{(1)}^{-} + \kappa^2 B_{(2)}^{-}\right)
\operatorname{Im}\!\left[R F'(z)F'^{*}(\tilde z)\right] \right. \\& \left. + 
\left( C_{(1)}^{+} + \kappa^2 C_{(2)}^{+}\right)
\operatorname{Re}\!\left[R F(z)F'^{*}(\tilde z)\right]
+
\left( C_{(1)}^{-} + \kappa^2 C_{(2)}^{-}\right)
\operatorname{Im}\!\left[R F(z)F'^{*}(\tilde z)\right] \right.  \\& \left. \left. +
\left( D_{(1)}^{+} + \kappa^2 D_{(2)}^{+}\right)
\operatorname{Re}\!\left[R F'(z)F^{*}(\tilde z)\right]
+
\left( D_{(1)}^{-} + \kappa^2 D_{(2)}^{-}\right)
\operatorname{Im}\!\left[R F'(z)F^{*}(\tilde z)\right]
   \right.  \right. \biggr\}.
\end{aligned}
\end{equation}
The coefficients are given by
\begin{equation}
X_{(1)}=3X_{\oldhat a\oldhat b}-X_{\oldhat a\oldhat a},
\qquad
X_{(2)}=2X_{\oldhat a\oldhat b}+X_{\oldhat a\oldhat a},
\qquad
X=Y,B,C,D, \qquad (V\text{-emission}),
\end{equation}
with the same combinations of $X^{\pm}_{\oldhat a\oldhat b}$ and $X^{\pm}_{\oldhat a\oldhat a}$ for $X_{(1)}^{\pm},\,X_{(2)}^\pm$, and the tilded terms being obtained from their untilded counterparts by the replacement $z\rightarrow\tilde z$.

\paragraph{$\phi$-emission}
For $\phi$-emission we obtain,
\begin{equation} \label{identicalDEDcsphi}
\begin{aligned}
     \frac{ \omega  d \sigma  }{ d\cos{\theta} d \omega} = & 
\frac{a^6 S_{i}S_{f} \,\xi \sqrt{1-\kappa^2}}{120 \pi^3 m^2 (1-\xi)^2}
     \left. \Biggl\{ \left[Y_{(2)} + \kappa^2( -2Y_{(1)} + \kappa^2Y_{(0)})\right]|F(z)|^2  \right. \\& \left. + \left[\tilde{Y}_{(2)} + \kappa^2( -2\tilde{Y}_{(1)} + \kappa^2\tilde{Y}_{(0)})\right]|F(\tilde{z})|^2  \right. \\& \left. +  \left(1- \kappa^2\right)^2\left[ C_{(0)} \frac{d}{dz}|F(z)|^2 +  B_{(0)}|F'(z)|^2 + 2 D_{(0)}  \text{Im}\left[F^{*}(z)F'(z)\right]  \right. \right]  \\& \left. + \left(1- \kappa^2\right)^2\left[\tilde{C}_{(0)} \frac{d}{d\tilde{z}}|F(\tilde{z})|^2 +\tilde{B}_{(0)}|F'(\tilde{z})|^2 + 2 \tilde{D}_{(0)}  \text{Im}\left[F^{*}(\tilde{z})F'(\tilde{z})\right] \right]
     \right. \\& \left.  +2\frac{(-1)^{2s}}{2s+1} I(z,\tilde{z}) \right\},
\end{aligned}
\end{equation}
with the following interference terms,
\begin{equation}
\begin{aligned}
I(z,\tilde{z}) &= \left. \left[ Y_{(2)}^{+} - \kappa^2\left( 2 Y_{(1)}^{+} - \kappa^2 Y_{(0)}^{+} \right)\right] \operatorname{Re}\!\left[R F(z)F^{*}(\tilde z)\right] \right.\\
& \left. +\left[ Y_{(2)}^{-} - \kappa^2\left( 2 Y_{(1)}^{-} - \kappa^2 Y_{(0)}^{-} \right)\right] \operatorname{Im}\!\left[R F(z)F^{*}(\tilde z)\right] \right.\\
& \left. + \left( 1 -\kappa^2 \right)^2 \Bigl[ B_{(0)}^{+} \operatorname{Re}\!\left[R F'(z)F'^{*}(\tilde z)\right] + B_{(0)}^{-} \operatorname{Im}\!\left[R F'(z)F'^{*}(\tilde z)\right] \right.\\
& \left. + C_{(0)}^{+} \operatorname{Re}\!\left[R F(z)F'^{*}(\tilde z)\right] + C_{(0)}^{-} \operatorname{Im}\!\left[R F(z)F'^{*}(\tilde z)\right] \right.\\
& \left. + D_{(0)}^{+} \operatorname{Re}\!\left[R F'(z)F^{*}(\tilde z)\right] + D_{(0)}^{-} \operatorname{Im}\!\left[R F'(z)F^{*}(\tilde z)\right] \right. \Bigr] .
\end{aligned}
\end{equation}
The coefficients common to fermionic and scalar DM
candidates are 
\begin{equation}
X_{(0)}=2X_{\oldhat a\oldhat b} + X_{\oldhat a \oldhat a}, \qquad
X_{(0)}^\pm=2X_{\oldhat a\oldhat b}^\pm + X^\pm_{\oldhat a \oldhat a},\qquad X=Y,B,C,D,
\end{equation}
while the coupling $a$ and coefficients $Y_{(1)},Y_{(2)}$ depend on the DM candidate,
\begin{equation}
\left \{a,Y_{(1)},Y_{(2)} \right \}=
\begin{cases}
\left \{y,\,2Y_{\oldhat a\oldhat b}-4Y_{\oldhat a\oldhat a},\,2Y_{\oldhat a\oldhat b}+6Y_{\oldhat a\oldhat a} \right \} &\text{for } \ \substack{\displaystyle{
\chi \chi \to \chi \chi \phi},\\[5pt]
\displaystyle{\tilde \chi \tilde \chi \to \tilde \chi \tilde \chi \phi},
}\\[5mm]
\left \{A/2m,\,2Y_{\oldhat a\oldhat b}+6Y_{\oldhat a\oldhat a},\, 2Y_{\oldhat a\oldhat b}+26Y_{\oldhat a\oldhat a} \right\}
&\text{for } \ \substack{\displaystyle{
S S \to S S \phi},\\[5pt]
\displaystyle{\tilde S \tilde S \to \tilde S \tilde S \phi},
}
\end{cases}
\end{equation}
with the same combinations of $Y^{\pm}_{\oldhat a\oldhat b}$ and $Y^{\pm}_{\oldhat a\oldhat a}$ for $Y_{(1)}^{\pm},\,Y_{(2)}^\pm$.
Again, all tilded coefficients are obtained from their untilded counterparts by the replacement $z\rightarrow\tilde z$.

\section{NR emission operators} \label{NRoperatorappendix}
In this section, we derive the NR Hamiltonians using Foldy-Wouthuysen-Tani transformations (FWT)~\cite{Foldy:1949wa,Tani:1951trl}, upon which we apply an expansion in $v_{i}$ in order to obtain the interaction potential introduced in~\eqref{Vintg}--\eqref{Vintg2}. %

\paragraph{Foldy-Wouthuysen-Tani transformations}
The FWT transformations allow for a systematic expansion of relativistic theories with a hard mass scale (here $m$ from the DM candidates) while the characteristic momenta and energy scales associated with their dynamics and interactions are parametrically smaller. This method has been applied in a broad range of contexts; see, e.g.,~\cite{Balk:1993ev, Silenko:2008pv,Smith:2023htu,Asano:2026ibw} and references therein. While the original FWT transformations were formulated for spin-$1/2$ particles obeying the Dirac equation, they were subsequently generalized to other spins, including the spin-$0$ case~\cite{Case:1954}. In the latter case, an additional step is required in order to apply this method: the Klein--Gordon (KG) equation, which is second order in time, is first recast as a first-order equation for a two-component wave function~\cite{Friar:1980ff,Silenko:2008pv,Motamedi_2019}. 

Order-by-order in $1/m$, a successive change of basis is performed on the relativistic Hamiltonian to eliminate operators that mix the positive and negative frequency components of the relativistic wave function, thereby bringing the Hamiltonian into a block-diagonal form to the desired order.\footnote{As emphasized in~\cite{Foldy:1949wa} the dimensionless expansion parameters correspond to~$(\hbar/mc) \nabla$ and~$(\hbar/mc^2) (\partial/\partial t)$, which respectively scale as $\sim \mathcal{O}(v_{i})$ and $\sim\mathcal{O}(v_{i}^2)$ in our framework. The $1/m$-expansion used to obtain the emission operators is therefore consistent with the subsequent $v_i$-power counting.} 
Schematically, this amounts to performing the change of basis on the original state,
\begin{equation}
X \to X' = U X,
\end{equation}
where $U=\exp(iT)$. For fermions, the transformation is unitary, whereas for scalar fields it is pseudo-unitary (see below). Accordingly, the Schrödinger equation applied to the new state $X'$ reads,
\begin{equation}
i\partial_t X'
=\left[U H U^{-1}- i U (\partial_t U^{-1})\right]X',
\end{equation}
yielding the Hamiltonian,
\begin{equation}
H'=-i e^{iT}\partial_t e^{-iT}+e^{iT}H e^{-iT}.
\end{equation}
In order to obtain the components of this new Hamiltonian, the latter can be expanded using the Baker-Campbell-Hausdorff formula,
\begin{equation}\label{Hpf}
\begin{aligned}
    H'=H+[iT,H] + \frac{1}{2}[iT,[iT,H]] + \frac{1}{3!}[iT, [iT,[iT,H]]]-\dot{T}-\frac{1}{2}[iT,\dot{T}] - \frac{1}{3!}[iT,i[T,\dot{T}]] + ...
\end{aligned}
\end{equation}
where $H$ can be represented as
\begin{equation}
H=
\begin{cases}
    \gamma^{0} m + O + E \quad &\text{for fermions}, \\
    \sigma_{3}m + O + E \quad &\text{for scalars},
\end{cases}
\end{equation}
where $\gamma^{0}$ is the 0-component of the Dirac gamma matrices, and $\sigma_{1},\sigma_{2},\sigma_{3}$ are the Pauli matrices.
The operator $O$ denotes odd contributions that couple the positive- and negative-energy sectors, while $E$ corresponds to the even operators that act within each sector. For fermions in the Pauli-Dirac basis, they are defined through
\begin{equation}\label{evenandodd}
    \{\gamma^{0},O\}=0 \quad \textrm{odd},\quad  [\gamma^{0},E]=0 \quad \textrm{even},
\end{equation}
while for scalar fields, the corresponding definitions are obtained by the replacement $\gamma^{0} \to \sigma_{3}$.
Accordingly, a suitable generator is constructed from the odd contribution of $H$,
\begin{equation}
iT =
\begin{cases}
\displaystyle \frac{\gamma^{0}}{2m} O, 
& \text{for fermionic DM}, \\[2mm]
\displaystyle \frac{\sigma_{3}}{2m} O, 
& \text{for scalar DM},
\end{cases}
\end{equation}
which eliminates the leading odd contribution in $H'$ while generating higher-order odd terms. The procedure is then iterated on the transformed Hamiltonian to eliminate the remaining odd contributions up to the desired order. The resulting block-diagonal Hamiltonian is finally projected onto the relevant energy sector.

The FWT transformations provide the NR interactions of the DM particles with the $V(\phi)$-field. We distinguish two modes of this field according to their momentum scaling:  a potential mode with~$k^{0}/\mu\sim \mathcal{O}(v_{i}^2),\, \vec{k}/\mu\sim\mathcal{O}(v_{i})$, describing  mediator exchange between the DM candidates, and a radiation mode with~$\omega/\mu,\,\vec{q}/\mu \sim\mathcal{O}(v_{i}^2)$, describing the emitted on-shell field~\cite{Labelle:1996en,Luke:1997ys,Pineda:1998kn,Brambilla:1999xf,Kuntz:2019zef, Bhattacharya:2026sfe}. 
To establish a homogeneous power counting in $v_i$ and thereby identify the emission operators contributing at a given order, we first integrate out the potential mode, retaining the radiation mode as an explicit degree of freedom~\cite{Lin:1977FW,Brambilla:2005zw,Brambilla:2012be,Biondini:2021ccr}. At the orders in $v_i$ considered here, this procedure generates potential-dependent interaction operators in the resulting Hamiltonians: the dependence on the potential mode enters then through the Coulomb potential.

\paragraph{Power counting} When applying the $v_{i}$ power counting, two types of terms must be taken into account. First, the multipole expansion of the radiation mode generates operators that scale as $1$, $\vec r\cdot\vec q\sim\mathcal{O}(v_i)$, and $(\vec r\cdot\vec q)^2\sim\mathcal{O}(v_i^2)$. The latter corresponds to the quadrupole order in the multipole expansion, which is the highest $v_{i}$ order considered here. Second, these multipole contributions can be multiplied by momentum operators arising from derivative terms in the FWT Hamiltonian: derivatives acting on the scattering states generate momentum operators $\vec{p}/\mu \sim \mathcal{O}(v_i)$, while derivatives acting on the emitted field generate powers of $\vec q/\mu\sim \mathcal{O}(v_i^2)$. If no additional operator acts on the scattering states, terms involving only derivatives of the radiation field yield vanishing matrix elements due to the orthogonality of initial and final scattering states.

 \subsection{Scalar emission} \label{FWTscalar}
We first treat the case of $\phi$-emission. The FWT transformation applied to the Lagrangian~\eqref{LagrangianScalar} yields a one-particle Hamiltonian that describes the NR interaction of an individual DM particle with the $\phi$-field. Therefore, it does not describe emission associated with the annihilation and
subsequent re-creation of the colliding DM pair, which require a separate treatment involving four-field operators whose coefficients are matched to the full theory; see, e.g.,~\cite{Bodwin:1994jh,Braaten:1996ix,Pineda:1998kn,Biondini:2021ccr}. We expect the contributions from these short-range interactions to be subleading relative to those from light-mediator exchange in the long-range scattering regime. Accordingly we neglect them in the following, and the remainder of the treatment  applies equally to Dirac and Majorana fermions for fermionic DM candidates, as well as to complex and real scalar fields for scalar DM candidates.

\subsubsection{Scalar DM candidates} \label{ScalarScalarNRFWT}
 We start from the KG equation associated with the Lagrangian~\eqref{LagrangianScalar}, which describes a scalar (complex or real) field $S$,
\begin{equation} \label{KG+yuka}
    \left(\Box + m^2+A\phi\right)S = 0.
\end{equation}
In order to apply the FWT transformation to scalar DM candidates, we first need to recast~\eqref{KG+yuka} as a first-order equation for a two-component wave function. This can be done following the Feshbach--Villars (FV)~\cite{Feshbach:1958wv} construction, which provides a Hamiltonian formulation of the scalar theory. To do so, a two-component wave function is introduced,
\begin{equation} \label{KGspinor}
\bold{\Psi}=
\begin{pmatrix}
    S^{+}  \\[6pt]
    S^{-}  
\end{pmatrix}
= \frac{1}{2} \begin{pmatrix}
   \displaystyle{ S +\frac{i}{m}\partial_{0}S} \\[6pt]
   \displaystyle{ S -\frac{i}{m}\partial_{0}S}
\end{pmatrix}.
\end{equation}
Applying $i\partial_{0}$ to this wave function, using $S=S^{+}+ S^{-},$ and $ i\partial_{0}S=m(S^{+}-S^{-})$, yields 
\begin{equation}
    \begin{aligned}
i\partial_{0}S^{+}&=\frac{1}{2}\left[ 2mS^{+} -\frac{1}{m}\left(\nabla^2-A\phi\right)\left(S^{+}+S^{-}\right) \right], \\
i\partial_{0} S^{-}&=\frac{1}{2}\left[ -2mS^{-} +\frac{1}{m}\left(\nabla^2-A\phi\right)\left(S^{+}+S^{-}\right) \right ].
    \end{aligned}
\end{equation}
These expressions are easily recast as a Schrödinger-like first-order-in-time equation $i\partial_{0} \bold{\Psi}= H \bold{\Psi}$, where
\begin{equation} \label{HamiltonienKG}
    H=-\frac{1}{2m}\left[\nabla^2-A\phi\right](\sigma_{3}+i\sigma_{2}) +m\sigma_{3},
\end{equation}
which takes the standard FV form for a scalar interaction~\cite{Feshbach:1958wv,Friar:1980ff,Merad:2000FV,Motamedi_2019}.
We note that this Hamiltonian is not Hermitian with respect to the standard inner product, and its eigenstates therefore do not in general satisfy the usual orthogonality relation. However, pseudo-Hermiticity is established with respect to the FV inner product, for which the conjugate is defined as $\bar{\bold{\Psi}}=\bold{\Psi}^{\dagger}\sigma_{3}$, leading to the pseudo-Hermitian condition $H=\sigma_{3}H^{\dagger}\sigma_{3}$~\cite{Case:1954,Feshbach:1958wv,Khounfais:2004FV}.

\paragraph{FWT transformation}
With the Hamiltonian~\eqref{HamiltonienKG} at hand, we can now apply the FWT transformation introduced at the beginning of this section, and diagonalize the latter up to $\mathcal{O}(m^{-3})$. 
In order to cancel the leading odd operator in~\eqref{HamiltonienKG}, appearing at order $\mathcal{O}(m^{-1})$, we choose
\begin{equation}
    iT=-\frac{1}{4m^2}\sigma_{3}\left[\nabla^2-A\phi\right]i\sigma_{2}. 
\end{equation}
Substituting this expression into~\eqref{Hpf} generates the following contributions up to order $\mathcal{O}(m^{-3})$,
 \begin{equation} 
 \begin{aligned}
  \dot{T}&=\frac{A\dot{\phi}}{4m^2}\sigma_{3}\sigma_{2}, \\ 
  \frac{1}{2!}[iT,[iT,H]] &= \frac{B^2}{8m^3}\sigma_{3}  +\mathcal{O}(m^{-4}), \\
    [iT,H]&= \frac{B}{2m}i\sigma_{2}-\frac{B^2}{4m^3}\left[\sigma_{3}+i\sigma_{2}\right],
\end{aligned}
\end{equation}
where we defined $B=\nabla^2 - A\phi$. Accordingly, the transformed Hamiltonian reads,
\begin{equation}
\begin{aligned}
    H' 
    &=  -\frac{1}{2m}\left[B- 2m^2 +\frac{1}{4m^2} B^2\right]\sigma_{3} -\left[\frac{B^2}{4m^3}-i\frac{A\dot{\phi}}{4m^2}\sigma_{3} \right] i\sigma_{2} +\mathcal{O}(m^{-4}).
\end{aligned}
\end{equation}
The same procedure is to be repeated to eliminate the odd operator at order $\mathcal{O}(m^{-2})$. We introduce the new generator
\begin{equation}
    iT'=-\frac{A\dot{\phi}}{8m^3}\sigma_{2}
\end{equation}
associated with the Hamiltonian~\eqref{Hpf} with the replacements $H\to H',\,H'\to H''$ and $T\to T'$.
Only two terms contribute up to order $\mathcal{O}(m^{-3})$,
\begin{equation}
\begin{aligned}
    & [iT',m\sigma_{3}]=\frac{A\dot{\phi}}{4m^2}\sigma_{3}\sigma_{2},\quad 
   \dot{T}'= i\frac{A\Ddot{\phi}}{8m^3}\sigma_{2},
\end{aligned}
\end{equation}
yielding,
\begin{equation}
\begin{aligned}
    H''
    &=  -\frac{1}{2m}\left(B- 2m^2 +\frac{1}{4m^2} B^2\right)\sigma_{3} -\left(\frac{B^2}{4m^3} + \frac{A\Ddot{\phi}}{8m^3} \right)i\sigma_{2} +\mathcal{O}(m^{-4}).
\end{aligned}
\end{equation}
From this expression, we perform one final FWT transformation to eliminate the remaining mixing operators at order $\mathcal{O}(m^{-3})$. We define 
\begin{equation}
    iT''=-i\frac{\sigma_{3}}{2m}\left(\frac{B^2}{4m^3} + \frac{A\Ddot{\phi}}{8m^3} \right)\sigma_{2}, 
\end{equation}
which is associated with $H'''$ corresponding to~\eqref{Hpf} with the replacements $H'\to H'',\,H''\to H'''$ and $T'\to T''$.
Only one term of order~$\mathcal{O}(m^{-3})$ is generated by this transformation,
\begin{equation}
    [iT'',H'']= i\left(\frac{B^2}{4m^3} +\frac{A\Ddot{\phi}}{8m^3}\right)\sigma_{2} + \mathcal{O}(m^{-4}).
\end{equation}
Accordingly, the final even Hamiltonian reads
\begin{equation} \label{HEFTscalar}
\begin{aligned}
    H'''=  -\frac{1}{2m}\left[\nabla^2 - A\phi- 2m^2 +\frac{1}{4m^2} \left(\nabla^2 - A\phi\right)^2\right]\sigma_{3} +\mathcal{O}(m^{-4}),
\end{aligned}
\end{equation}
which yields, once projected onto the positive-energy sector, the one-particle Hamiltonian, 
\begin{equation} \label{HEFTscalarprojected}
\begin{aligned}
    H_{\text{FWT}}^{+}=  -\frac{1}{2m}\left[\nabla^2 - A\phi- 2m^2 +\frac{1}{4m^2} \left(\nabla^2 - A\phi\right)^2\right].
\end{aligned}
\end{equation}

Generalizing this result to the interaction of two particles, explicitly separating the potential $\phi_{P}$ and radiation $\phi_{R}$ modes through $\phi=\phi_{P} + \phi_{R}$~\cite{Luke:1997ys,Kuntz:2019zef}, and keeping only the part linear in the latter, we obtain
\begin{equation}
H_{\phi} = \sum_{j=1}^{2}\left[\frac{A_j}{2m_j}\phi_R+\frac{A_j}{4m_j^3}\phi_R\nabla_j^2-\frac{A_j^2}{4m_j^3}\phi_P\phi_R+\frac{A_j}{4m_j^3}(\nabla_j\phi_R)\cdot\nabla_j+\frac{A_j}{8m_j^3}(\nabla_j^2\phi_R)\right],
\end{equation}
where $j=1,2$ labels the two particles. Once evaluated between the initial and final states in the CM frame, the last two terms contribute as $\mathcal{O}(v_i^3)$ and can be neglected. In contrast, the term in which $\nabla_j^2$ acts on the scattering state contributes already at $\mathcal{O}(v_i^2)$, i.e., at the same level as the subleading multipole term. Finally, the potential mode entering the Hamiltonian of particle $j$ is sourced by the other particle and reproduces, at leading order, the two-body Coulomb potential.\footnote{ This can be inferred by switching off the radiation mode and retaining the leading terms in the one-particle Hamiltonian,
\begin{equation}
H_{j}^{(0)}
=
-\frac{\nabla_j^2}{2m_j}
+\frac{A_j}{2m_j}\phi_P(\vec{x}_{j}),
\end{equation}
whose interaction term is identified with $V(\vec{r})$.}
Consequently, the cross term between the potential and radiation modes gives an additional contribution,
\begin{equation}
   \frac{A_{j}^{2}}{4m_{j}^{3}}\phi_{P}\phi_{R} = \frac{A_{j}}{2m_{j}^2} V(\vec{r})\phi_{R}, 
\end{equation}
which is of order~$\sim \mathcal{O}(v_{i}^2)$.

As a result, the interaction potential taking into account the relativistic corrections up to order~$\mathcal{O}(v_{i}^2)$ is given by~\eqref{Vintphi2}. We note that a corresponding \(v^2\)-correction to the scalar source was derived within the post-Newtonian EFT framework in~\cite{Kuntz:2019zef}.\footnote{In order to compare the two results, the appropriate identifications of the couplings denoted $\alpha_j$ and $\beta_j$ in~\cite{Kuntz:2019zef} are $-\alpha_{j}m_{j}/M_{\text{Pl}}=A_{j}/(2m_{j})$ and $\beta_{j}=\alpha_{j}^{2}/2$, while neglecting the contribution involving the gravitational potential.} Furthermore, once evaluated between the initial and final states, and upon using the Schrödinger equation, this emission operator agrees with that derived in~\cite{Petraki:2015hla}.

\paragraph{Comment on the couplings $\lambda$ and $\tilde{\lambda}$ }
Taking into account the quartic couplings in~\eqref{LagrangianScalar} amounts to making in~\eqref{KG+yuka} and~\eqref{HamiltonienKG} the substitution $A\to A+\lambda\phi/2$. As a result, the final even Hamiltonian projected onto the
block-diagonal positive-energy sector at order~$\mathcal{O}(m^{-3})$ is given by
\begin{equation} \label{HFWTscalar}
\begin{aligned}
    H^{+}_{\text{FWT}}=  -\frac{1}{2m}\left[\nabla^2 - A\phi - \frac{\lambda}{2}\phi^2 - 2m^2 +\frac{1}{4m^2} \left(\nabla^2 - A\phi - \frac{\lambda}{2}\phi^2 \right)^2\right].
\end{aligned}
\end{equation}

Promoting this Hamiltonian to a two-particle system, separating the potential and radiation modes, and retaining only terms linear in the latter, an additional emission operator arises and reads,
\begin{equation}  \label{Additionalemissionoperator}
\mathcal{O}_{\lambda}= \sum_{j=1}^{2} \frac{\lambda_{j}}{  A_{j}} \phi_{R}V(\vec{r}).
\end{equation}
Once inserted between the initial and final scattering states, this operator contributes at order~$\mathcal{O}(v_i^2)$. Its contribution was studied at Born level in~\cite{Lankester--Broche:2025rkm}. Beyond the Born approximation, the corresponding matrix element is proportional to~\eqref{K}, so that both its squared contribution and its interference with the quadrupole contribution can be directly obtained from~\eqref{Ksquared} and~\eqref{crossedQabK}, respectively. We do not derive these contributions explicitly here. Since real and complex scalar DM candidates satisfy the same KG equation~\eqref{KG+yuka}, the same procedure applies to $\tilde S$, upon the substitutions $\lambda\to\tilde\lambda$ and $A\to \tilde A$.

\subsubsection{Fermionic DM candidates}
For the $\phi$-emission from fermionic (Dirac or Majorana) DM, the relativistic wave function already satisfies a Schrödinger-type equation associated with the Hamiltonian
\begin{equation}
    H=m\gamma^{0} + \boldsymbol{\alpha}\cdot \vec{p} + y\gamma^{0} \phi,
\end{equation}
where $\alpha^a = \gamma^0\gamma^a$ are the Dirac alpha matrices. The FWT transformations can be directly applied to this expression, using the definition~\eqref{evenandodd} to identify even and odd operators.  The corresponding derivation is performed in~\cite{Biondini:2021ccr}.
At order~$\mathcal{O}(m^{-2})$, the resulting one-particle Hamiltonian, projected onto the
block-diagonal positive-energy sector, reads
\begin{equation} \label{H+chiphi}
\begin{aligned}
H^{+}_{\text{FWT}}
= m+\frac{\vec p^{\,2}}{2m}+y\phi +\frac{y}{2m^2}\phi\nabla^2
+\frac{y}{8m^2}\nabla^2\phi
+\frac{y}{2m^2}(\nabla\phi)\cdot\nabla
-\frac{iy}{4m^2}\epsilon_{abc}\sigma^a p^b\phi p^c .
\end{aligned}
\end{equation}
In contrast to the scalar DM case, there is no quadratic term in $\phi$. As a result, the potential mode and the radiation mode decouple trivially without generating mixed contributions.
Summing over the two particles, the part of the two-body Hamiltonian describing the coupling to the radiative scalar mode reads
\begin{equation}
\begin{aligned}
H_{\phi}=\sum_{j=1}^{2}\left[y_j\phi_{R}+\frac{y_j}{2m_j^2}\phi_{R}\nabla_j^2+\frac{y_j}{8m_j^2}\left(\nabla_j^2\phi_{R}\right)+\frac{y_j}{2m_j^2}\left(\nabla_j\phi_{R}\right)\cdot\nabla_j-\frac{i y_j}{4m_j^2}\epsilon_{abc}\,\sigma^a\, p_j^b\,\phi_R\, p_j^c\right].
\end{aligned}
\end{equation}
Once evaluated between the initial and final states in the CM frame, the last three terms contribute only from $\mathcal{O}(v_i^3)$ onward, while the term in which $\nabla_j^2$ acts on the external state contributes already at $\mathcal{O}(v_i^2)$.
As a result, the interaction relevant through $\mathcal{O}(v_i^2)$ reduces to~\eqref{Vintphi1}, in agreement with the emission operator used in~\cite{Wise:2014jva,An:2016kie,Biondini:2021ccr}.

\subsection{Vector emission}
Application of the FWT transformations to $V$-emission is already well studied in the literature~\cite{Foldy:1949wa,Case:1954,Bjorken:1965sts,Silenko:2008pv}. In what follows, we use these results to identify the relevant emission operators.

\subsubsection{Fermionic DM}
We now turn to the case of $V$-emission from fermionic DM. The relativistic Hamiltonian corresponding to~\eqref{LagrangianVector}, from which both transverse and longitudinal vector emission can be obtained, reads  
\begin{equation}
    H=\boldsymbol{\alpha} \cdot( \vec{p} -g \vec{A}) + g A^{0} + \gamma^{0} m,
\end{equation}
where $\Vec{A}$ and $A^{0}$ are the spatial and time components of the vector field.
Since the NR reduction of this Hamiltonian is a standard
textbook calculation (see, e.g.,~\cite{Bjorken:1965sts}), we simply quote
the result through order~$\mathcal{O}(m^{-2})$, projected onto the
positive-energy subspace,
\begin{equation} \label{FWTvectorchi}
\begin{aligned}
H_{\text{FWT}}^{+}=m+ \frac{\left(\vec{p}-g\vec{A}\right)^2}{2m}+ gA^{0}- \frac{g}{2m}\boldsymbol{\sigma}\cdot \left(\nabla \times \vec{A}\right) -\frac{g}{8m^2}\left[\boldsymbol{\sigma}\cdot\left(i\nabla\times\vec{E}+2\vec{E}\times\vec{p}\right)+\nabla\cdot\vec{E}\right],
\end{aligned}
\end{equation}
where we define $\vec{E}=-\nabla A^{0} -\dot{\vec{A}}$. 
Similarly to the $\phi$-emission case, separating the radiation and potential modes, and summing over the contribution of the two scattering particles, the part of the Hamiltonian describing the $V$-radiation reads
\begin{equation}
\begin{aligned}
H_V = \sum_{j=1}^{2} & \left[\frac{g_j}{2m_j}\left(2g_j\vec{A}_R\cdot\vec{A}_P+i\,\nabla_j\cdot\vec{A}_R+2i\vec{A}_R\cdot\nabla_j-\boldsymbol{\sigma}\cdot(\nabla_j\times\vec{A}_R)\right)+g_j A_R^0 \right. \\  & \left. -\frac{g_j}{8m_j^2}\left(i\,\boldsymbol{\sigma}\cdot(\nabla_j\times\vec{E}_R)+2\,\boldsymbol{\sigma}\cdot(\vec{E}_R\times\vec{p}_j)+\nabla_j\cdot\vec{E}_R\right)\right].
\end{aligned}
\end{equation}
We can now apply our velocity power counting to find which operator will contribute at order~$\mathcal{O}(v_{i}^2)$ once inserted between the initial and final scattering states in the CM. The terms involving $\vec{E}_{R}$ as well as those associated with the curl and divergence of $\vec{A}_{R}$ have their first non-vanishing contributions only from order~$\sim\mathcal{O}(v_{i}^3)$ onward, and thus can be neglected. We identify the physical origin of these terms below. As in the case discussed in Sec.~\ref{ScalarScalarNRFWT}, the quadratic term in~\eqref{FWTvectorchi} leads to a mixing term between the space components of potential and radiation modes. However, the latter is suppressed by an additional power of $v_{i}$ compared to the scalar case, and  can thus be neglected.%
\footnote{In the NR framework, for  the potential mode of a massive vector field satisfying the Proca equation and coupled to a conserved current $J^\mu$, one has
\begin{equation}
\frac{A_{P}^{i}(k)}{A_{P}^{0}(k)}=\frac{J^{i}(k)}{J^{0}(k)}\sim \mathcal{O}(v_i).
\end{equation}
}
Accordingly, retaining only the operators that contribute up to $\mathcal{O}(v_i^2)$ after the multipole expansion, the $V$-emission interaction potential is given by~\eqref{VintV} for the transverse modes in agreement with~\cite{Weinberg_2015,Pradler:2020znn}, and by~\eqref{VintV2} for the longitudinal mode.

\subsubsection{Scalar DM}
Similarly to the case of $\phi$-emission with scalar DM discussed in Sec.~\ref{ScalarScalarNRFWT}, the KG equation with a vector potential must first be recast as a first-order time equation. Following the same procedure as above, the corresponding Hamiltonian reads~\cite{Feshbach:1958wv},
\begin{equation} \label{HamiltonienKGV}
    H=\frac{1}{2m}\left[\vec{p} - g\vec{A}\right]^2(\sigma_{3}+i\sigma_{2}) +m\sigma_{3} + gA^{0}.
\end{equation}
Applying to the latter the FWT prescription through order~$\sim \mathcal{O}(m^{-2})$, and projecting the resulting Hamiltonian onto the
positive-energy subspace, yields~\cite{Case:1954,Silenko:2008pv}
\begin{equation} \label{FWTScalarV}
H^{+}_{\text{FWT}}= m + \frac{\left(\vec{p}-g\vec{A}\right)^2}{2m} + gA^{0}. 
\end{equation}
In contrast to the fermionic case, the magnetic moment interaction at order~$\mathcal{O}(m^{-1})$ and the contributions at order~$\mathcal{O}(m^{-2})$ are absent. In~\eqref{FWTvectorchi}, the latter include a spin-orbit and a Darwin-like term~\cite{Case:1954,Bjorken:1965sts}. Yet, these differences between the scalar and fermionic cases do not affect the dipole and quadrupole emission operators according to our power counting, and the interaction potentials are also given by~\eqref{Vintg} for scalar DM. We note that the $v_{i}$-suppression of the spin-dependent terms is consistent with our previous Born-level analysis in~\cite{Lankester--Broche:2025rkm}.

\section{Classical radiation} \label{Appendixclassical}

In this appendix, we derive the energy-differential cross section and the associated effective energy loss rate from a purely classical approach. We consider the total effective energy loss rate, obtained by integrating the intensity of the radiation $I$ over the classical trajectory~\cite{Landau:1975pou},
\begin{equation} \label{classicalsigmaepsilon}
\Sigma|^{\text{tot}}_{\text{class}.} = \int_{0}^{\infty} d\rho \, 2\pi \rho \int_{-\infty}^{+\infty} dt\, I,
\end{equation}
where $\rho$ is the impact parameter. Equivalently, this expression corresponds to integrating the classical radiation spectrum over all frequencies. In the expressions derived in this section, once the result is expressed in terms of frequency modes, the corresponding energy-differential cross section and effective energy loss rate will be integrated up to the kinematic endpoint.

We consider the collision of two attractive (repulsive) particles. Their relative motion is equivalent to that of a particle of reduced mass $\mu$ moving along a hyperbolic trajectory, parametrized by~\cite{Landau:1975pou}
\begin{subequations}\label{coordinatesclassical}
\begin{align}
    r_x &= b\left(l \pm \cosh\varsigma\right),
    \label{coordinatesclassical_x}\\
    r_y &= b\sqrt{l^2-1}\sinh\varsigma,
    \label{coordinatesclassical_y}\\
    t &= \sqrt{\frac{4\pi\mu b^3}{|a_1a_2|}}
    \left(l\sinh\varsigma \pm \varsigma\right),
    \label{coordinatesclassical_t}
\end{align}
\end{subequations}
where the parameter $\varsigma$ ranges from $-\infty$ to $+\infty$ and the $-(+)$ sign corresponds to attractive (repulsive) interactions. We define~$b=|a_{1}a_{2}|/(4\pi \mu v^2)$ and $l^2=1+{16\pi^2v^4\rho^2\mu^2}/{a_{1}^2a_{2}^2}$, with $v$ the relative velocity of the particles at infinity, which is identified in the energy-differential cross sections as $v_{i}$ to make contact with the exact QM results from Sec.~\ref{sectionfullQMtreatment}.

In the following, we consider two approximations~\cite{Landau:1975pou}. First, we evaluate the retarded potential at a distance $R_{0}$ from the CM large compared with both the size of the source and the wavelength of the emitted radiation. At such distances, the emitted field can be considered as an outgoing plane wave over small regions of space. We note that for the scattering process considered, the characteristic size of the source is set by the distances of the particles from the CM near the periapsis, where they are most strongly accelerated. Second, the NR regime automatically places us in the long-wavelength regime, where the size of the source is small compared with the wavelength of the emitted radiation. In this regime, a multipole expansion similar to the one discussed in Sec.~\ref{NRhierarchyofscales} can be applied. 

The corresponding derivation of the radiated intensity for $V$-emission follows the standard classical textbook calculation (see, e.g.,~\cite{Landau:1975pou}). We also provide the corresponding expression for $\phi$-emission, including the relativistic corrections required to ensure agreement with the exact QM results of Sec.~\ref{QuadrupoleFullQM}.

\paragraph{$V$-emission} In the far zone described above, and identifying the observation direction with the direction $\hat q$ of the emitted momentum in the QM calculation, the retarded vector potential reads~\cite{Landau:1975pou},
    \begin{equation}
    \vec{A}=\frac{1}{ 4\pi R_{0}}\int \vec{j}(t'+ \vec{x}\cdot \hat{q}) \,d^3x,
\end{equation}
with $t'=t_{\text{obs}}-R_{0}$, i.e., specialized to massless emission. In the long-wavelength regime, we Taylor expand the current about $t'$ and replace it by its point-particle expression~$\vec{j}=\sum_{k=1,2}g_{k}\vec{v}_{k}\delta^{3}(\vec{x}-\vec{x}_{k})$. Keeping the terms up to the quadrupole order yields in the CM,
\begin{equation} \label{RetardedmulipoleV}
      \vec{A}\simeq  \frac{ 1}{ 4\pi R_{0}} \mu\left( \frac{g_{1}}{m_{1}} - \frac{g_{2}}{m_{2}} \right) \partial_{t'} \vec{r} + \frac{1}{8\pi R_{0}}\mu^2 \left(\frac{g_{1}}{m_{1}^2}+\frac{g_{2}}{m_{2}^2}\right)  \partial_{t'}^2 \left[ \vec{r} (\vec{r} \cdot \hat{q}) \right], 
\end{equation}
where the relative position $\vec{r}$, with norm $|\vec{r}|=\sqrt{r_x^2 +r_y^2}$, is parametrized along the classical hyperbolic orbit according to~\eqref{coordinatesclassical}. Here, the magnetic-dipole radiation term has been omitted, since it does not contribute for a two-particle system by angular-momentum conservation~\cite{Landau:1975pou}. 

\paragraph{$\phi$-emission}  
In the case of $\phi$-emission, we construct the charge densities $n_{s}$ associated with scalar or fermionic particles by taking the classical counterpart of the emission operators derived in App.~\ref{NRoperatorappendix}, and by representing the particles by localized point sources. Here, each particle following a classical trajectory described by $\vec{x}_{j}$ has its velocity and momentum defined as $\vec{v}_{j}=\dot{\vec{x}}_{j}$ and $\vec{p}_{j}= m_{j} \vec{v}_{j}$, respectively. By keeping the relativistic corrections up to order~$\mathcal{O}(\vec{v}_j^2)$, we obtain
\begin{numcases}{n_{s}=}
\displaystyle \sum_{j=1,2}y_{j}\left(1 - \frac{\vec{v}_{j}^2}{2}\right)\delta^{(3)}(\vec{x}-\vec{x}_{j})\quad \text{for fermionic DM,} \label{fermionicclassicalsource} \\
  \displaystyle \sum_{j=1,2}\frac{A_{j}}{2m_{j}}\left(1 - \frac{\vec{v}_{j}^2}{2} - \frac{1}{m_{j}} V(\vec{r})\right)\delta^{(3)}(\vec{x}-\vec{x}_{j})\quad  \text{for scalar DM} \label{scalarclassicalsource},
\end{numcases}
where $V(\vec{r})$ denotes the Coulomb potential evaluated at the relative separation $\vec{r}$.
The charge density associated with fermionic DM agrees with that used in~\cite{Ren:1993bs}, whereas the one associated with scalar DM is consistent with~\cite{Kuntz:2019zef}. The retarded scalar potential is found by solving the wave equation $\Box \phi = n_{s}$, which yields in the far zone~\cite{Landau:1975pou},
    \begin{equation}
    \phi=\frac{1}{ 4\pi R_{0}}\int n_{s}(t'+ \vec{x}\cdot \hat{q}) \,d^3x.
\end{equation}

In the long-wavelength limit, Taylor expanding the charge density associated with fermionic DM~\eqref{fermionicclassicalsource} up to the quadrupole order in the CM of the two particles yields
\begin{equation} \label{Phiclassicalfermionsource}
\begin{aligned}
    \phi
    & \simeq \frac{y_{1}+y_{2}}{ 4\pi R_{0}}  + \frac{1}{ 4\pi R_{0}} \mu \left(\frac{y_{1}}{m_{1}}-\frac{y_{2}}{m_{2}}\right)\partial_{t'}(\hat{q}\cdot \vec{r})  + \frac{1}{8\pi R_{0}}\mu^2 \left(\frac{y_{1}}{m_{1}^2}+\frac{y_{2}}{m_{2}^2}\right) \left[ \partial_{t'}^2(\hat{q}\cdot \vec{r})^2 - |\dot{\vec{r}}|^2 \right].
\end{aligned}
\end{equation}

In contrast, for the charge density from scalar DM~\eqref{scalarclassicalsource}, we first recast the potential term, using the equation of motion, as
\begin{equation}
   V(\vec{r})= \frac{1}{2} \mu v^2 -\frac{1}{2}\mu |\vec{\dot{r}}|^2,
\end{equation}
which leads to the following Taylor-expanded retarded potential,
\begin{equation} \label{Phiclassicalscalarsource}
\begin{aligned}
    \phi
    & \simeq \left( \frac{A_{1}}{2m_{1}}+\frac{A_{2}}{2m_{2}} \right) \frac{1}{ 4\pi R_{0}}  + \frac{1}{ 4\pi R_{0}} \mu \left(\frac{A_{1}}{2m_{1}^2}-\frac{A_{2}}{2m_{2}^2}\right) \left[ \partial_{t'}(\hat{q}\cdot \vec{r}) + \frac{\mu \Delta_{12}}{2m_{1}m_{2}} |\dot{\vec{r}}|^2 \right] \\& + \frac{1}{8\pi R_{0}}\mu^2 \left(\frac{A_{1}}{2m_{1}^3}+\frac{A_{2}}{2m_{2}^3}\right) \left[ \partial_{t'}^2(\hat{q}\cdot \vec{r})^2 + |\dot{\vec{r}}|^2 \right] - \frac{\mu v^2}{8\pi R_{0}} \left(\frac{A_{1}}{2m_{1}^2}+\frac{A_{2}}{2m_{2}^2}\right).
\end{aligned}
\end{equation}
Similarly to the QM amplitudes discussed in Sec.~\ref {SectionscalaremissionQMamplitude}, the case of $\phi$-emission from a scalar source contains an additional relativistic correction to the dipole term, and differs by a sign in its quadrupole relativistic correction. The former is velocity-suppressed for dipole radiation, while it does not contribute to quadrupole radiation, and can therefore be neglected.  Finally, we emphasize the presence of the first term in~\eqref{Phiclassicalfermionsource} and \eqref{Phiclassicalscalarsource}, which is independent of the relative position, and has no counterpart in the vector case~\eqref{RetardedmulipoleV}. We identify the latter as a monopole term, and discuss its contribution to the radiation below.

Using the multipole-expanded retarded potentials~\eqref{RetardedmulipoleV} and~\eqref{Phiclassicalfermionsource}--\eqref{Phiclassicalscalarsource}, the power emitted into a solid-angle element $d\Omega$ at a large distance $R_{0}$ from the source is given by 
\begin{equation}
   dI= \mathcal{R}R_0^2 d\Omega_{q},  
\end{equation}
where we define
\begin{equation}
\mathcal{R}=
\begin{cases}
   |\partial_{t'}\vec{A} \times \hat{q}|^2 \quad &\text{for $V$-radiation}, \\
   |\partial_{t'}\phi|^2  \quad &\text{for $\phi$-radiation}. 
\end{cases}
\end{equation}
These expressions follow from projecting the energy flux density along the observation direction at large distance from the source, i.e., from evaluating  $\oldhat q^a T^{0a}$, where $T^{\mu \nu}$ is the energy-momentum tensor of the radiation field. For $V$-emission, $T^{0a}$ is associated with the Poynting vector~\cite{Landau:1975pou}.\footnote{For $\phi$-emission, the energy flux is given by $T_\phi^{0a}=-\partial_{t^{\prime}}\phi\,\partial_a\phi$ where at leading order in $1/R_{0}$, $\oldhat{q}^{a}\partial_a\phi \simeq - \partial_{t'}\phi$~\cite{Ren:1993bs}.}   

Once integrated over the solid angle $d\Omega_{q}$, the radiated intensity, including terms up to quadrupole order, reads for $V$-emission, 
\begin{equation} \label{IntensityV}
     I^{V}=  \frac{\mu^2}{6\pi} \left( \frac{g_{1}}{m_{1}}- \frac{g_{2}}{m_{2}}\right)^2\left|\Ddot{\vec{r}}\right|^2 +  \frac{\mu^4}{240 \pi}\left(\frac{g_{1}}{m_{1}^2}+ \frac{g_{2}}{m_{2}^2}\right)^2\left[ 3|\dddot{q}^{ab}|^2 - |\dddot{q}^{aa}|^2 \right],
\end{equation} 
where we define $q^{cd}(t)=  r^{c}(t)r^{d}(t)$ as the  quadrupole tensor, with the coupling constants already included in the prefactor.

For $\phi$-emission, the dissipative processes considered in this work conserve the total scalar charge. As a result, using~\eqref{Phiclassicalfermionsource} and~\eqref{Phiclassicalscalarsource}, we obtain
\begin{equation} \label{Intensityphi}
\begin{aligned}
I^{\phi}= \frac{\mu^2}{12\pi} \left( \frac{a_{1}}{m_{1}}- \frac{a_{2}}{m_{2}}\right)^2\left|\Ddot{\vec{r}}\right|^2 + \frac{\mu^4}{16 \pi } \left(\frac{a_{1}}{m_{1}^2}+\frac{a_{2}}{m_{2}^2}\right)^2 & \left(   \left|\partial_{t'}(\dot{\vec{r}}^2)\right|^2  + \frac{1}{15}\left(2|\dddot{q}^{ab}|^2+ |\dddot{q}^{aa}|^2\right) \right. \\& \left. - \frac{2\eta}{3 } \text{Re}\left[\partial_{t'}(\dot{\vec{r}}^2) \partial_{t'}^3 (\vec{r}^2)\right] \right),    
 \end{aligned}
 \end{equation} 
with $a_{j}=y_{j},{A_{j}}/{2m_{j}}$ and $\eta=+1 \,(-1)$ for a fermionic (scalar) source. We point out that there is no radiated intensity associated with the leading monopole term, as such a contribution implies a change of the total charge $Q_{s}=a_{1}+a_{2}$ of the colliding particle pairs as a function of time. In the $V$-emission case, these processes are forbidden. Moreover, in the derivation of the intensity of the radiation~\eqref{IntensityV} and~\eqref{Intensityphi}, the products of the dipole and quadrupole contributions, being odd in $\hat{\mathbf q}$, cancel upon the angular integration. Finally, $ \vec{r}(t)$ and $q^{cd}(t)$ are associated with the Fourier transforms,
\begin{equation}
    \vec{r}(t) = \frac{1}{2\pi}\int d\omega \, \tilde{\vec{r}}(\omega) e^{-i\omega t}, \quad
    q^{cd}(t)  = \frac{1}{2\pi} \int d\omega \, \tilde{q}^{cd}(\omega) e^{-i\omega t}.
\end{equation}

\subsection{Dipole}
We begin with the case of the radiated intensity at dipole order. The classical energy-differential cross section and effective energy loss rate for $V$-emission follow from the standard textbook treatment of bremsstrahlung (see, e.g.,~\cite{Landau:1975pou}). The corresponding result for $\phi$-emission differs only by an overall prefactor. We therefore briefly review the main steps of the calculation below. By inserting the first term of~\eqref{IntensityV} and~\eqref{Intensityphi} in~\eqref{classicalsigmaepsilon}, transforming from the time domain to frequency space\footnote{Upon using the identity\begin{equation}
\int_{-\infty}^{+\infty} |f|^2 dt = 2 \int_{0}^{\infty} |\tilde{f}|^2 \frac{d\omega}{2\pi},
\end{equation} the result can be expressed in terms of frequency modes. 
When evaluating the corresponding effective energy loss, we restrict the frequency integral to the kinematic endpoint, $\omega_{\text{max}}=\mu v_{i}^2/2$. } and omitting the integral over $d\omega$, the resulting expression can be identified as the dipole classical energy-differential cross section and reads,
\begin{equation} \label{crosssectiondipoleclassic}
    \left. \omega \frac{d \sigma}{d \omega } \right|_{\text{class.}} = \left(\frac{a_1}{m_1}-\frac{a_2}{m_2}\right)^2\frac{f_{\phi,V}\mu^2\omega^4}{6 \pi} \int_{0}^{\infty} d\rho \, \rho \left(|\tilde{r}_x(\omega)|^2 + |\tilde{r}_y(\omega)|^2 \right), 
\end{equation}
where the Fourier transforms of~\eqref{coordinatesclassical_x}--\eqref{coordinatesclassical_y} are to be evaluated for attractive and repulsive interactions, respectively.

\paragraph{Attractive interaction}
For an attractive interaction, the Fourier transforms of~\eqref{coordinatesclassical_x}--\eqref{coordinatesclassical_y} are most conveniently evaluated by changing the integration variable from $t$ to $\varsigma$ using~\eqref{coordinatesclassical_t}, and read~\cite{Landau:1975pou,Pradler:2020znn},
\begin{equation} \label{FTxy}
\begin{aligned}
    \tilde{r}_x&=\int_{-\infty}^{\infty} dt \, r_x \, e^{i\omega t} =\frac{\pi b}{\omega}H^{(1)\prime}_{i\beta}(i\beta l), \\\quad \tilde{r}_y&= \int_{-\infty}^{\infty} dt \, r_y \, e^{i\omega t}=  -\frac{\pi b \sqrt{l^2-1}}{\omega l}H^{(1)}_{i \beta}(i\beta l),
\end{aligned}
\end{equation}
where $H^{(1)}_{i\beta}$ is the Hankel function of the first kind, of order $i\beta$, and the prime denotes a derivative with respect to its argument, $H^{(1)\prime}_{i\beta}(i\beta l)=(d/dz)H^{(1)}_{i\beta}(z)|_{z=i\beta l}$, with $\beta = |a_{1}a_{2}|\omega/(4\pi \mu v^3)$. Using these expressions, and performing the change of variable $\rho \to l$,~\eqref{crosssectiondipoleclassic} can be evaluated in closed form~\cite{Landau:1975pou}, yielding
\begin{equation} \label{classicaldipolecsfinal}
    \left. \omega \frac{d \sigma}{d \omega } \right|_{\text{class.}} = \mathcal{F}^2_{\mathcal{D}}\frac{f_{\phi,V}}{96 \pi v_{i}^2} \beta |H_{i\beta}^{(1)}(i\beta)| H_{i\beta}^{(1)\prime}(i\beta).
\end{equation}

\paragraph{Repulsive interaction}
For a repulsive interaction, the change of variable $\varsigma \to \pi i - \varsigma$ reduces the Fourier transforms of~\eqref{coordinatesclassical_x} and~\eqref{coordinatesclassical_y} to~\eqref{FTxy} multiplied by the factor $- e^{-\pi \beta}$~\cite{Landau:1975pou}. As a result, the associated energy-differential cross section reads
\begin{equation} \label{classicaldipolecsfinalrepulsive}
    \left. \omega \frac{d \sigma}{d \omega } \right|_{\text{class.}} = e^{-2\pi \beta}\mathcal{F}^2_{\mathcal{D}}\frac{f_{\phi,V}}{96 \pi v_{i}^2} \beta |H_{i\beta}^{(1)}(i\beta)| H_{i\beta}^{(1)\prime}(i\beta).
\end{equation}

The classical dipole energy-differential cross sections~\eqref{classicaldipolecsfinal} and~\eqref{classicaldipolecsfinalrepulsive} are shown in Fig.~\ref{Figuredipolecs}, and display a good agreement with the exact result for $|\nu_i|=10$.

\subsection{Quadrupole}
We now turn to the quadrupole order. The associated radiated intensity is model-dependent and corresponds to the second terms  in~\eqref{IntensityV} and~\eqref{Intensityphi}. As in the dipole case, we obtain the energy-differential cross section by inserting these expressions in~\eqref{classicalsigmaepsilon} and transforming from the time domain to frequency space. This requires Fourier transforming the components of the quadrupole tensor, 
\begin{equation} \label{quadclassicalFT}
\begin{aligned}
    |\widetilde{q^{ab}}|^2=  |\tilde{f}_{xx}|^2 + |\tilde{f}_{yy}|^2 + 2 |\tilde{f}_{x y}|^2, \\
    |\widetilde{{q^{aa}}}|^2=  |\tilde{f}_{xx}|^2 + |\tilde{f}_{yy}|^2 + 2 \text{Re}[\tilde{f}_{xx}\tilde{f}_{yy}^{*}],
\end{aligned}
\end{equation}
together with the additional contribution arising from the relativistic correction. %
\paragraph{Attractive interaction}
In the case of attractive interaction, the Fourier transforms~\eqref{quadclassicalFT} are obtained by changing the integration variable from $t$ to $\varsigma$ and read \cite{Pradler:2020znn},
\begin{equation} \label{C18a}
    \begin{aligned}
       \tilde{f}_{xx}&=\int_{-\infty}^{+\infty} dt \, r_x^2 e^{i\omega t}=\frac{|a_{1}a_{2}|}{2\mu v\omega^2}\left[ \frac{l^2-1}{l} \beta H_{i\beta}^{(1)\prime}(i\beta l)-\frac{i}{l^2} H_{i\beta}^{(1)}(i\beta l) \right], \\
        \tilde{f}_{yy}&=\int_{-\infty}^{+\infty} dt \, r_y^2 e^{i\omega t}=-\frac{|a_{1}a_{2}|}{2\mu v\omega^2}\left[ \frac{l^2-1}{l} \beta H_{i\beta}^{(1)\prime}(i\beta l)+i\frac{l^2 -1}{l^2} H_{i\beta}^{(1)}(i\beta l) \right], \\
        \tilde{f}_{x y}&=\int_{-\infty}^{+\infty} dt \, r_x r_y \, e^{i\omega t}=\frac{|a_{1}a_{2}|}{2\mu v\omega^2} \sqrt{l^2-1}\left[ \frac{i}{l}  H_{i\beta}^{(1)\prime}(i\beta l)-\frac{l^2 -1}{l^2} \beta H_{i\beta}^{(1)}(i\beta l) \right].
    \end{aligned}
\end{equation}
Using these expressions, we obtain the Fourier transform of the relativistic correction terms from~\eqref{Intensityphi}, $\widetilde{f}_{r}= \widetilde{f}_{xx} +  \widetilde{f}_{yy}$ and
\begin{equation} \label{C18b}
     \tilde{f}_{\dot{r}} =  \int e^{i\omega t} (\dot{r}_x^2 +\dot{r}_y^2) dt  = 
         \int e^{i\omega t(\varsigma)} \left[\left(\frac{d r_x}{d \varsigma}\right)^2 + \left(\frac{d r_y}{d \varsigma}\right)^2 \right] \frac{d \varsigma }{d t} \, d\varsigma,
\end{equation} 
leading to the following expressions,
\begin{equation} \label{C18c}
\tilde{f}_{\dot{r}}=   i  \frac{|a_{1}a_{2}|}{2\mu v}  H^{(1)}_{i\beta}(i\beta l) , \quad \tilde{f}_{r} = -i\frac{|a_{1}a_{2}|}{2\mu v\omega^2} H^{(1)}_{i\beta}(i\beta l).
\end{equation}

\paragraph{Repulsive interaction}
For repulsive interaction, as in the dipole case, the counterparts of~\eqref{C18a} and~\eqref{C18c} satisfy 
\begin{equation} \label{repulivevsattractiveclassical}
    \widetilde{f}_{\text{repulsive}}= - e^{-\beta \pi} \widetilde{f}_{\text{attractive}}.
\end{equation}
Accordingly, the repulsive energy-differential cross sections are obtained by multiplying the attractive cases derived below by $e^{-2\beta\pi}$.

\subsubsection{Scalar emission}
Inserting in~\eqref{classicalsigmaepsilon} the contributions~\eqref{C18a} and~\eqref{C18c} according to the last term in~\eqref{Intensityphi}, upon going from the time domain to frequency space, the quadrupole energy-differential cross section
is obtained by performing the change of variable $\rho \to l$, and reads
\begin{equation} \label{classicalphicsfinal}
\begin{aligned}
 \left. \omega \frac{d \sigma}{d \omega } \right|_{\text{class.}}=  \mu^2 \mathcal{F}_{\mathcal{Q}}^2\frac{1}{32 \pi^3 v_{i}^4} \int_{1}^{\infty} dl \, l &\left[ \frac{\omega^6}{60}\left(3|\tilde{f}_{xx}|^2 + 3|\tilde{f}_{yy}|^2 + 4|\tilde{f}_{xy}|^2 + 2 \text{Re}[\tilde{f}_{xx}\tilde{f}_{yy}^{*}]  \right) \right. \\ & \left.
 + \frac{\omega^2}{4} |\tilde{f}_{\dot{r}}|^2  +\eta \frac{\omega^4}{6} \text{Re}\left[\tilde{f}_{\dot{r}} \tilde{f}_{r}^{*}\right] \right].
\end{aligned}
\end{equation}
Here, $\eta=+1 \, (-1)$ for a fermionic (scalar) source, respectively. The integral over $l$ can be evaluated analytically by expressing the Hankel functions in terms of modified Bessel functions of the second kind $K_{i\beta}(\beta l)$ and using their differential equation. We start by rewriting the integrand in~\eqref{classicalphicsfinal} using the following identities~\cite{NIST:DLMF},
\begin{equation} \label{HankeltoBessel}
H^{(1)}_{i\beta}(i \beta l)=\frac{2}{i\pi}e^{\beta \pi/2} K_{i\beta}(\beta l), \qquad H^{(1)\prime}_{i\beta}(i \beta l) =-\frac{2}{\pi}e^{\beta \pi/2} K^{\prime}_{i\beta}(\beta l),
\end{equation}
where $K^{\prime}_{i\beta}(\beta l)=(d/dz)K_{i\beta}(z)|_{z=\beta l}$.
We note that the modified Bessel functions are real for $l\beta>0$, and satisfy the following differential equation,
\begin{equation} \label{eq.bessel}
    \beta^2 K_{i\beta}^{\prime \prime}(\beta l)=-\frac{\beta}{l}  K_{i\beta}^{\prime}(\beta l) + \frac{\beta^2(l^2-1)}{l^2} K_{i\beta}(\beta l).
\end{equation}
Accordingly, using the definitions~\eqref{C18a} and~\eqref{C18c}, 
the integrand of~\eqref{classicalphicsfinal} reads 
\begin{equation} \label{Phisclassical}
\Phi_{\phi}=\left(\frac{a_1a_2 \omega}{\pi\mu v_i}\right)^2 e^{\beta \pi}\left[ \mathfrak{a}_{\phi} \beta^2  K^{\prime}_{i\beta}(\beta l)^{2}+\mathfrak{b}_{\phi} \beta K^{\prime}_{i\beta}(\beta l)K_{i\beta}(\beta l) + \mathfrak{c}_{\phi}  K_{i\beta}(\beta l)^2\right],
\end{equation}
with the following coefficients,
\begin{equation}
\begin{aligned}
\mathfrak{a}_\phi &= \frac{l^2-1}{15l}\left[(l^2-1)+\beta^{-2}\right],\\
\mathfrak{b}_\phi &= \frac{1}{15}\left(-3l^2+7-\frac{4}{l^2}\right),\\
\mathfrak{c}_\phi &= \frac{1}{30l^3}
\left[2\beta^2(l^2-1)^3+(9-5\eta)l^4+2(1-l^2)\right].
\end{aligned}
\end{equation}
To perform the integration, we seek a function $F_{\phi}(l)$ of the form
\begin{equation} \label{Flclassical}
F_{\phi}(l)=\left(\frac{a_1a_2 \omega}{\pi\mu v_i}\right)^2 e^{\beta \pi} \left[ G_{\phi}\beta^2 K^{\prime}_{i\beta}(\beta l)^{2}+B_{\phi} \beta K_{i\beta}(\beta l) K^{\prime}_{i\beta}(\beta l)+D_{\phi} K_{i\beta}(\beta l)^2 \right],
\end{equation}
which satisfies $\Phi_{\phi}=dF_{\phi}(l)/dl$. This can be achieved by differentiating~\eqref{Flclassical}, using~\eqref{eq.bessel}, and identifying the resulting expression with~\eqref{Phisclassical}. It follows that the following system of equations needs to be solved,
\begin{equation} \label{systemofeq.ABC}
\begin{aligned}
\mathfrak{a}_\phi&=G_{\phi}'-\frac{2G_{\phi}}{l}+B_{\phi},\\
\mathfrak{b}_\phi&=\frac{2\beta^2(l^2-1)}{l^2}G_{\phi}+B_{\phi}'-\frac{B_{\phi}}{l}+2D_\phi,\\
\mathfrak{c}_\phi&=\frac{\beta^2(l^2-1)}{l^2}B_{\phi}+D_{\phi}'.
\end{aligned}
\end{equation}
The latter can be reduced to a single differential equation for $G_{\phi}$, from which the remaining coefficients can be obtained,
\begin{equation}
\begin{aligned}
&-15\beta l^2 G_{\phi}'''+45\beta l G_{\phi}''+15\beta\left[4\beta^2(l^2-1)-7\right]G_{\phi}'-\frac{60\beta G_{\phi}}{l}\left[\beta^2(l^2-2)-2\right]\\&=-\beta\left[(17-5\eta)l^3+2l\right]+\frac{4(\beta^2+1)}{\beta l}.
\end{aligned}
\end{equation}
This equation is satisfied by the ansatz $G_{\phi}=\alpha_{2}l^2 + \alpha_{0}$, where $\alpha_{0}=1/(30\beta^2)$ and $\alpha_{2} = -{(17-5\eta)}/({60 \beta^2})$, and leads to the following expressions of the coefficients of~\eqref{Flclassical},
\begin{equation}
\begin{aligned}
G_{\phi} =\frac{2-(17-5\eta)l^2}{60\beta^2},\quad
   B_{\phi} =\frac{l^4+(\beta^{-2}-2)l^2+1}{15l},\quad
D_{\phi}=\frac{(l^2-1)\left[(7-5\eta)l^2+2\right]}{60l^2}. 
\end{aligned}
\end{equation}
With these expressions at hand, performing the integration in~\eqref{classicalphicsfinal} reduces to evaluating~\eqref{Flclassical} at the boundaries $l=1$ and $l=\infty$. In the latter case, the asymptotic behavior of the modified Bessel functions ensures that $F_{\phi}(\infty) \to 0$, and the integral reduces to $-F_{\phi}(1)$. As a result, using~\eqref{HankeltoBessel} to express the energy-differential cross section in terms of Hankel functions, we obtain
\begin{equation}
\left. \omega \frac{d \sigma}{d \omega } \right|_{\text{class.}}= \mathcal{F}_{\mathcal{Q}}^2 \frac{\mu^2 x^2 |\nu_i|^2}{32 \pi} \left[\frac{3-\eta}{12}H_{i\beta }^{(1)\prime}(i\beta)^2+\frac{i}{15\beta}H_{i\beta }^{(1)}(i\beta)H_{i\beta }^{(1)\prime}(i\beta)\right].
\label{eq:resultH}
\end{equation}
The corresponding results are shown in Figs.~\ref{QuadrupoleDistinguishableAttractive}--\ref{QuadrupoleIdenticalParticle} and are consistent with the full QM results derived in Sec.~\ref{QuadrupoleFullQM} for $|\nu_{i}|=10$.

\subsubsection{Vector emission}
The quadrupole energy-differential cross section is obtained from~\eqref{classicalsigmaepsilon} by inserting the contributions~\eqref{C18a} according to the last term in~\eqref{IntensityV}, upon going from the time domain to frequency space, and performing the change of variable $\rho \to l$, yielding~\cite{Pradler:2020znn},
\begin{equation} \label{classicalVcsfinal}
\begin{aligned}
\left. \omega \frac{d \sigma}{d \omega } \right|_{\text{class.}}=
    \mu^2 \mathcal{F}_{\mathcal{Q}}^2\frac{1}{960 \pi^3 v_{i}^4} \int_{1}^{\infty} dl \, l\, \omega^6 \left[ |\tilde{f}_{xx}|^2 + |\tilde{f}_{yy}|^2 + 3 |\tilde{f}_{xy}|^2- \text{Re}[\tilde{f}_{xx}\tilde{f}_{yy}^{*}]  \right].
\end{aligned}
\end{equation}
This integral can be solved analytically following the same steps as for $\phi$-emission; we therefore outline only the main steps of the calculation. The integrand $\Phi_{V}$ of~\eqref{classicalVcsfinal} takes the same form as~\eqref{Phisclassical} upon the replacements $\mathfrak{a}_\phi \to \mathfrak{a}_V$, $\mathfrak{b}_\phi \to \mathfrak{b}_V$, and $\mathfrak{c}_\phi \to \mathfrak{c}_V$, with the corresponding coefficients given by
\begin{equation}
\begin{aligned}
\mathfrak{a}_{V}&=\frac{3(l^2-1)}{l}\Bigl[(l^2-1)+\beta^{-2}\Bigr],\\
\mathfrak{b}_{V}&=\frac{3(l^2-1)(4-3l^2)}{l^2}, \\
\mathfrak{c}_{V}&=\frac{l^4-3l^2+3+3\beta^2(l^2-1)^3}{l^3}.
\label{eq:abcdefV}
\end{aligned}
\end{equation}
As in the previous case, we seek a function $F_V(l)$ of the same form as~\eqref{Flclassical}, with $G_\phi$, $B_\phi$, and $D_\phi$ replaced by $G_V$, $B_V$, and $D_V$, respectively. These coefficients are obtained by solving the system~\eqref{systemofeq.ABC} using the expressions in~\eqref{eq:abcdefV}. Following the same procedure, we obtain
\begin{equation}
\begin{aligned}
G_{V} = (3 - 13 l^2)/(2 \beta^2),\quad
B_{V} = 3 l^3 + 3 (1/\beta^2 - 2) l + 3/l,\quad
D_{V} = -l^2 - 3/(2 l^2) + 5/2.
\end{aligned}
\end{equation}
With these expressions at hand, integrating the integrand in~\eqref{classicalVcsfinal} reduces to evaluating $F_{V}(l)$ at the boundaries $l=1$ and $l=\infty$. In the latter case, the asymptotic behavior of the modified Bessel functions ensures that $F_{V}(\infty) \to 0$, and the integral reduces to $-F_{V}(1)$. Accordingly, using~\eqref{HankeltoBessel} to express the energy-differential cross section in terms of Hankel functions, we obtain
\begin{equation}
\left. \omega \frac{d \sigma}{d \omega } \right|_{\text{class.}}= \mathcal{F}_{\mathcal{Q}}^2 \frac{\mu^2 x^2 |\nu_i|^2}{960 \pi} \left[5H_{i\beta }^{(1)\prime}(i\beta)^2+\frac{3i}{\beta}H_{i\beta }^{(1)}(i\beta)H_{i\beta }^{(1)\prime}(i\beta)\right].
\label{eq:resultHV}
\end{equation}

The result is plotted in Figs.~\ref{QuadrupoleDistinguishableAttractive}--\ref{QuadrupoleIdenticalParticle} and exhibits good agreement with the full results derived in Sec.~\ref{QuadrupoleFullQM} for $|\nu_{i}|=10$.

\subsection{Asymptotic expressions }
While the results derived in this appendix correspond to the full classical expressions, looking at their large- and small-$\beta$ asymptotics provides a direct connection to, respectively, the quasi-classical limit of the full QM results derived in Sec.~\ref{Quasiclassicalsection} and the soft-limit expressions discussed in Sec.~\ref{SoftSection}.
\subsubsection{Large $\beta$: Hard emission spectrum} \label{App.largeBetaclassical}
The hard region of the classical emission spectrum is obtained from the $\beta\gg1$ asymptotic regime. In this limit, the Hankel function and its derivative admit a representation in terms of Airy functions~\cite{Landau:1975pou, Pradler:2020znn}. Evaluating these expressions at $l=1$, as required by our analytical results, we obtain
\begin{equation}
    \begin{aligned}
        H_{i\beta}^{(1)}(i\beta l)\simeq \frac{2^{4/3}}{i (l \beta)^{1/3}}\text{Ai}\left( \frac{2^{1/3}(l -1)\beta}{(l \beta)^{1/3}} \right) \overset{l=1}{=} -\frac{2^{4/3}i}{3^{2/3}\beta^{1/3}\Gamma(2/3)} , \\
       H_{i\beta}^{(1)\prime}(i\beta l)\simeq -\frac{2^{5/3}}{(l\beta)^{2/3} }\text{Ai}^{\prime}\left( \frac{2^{1/3}(l -1)\beta}{(l \beta)^{1/3}} \right) \overset{l=1}{=} \frac{2^{5/3}}{3^{1/3}\beta^{2/3}\Gamma(1/3)}.
    \end{aligned}
\end{equation}
Upon substituting these asymptotic forms into the classical energy-differential cross sections~\eqref{classicaldipolecsfinal}, \eqref{eq:resultH}, and~\eqref{eq:resultHV}, the resulting expressions can be expanded in the $\beta \gg 1$ limit. As a result, we recover the quasi-classical expressions~\eqref{dipolequasiclassicalcs} and~\eqref{quasiclassical1}, previously derived from the full QM calculations in Sec.~\ref{Quasiclassicalsection}, as well as the classical dipole result of~\cite{Kramers:1923}.

We further note that, although the derivation above was carried out for attractive interactions, the same procedure applies to repulsive interactions, whose energy-differential cross sections are obtained by multiplying the attractive expressions by the exponential factor $\exp(-2\pi\beta)$, as shown in~\eqref{classicaldipolecsfinalrepulsive} and~\eqref{repulivevsattractiveclassical}. This justifies the inclusion of this factor in the asymptotic expressions derived from the full QM calculation in Sec.~\ref{Quasiclassicalsection}.

\subsubsection{Small $\beta$: Soft emission spectrum} 
Applying the limit $\beta \ll 1$ to the classical expression derived above probes the soft region of the classical spectrum, where only the contributions of large $\varsigma$ become important \cite{Landau:1975pou}. In this region,  $|\varsigma| \ll |\sinh{\varsigma}|$, which leads to a reduction of the Hankel functions,
\begin{equation} 
  i \pi H_{i \beta }^{(1)}(i \beta )=  \int_{-\infty}^{+\infty} e^{-i \beta \varsigma + i \beta  \sinh{\varsigma}} d\varsigma \simeq   \int_{-\infty}^{+\infty} e^{ i \beta  \sinh{\varsigma}} d\varsigma = i \pi H_{0}^{(1)}(i \beta ).
\end{equation}
By first applying this reduction to the classical energy-differential cross sections~\eqref{classicaldipolecsfinal},~\eqref{eq:resultH}, and~\eqref{eq:resultHV}, and using~\eqref{HankeltoBessel} to express the Hankel function $H^{(1)}_{0}(i\beta)$ as the modified Bessel function $K_{0}(\beta)$, the resulting expressions can be expanded in the limit $\beta \to 0$, yielding at dipole order \cite{Landau:1975pou,Pradler:2020znn},
\begin{equation} \label{softdipoleclassical}
   \left. \omega \frac{d\sigma}{d\omega}\right|_{\text{soft}}^{\text{class.}}=\mathcal{F}_{\mathcal{D}}^2\frac{f_{\phi,V}}{24\pi^3 v_{i}^2}\ln\left(\frac{2e^{-\gamma}}{\beta}\right) \quad (\beta \ll 1),
\end{equation}
where $\gamma \approx 0.5772 $ is the Euler-Mascheroni constant.
At quadrupole order, one finds
\begin{numcases}
{ \left. \omega \dfrac{d\sigma}{d\omega}\right|_{\text{soft}}^{\text{class.}}
=\dfrac{\mu^2}{60\pi^3}\mathcal{F}_{\mathcal Q}^2 \times}
\displaystyle
\left[3\ln\left(\frac{2e^{-\gamma}}{\beta}\right)+5\right]& for  \ $\substack{\displaystyle{S_1 S_2\to S_1 S_2 V},\\[5pt]
\displaystyle{\chi_1 \chi_2\to \chi_1 \chi_2 V,}}$ \label{softquadclassicalV}
\\[3mm]
\displaystyle
\left[2\ln\left(\frac{2e^{-\gamma}}{\beta}\right)+5\right]& for  \ $\substack{\displaystyle{\chi_1 \chi_2\to \chi_1 \chi_2 \phi},\\[5pt]
\displaystyle{\tilde \chi_1 \tilde \chi_2\to \tilde \chi_1 \tilde \chi_2 \phi,}}$ \label{softquadclassicalFphi}\\[3mm]
\displaystyle \left[2\ln\left(\frac{2e^{-\gamma}}{\beta}\right)+10\right]& for  \ $\substack{\displaystyle{
S_1 S_2\to S_1 S_2 \phi},\\[5pt]
\displaystyle{\tilde S_1 \tilde S_2\to \tilde S_1 \tilde S_2 \phi.}}$ \label{softquadclassicalSphi}
\end{numcases}
The result for $V$-emission agrees with the classical soft quadrupole
limit derived in Ref.~\cite{Pradler:2020znn}. We note that the soft energy-differential cross sections~\eqref{softdipoleclassical}--\eqref{softquadclassicalSphi} are valid for both repulsive and attractive interactions.
These expressions are shown in the right panels of Figs.~\ref{Figuredipolecs} and~\ref{QuadrupoleDistinguishableAttractive}--\ref{QuadrupoleIdenticalParticle} for dipole and quadrupole emission, respectively, and agree with the soft spectrum of the corresponding exact results.

\subsection{Repulsive interaction: total effective energy loss rate} \label{App.TotalENRrepu}
In the following, we sketch the principal steps of the derivation of the total effective energy loss rates~\eqref{ENRclassicalrepulsive} corresponding to repulsive interaction. The case of $V$-emission is treated at dipole and quadrupole order in~\cite{Landau:1975pou}; see also~\cite{Steane:2023gme} and references therein for gravitational bremsstrahlung. Here, we provide the corresponding derivation for quadrupole $\phi$-emission.  

In polar coordinates $(|\vec{r}|,\theta)$, the relative motion of the two particles in a Coulomb potential is governed by the following classical equations,
\begin{equation} \label{eomclassical}
\begin{aligned}
    \mu \vec{\ddot{r}} &=-\vec{\nabla} V(\vec{r}) = \vec{r}\frac{ \zeta a_{1}a_{2}}{4\pi|\vec{r}|^{3}}, \\
    E_{\text{tot}}&=\frac{1}{2}\mu |\vec{\dot{r}}|^2 + V(\vec{r})=\frac{1}{2}\mu v^2,\\
   \mu |\vec{r}|^2\dot{\theta}&= M,
\end{aligned}
\end{equation}
where $M=\mu v \rho$ is the angular momentum of the system. From these expressions, we obtain 
    \begin{equation} \label{definitionvectorradial}
\dot{\vec{r}}= v_{r} \hat{e}_{r} + |\vec{r}|\frac{M}{\mu |\vec{r}|^2 }\hat{e}_{\theta},\quad \ddot{\vec r}=\frac{\zeta a_1 a_2}{4\pi\mu}\frac{\vec r}{|\vec{r}|^3},\quad \dddot{\vec r}=
\frac{\zeta a_1 a_2}{4\pi\mu}\left(\frac{\dot{\vec r}}{|\vec{r}|^3}-3\,\frac{\vec r\,(\vec r\cdot\dot{\vec r})}{|\vec{r}|^5}\right),
\end{equation}
where $v_{r}= {d|\vec{r}|}/{dt}$ corresponds to the radial velocity and is defined as
\begin{equation} \label{Vitesseradial}
 |v_{r}|=\sqrt{  v^2 - \frac{ \rho^2 v^2 }{|\vec{r}|^2} - \frac{\zeta a_{1}a_{2}}{2\mu\pi|\vec{r}|} }.
\end{equation}
In order to obtain an analytical expression of the effective energy loss rate~\eqref{classicalsigmaepsilon}, the time integration must be replaced by an integration over $|\vec{r}|$ along the trajectory of the charges~\cite{Landau:1975pou}. Assuming that the incoming and outgoing branches contribute equally to the radiated energy, the radial integral reduces to twice the integral from $r_0$ to infinity, where $r_{0}$ corresponds to the distance of closest approach at which $v_{r}=0$. The latter reads
\begin{equation} \label{impactparameter}
    r_{0}= \frac{ \zeta }{\mu v^2} \frac{a_{1}a_{2}}{4\pi} + \frac{1}{2}\sqrt{\left(\frac{ \zeta }{\mu v^2} \frac{a_{1}a_{2}}{2\pi}\right)^2 + 4 \rho^2}.
\end{equation}
In the following, we consider the case of repulsive interaction, where $\zeta a_{1}a_{2}>0$ in~\eqref{eomclassical}--\eqref{impactparameter}.

Within this framework, the intensity of the quadrupole radiation~\eqref{Intensityphi} must be expressed as a function of $|\vec{r}|$. To do so, we first derive the components of the quadrupole tensor,
\begin{equation} \label{D.43}
\begin{aligned}
\dddot q^{ab}\dddot q^{ab} &= 2|\vec r|^2|\dddot{\vec r}|^2 + 2(\vec r\cdot\dddot{\vec r})^2 + 18|\dot{\vec r}|^2|\ddot{\vec r}|^2 + 18(\dot{\vec r}\cdot\ddot{\vec r})^2 + 12(\vec r\cdot\dot{\vec r})(\ddot{\vec r}\cdot\dddot{\vec r}) + 12(\vec r\cdot\ddot{\vec r})(\dot{\vec r}\cdot\dddot{\vec r}),\\
\dddot q^{aa}\dddot q^{bb} &= 4(\vec r\cdot\dddot{\vec r})^2 + 24(\vec r\cdot\dddot{\vec r})(\dot{\vec r}\cdot\ddot{\vec r}) + 36(\dot{\vec r}\cdot\ddot{\vec r})^2,
\end{aligned}
\end{equation}
and of the relativistic corrections,
\begin{equation} \label{D.44}
\partial_{t'}(\dot{\vec r}^{\,2}) = 2\dot{\vec r}\cdot\ddot{\vec r}, \quad
\partial_{t'}^3(\vec r^{\,2}) = 2\vec r\cdot\dddot{\vec r} + 6\dot{\vec r}\cdot\ddot{\vec r},
\end{equation}
as a function of the vectors given in~\eqref{definitionvectorradial}. Replacing the latter by their expressions yields for the intensity of quadrupole radiation~\eqref{Intensityphi},
\begin{equation}
     \mathcal{I}_{Q}= \frac{\mu^4}{30 \pi } \left(\frac{a_{1}}{m_{1}^2}+\frac{a_{2}}{m_{2}^2}\right)^2 \left(\frac{a_1 a_2}{4\pi\mu}\right)^2 \frac{1}{ |\vec{r}|^4}\left( \frac{8 v^2 \rho^2 }{ |\vec{r}|^2} + (9-5\eta)v_{r}^2 \right),
\end{equation}
with $\eta=+1\, (-1)$ for a fermionic (scalar) source. The effective energy loss rate is then obtained by performing the following integrals,
\begin{equation}
 \Sigma |^{\text{tot}}_{\text{class.}} = \frac{\mu^4}{15 \pi } \left(\frac{a_{1}}{m_{1}^2}+\frac{a_{2}}{m_{2}^2}\right)^2 \left(\frac{ a_1 a_2}{4\pi\mu}\right)^2   \int_{0}^{\infty} d\rho \, 2\pi \rho \int_{r_{0}}^{+\infty} d|\vec{r}| \, \frac{ \frac{ 8v^2 \rho^2 }{ |\vec{r}|^2} + (9-5\eta)v_{r}^2 }{|\vec r|^{4}\sqrt{  v^2 - \frac{ \rho^2 v^2 }{|\vec{r}|^2} -  \frac{|a_{1}a_{2}|}{2\pi \mu|\vec{r}|} }},
\end{equation}
which, upon identifying $v$ with $v_i$, leads for $\eta=-1$ to the result~\eqref{ENRclassrepuphiS}, while for $\eta=+1$ to the expression~\eqref{ENRclassrepuchiS}. 

Following the same prescription, the quadrupole contribution to the $V$-emission intensity reads~\cite{Landau:1975pou},
\begin{equation}
     \mathcal{I}_{Q}= \frac{\mu^4}{30 \pi } \left(\frac{a_{1}}{m_{1}^2}+\frac{a_{2}}{m_{2}^2}\right)^2 \left(\frac{a_1 a_2}{4\pi\mu}\right)^2 \frac{1}{|\vec r|^4}\left( \frac{12 v^2 \rho^2 }{ |\vec{r}|^2} + v_{r}^2 \right),
\end{equation}
which, once inserted in~\eqref{classicalsigmaepsilon} and integrated over $|\vec{r}|$ and $\rho$, gives~\eqref{ENRclassrepuchiV}.

\newpage
\bibliographystyle{JHEP}
\bibliographystyle{JHEP}
\providecommand{\href}[2]{#2}\begingroup\raggedright\endgroup

\end{document}